\documentclass[aps,prapplied,reprint,superscriptaddress,amsmath,amssymb,floatfix]{revtex4-2}

\usepackage[T1]{fontenc}
\usepackage{lmodern}
\usepackage{bm}
\usepackage{dcolumn}
\usepackage{graphicx}
\usepackage{xcolor}
\definecolor{apsblue}{RGB}{46,49,146}
\usepackage[colorlinks=true,linkcolor=apsblue,citecolor=apsblue,urlcolor=apsblue]{hyperref}

\newcommand*{\figref}[1]{Fig.~\ref{#1}}
\newcommand*{\Figref}[1]{Figure~\ref{#1}}
\newcommand*{\tblref}[1]{Table~\ref{#1}}
\newcommand*{\secref}[1]{Sec.~\ref{#1}}

\newcommand*{\eqnref}[1]{Eq.~\eqref{#1}}

\newcommand*{\PaperTitle}{Sublattice-resolved transport and tunable momentum-selective tunneling in
antiferromagnetic Mn\texorpdfstring{\(_3\)}{3}Ge/BN/Mn\texorpdfstring{\(_3\)}{3}Ge junctions}

\newcommand*{\FertAffiliation}{Fert Beijing Institute, MIIT Key Laboratory of Spintronics, 
School of Integrated Circuit Science and Engineering, Beihang University, Beijing 100191, China.}
\newcommand*{\QingdaoAffiliation}{Integrated Circuit and Intelligent Instruments Innovation Center, 
Qingdao Research Institute of Beihang University, Qingdao 266100, China}
\newcommand*{\HangzhouAffiliation}{State Key Laboratory of Spintronics, 
Hangzhou International Innovation Institute, Beihang University, Hangzhou 311115, China}

\newcommand{\PaperAuthors}{%
  \author{Chenyue Wen}%
  \affiliation{\FertAffiliation}%
  \affiliation{\QingdaoAffiliation}%
  \affiliation{\HangzhouAffiliation}%
  \author{Chengyi Yang}%
  \affiliation{\FertAffiliation}%
  \affiliation{\QingdaoAffiliation}%
  \affiliation{\HangzhouAffiliation}%
  \author{Xiaobai Ning}
  \affiliation{\HangzhouAffiliation}
  \author{Dapeng Zhu}%
  \affiliation{\FertAffiliation}%
  \affiliation{\QingdaoAffiliation}%
  \affiliation{\HangzhouAffiliation}%
  \author{Weisheng Zhao}%
  \affiliation{\FertAffiliation}%
  \affiliation{\QingdaoAffiliation}%
  \affiliation{\HangzhouAffiliation}%
}

\begin{document}
\title{\PaperTitle}
\PaperAuthors
\date{\today}
\begin{abstract}
Antiferromagnetic tunnel junctions offer field robustness and ultrafast dynamics and have
thus attracted considerable attention. Here we show that the tunneling magnetoresistance
(TMR) of Mn\(_3\)Ge/BN/Mn\(_3\)Ge junctions is both tunable and momentum selective despite
a vanishing net moment. Treated within the virtual crystal approximation, Ga substitution
reshapes the transmission spectra and yields a nonmonotonic, conductance-defined TMR
reaching 201\% at Mn\(_3\)Ge\(_{0.75}\)Ga\(_{0.25}\), more than twice that of the
baseline pure-Mn\(_3\)Ge junction; a 50~mV bias lowers the \(I/V\)-defined TMR from
81.6\% to 42.3\%, with a spatially nonuniform electrostatic response. Small changes
in energy or transverse momentum can sharply alter or reverse the local TMR, underscoring
its pronounced sensitivity to both. Sublattice-resolved analysis further shows that the
\(120^\circ\) Mn spin texture persists from the bulk crystal into the propagating lead
modes and the contact layer, and that same-sublattice channels account for the larger
share of the Mn-to-Mn transmission while intersublattice mixing remains non-negligible.
\end{abstract}
\maketitle

\section{\label{sec-introduction}Introduction}

Magnetoresistive random-access memory (MRAM) stores information in nonvolatile magnetic
states. In a ferromagnetic magnetic tunnel junction (MTJ), tunneling magnetoresistance
(TMR) distinguishes parallel and antiparallel electrode magnetizations through the
junction resistance \cite{yuasa_magnetoresistance_2004, scheike_631_2023}. Antiferromagnets offer low stray
fields and potentially ultrafast spin dynamics for high-density memory
\cite{daldin_antiferromagnetic_2024}, but electrical readout must distinguish magnetic
states without relying on net magnetization.

Symmetry suppresses spin-polarized magnetotransport in many compensated collinear
antiferromagnets \cite{gurung_spinpolarization_2024}, but this restriction is lifted in
altermagnets and noncollinear antiferromagnets. In altermagnets, momentum-dependent
exchange splitting polarizes individual conduction channels, yielding large predicted TMR
in CrSb junctions \cite{liu_crsb_tunneling_2026}. Noncollinear chiral spin textures break
time-reversal (\(\mathcal{T}\)) and combined space-inversion--time-reversal
(\(\mathcal{PT}\)) symmetries at zero net magnetization \cite{rimmler_noncollinear_2025},
giving rise to large anomalous Hall and spin Hall responses as well as magnetic Weyl
fermions
\cite{zhang_facet_2016, zhang_anisotropic_2017, kuroda_weyl_2017, chen_weyl_2021}.
Moreover, the spin polarization of their conduction channels varies in both magnitude and
direction across momentum space \cite{gurung_spinpolarization_2024}.

Electrical readout of noncollinear order has progressed from hybrid devices to
all-antiferromagnetic tunnel junctions (AFMTJs). Large TMR in CoFeB/MgO/Mn\(_3\)Sn
junctions demonstrates substantial effective spin polarization in Mn\(_3\)Sn
\cite{chou_spinpolarization_2024}, while Mn\(_3\)Sn/MgO/Mn\(_3\)Sn AFMTJs distinguish
parallel and antiparallel alignments of the electrode cluster magnetic octupoles
\cite{chen_octupole_2023}, and Mn\(_3\)Pt-based junctions reach roughly 100\%
nonvolatile room-temperature magnetoresistance \cite{qin_roomtemperature_2023}. Beyond
two-state readout, epitaxial biaxial strain tunes noncollinear order
\cite{boldrin_strain_2019}, and calculations predict four-state resistance switching via
relative magnetic-order rotation in Mn\(_3\)SnN junctions \cite{liu_multistates_2025} or
ferroelectric barriers \cite{luo_multiferroic_2026}. For electrical writing, 
techniques have been developed, including spin-orbit-torque control \cite{meng_fieldfree_2024, zheng_perpendicular_2025, yoon_mutual_2025}.
A recent work shows that two-terminal PtMn\(_3\)/MgO/PtMn\(_3\) junctions can be switched directly by the tunneling
current \cite{kang_octupole_2026}. A simple model attributes this effect to octupole-driven
spin-transfer torque from unequal intra- and intersublattice spin currents. However, 
how electrode composition or operating bias tunes resistance contrast across momenta and
sublattice pairs remains an open challenge.

For barrier materials, hexagonal boron nitride (BN) has been explored
as a two-dimensional alternative to MgO for MTJ downscaling
\cite{lu_bntunnel_2021, lu_comparison_2021}. In Mn\(_3\)Sn junctions with a bilayer BN
barrier, calculations predict chemical-potential-tunable TMR \cite{wang_bn_junction_2024},
but the large lattice constant of Mn\(_3\)Sn matches BN poorly. Mn\(_3\)Ge shares the
hexagonal D0\(_{19}\) structure and \(120^\circ\) octupolar order of Mn\(_3\)Sn, yet its
smaller in-plane lattice constant permits a commensurate Mn\(_3\)Ge/BN interface under
modest strain. Weaker trimerization of its Mn kagome network \cite{wen_ga_2025} also
suppresses the competing helical state seen in Mn\(_3\)Sn and stabilizes the octupolar
order \cite{singh_trimerization_2020}.

Because TMR in noncollinear antiferromagnetic junctions is sensitive to the Fermi-level
position relative to the electrode bands
\cite{shi_allafm_2024, gurung_spinpolarization_2024, liu_multistates_2025}, partial Ga
substitution on the Ge site offers a direct route to tune Mn\(_3\)Ge-based devices. Ga has one fewer
valence electron than Ge, and Mn\(_3\)Ga shares the D0\(_{19}\) structure and a similar
noncollinear order, so alloying lowers electron filling while largely preserving the host
magnetic and electronic structure. It is experimentally observed that Ga substitution tunes the 
anomalous Hall response in Mn\(_3\)Sn films \cite{raju_ga_2025}. And Ga substitution is predicted to
enhance the anomalous Hall conductivity in both Mn\(_3\)Sn and Mn\(_3\)Ge
\cite{wen_ga_2025}.

Here we combine first-principles electronic-structure and quantum-transport calculations
to study Mn\(_3\)Ge/BN/Mn\(_3\)Ge tunnel junctions. We quantify how barrier thickness,
interfacial separation, Ga substitution (within the virtual crystal approximation), and
finite bias govern the momentum-resolved transmission and magnetoresistance. We also
trace the \(120^\circ\) Mn spin texture from the bulk through the propagating lead modes
to the contact layers and resolve the transmission into Mn sublattice-pair allocations.

\section{\label{sec-methods}Methods and Computational Details}

\subsection{\label{sec-methods-electronic-structure}Electronic structure calculations}

Plane-wave density-functional theory (DFT) calculations were performed using 
QUANTUM ESPRESSO \cite{giannozzi_quantum_2009, giannozzi_advanced_2017}. Exchange and
correlation were described by the Perdew-Burke-Ernzerhof (PBE) generalized gradient
approximation \cite{perdew_generalized_1996}, with scalar-relativistic ultrasoft
pseudopotentials from PSLibrary \cite{dalcorso_pseudopotentials_2014}. A plane-wave
kinetic-energy cutoff of 70 Ry was used. Electronic occupations were treated using
Marzari-Vanderbilt cold smearing \cite{marzari_thermal_1999} with a width of 0.002 Ry.
Dispersion interactions were included using the semiempirical DFT-D3 correction
\cite{grimme_consistent_2010}. Brillouin-zone integrations employed \(\Gamma\)-centered
Monkhorst-Pack meshes \cite{monkhorst_special_1976} of \(8\times8\times9\) for bulk
Mn\(_3\)Ge, \(16\times16\times4\) for BN structural relaxation, and \(8\times8\times1\)
for the junction supercells.

Structural optimizations of bulk Mn\(_3\)Ge and Mn\(_3\)Ga were carried out using the
Broyden-Fletcher-Goldfarb-Shanno algorithm. The convergence thresholds for the
total-energy change and Cartesian force components were \(10^{-4}\) Ry and \(10^{-3}\) Ry
bohr\(^{-1}\), respectively. A pressure convergence threshold of 0.01 kbar was used for
variable-cell relaxations. Subsequent calculations used hexagonal electrode lattice
parameters of \(a=5.20\) \(\text{\AA}\) and \(c=4.22\) \(\text{\AA}\), with the Mn \(6h\)
Wyckoff coordinate fixed at its ideal value of \(5/6\). For AA\(^\prime\)-stacked BN, the
out-of-plane structure was relaxed with the in-plane lattice parameter fixed at \(a=5.20\)
\(\text{\AA}\) to match the electrodes. Interface registries and separations were examined
using periodic supercells containing seven Mn\(_3\)Ge layers and seven BN layers. 

Noncollinear magnetic calculations were initialized in the \(E_{1g}\) (\(A_x\))
configuration. Spin-orbit coupling was neglected in the main-text
calculations, and no constraints were imposed on the magnetic-moment directions in either
the QUANTUM ESPRESSO or NanoDCAL setups; supplementary calculations assessing spin-orbit
coupling effects are provided in the Supplemental Material \cite{SupplementalMaterial}\nocite{papior_graphene_2016}. The Mn moments retained their
initial orientations upon self-consistency, with a root-mean-square angular deviation
below \(10^{-2}\) degrees.

Ga substitution on the Ge sites was treated within the virtual crystal approximation (VCA)
\cite{bellaiche_virtual_2000}. For Mn\(_3\)Ge\(_x\)Ga\(_{1-x}\), where \(x\) denotes the
Ge fraction on the mixed site, virtual pseudopotentials were generated using the QUANTUM
ESPRESSO utility \texttt{virtual\_v2.x} by composition-weighted mixing of the Ge and Ga
pseudopotentials,
\begin{equation}
V_{\mathrm{VCA}}=xV_{\mathrm{Ge}}+(1-x)V_{\mathrm{Ga}}.
\label{eq-vca-potential}
\end{equation}
The same compositional weighting was used to construct the virtual species with the
\texttt{nanobase} functionality in NanoDCAL.

\subsection{\label{sec-methods-cbs-pdos}Complex band structure and projected densities of
states}

The complex band structure of BN along the transport direction was calculated using PWCOND
\cite{choi_abinitio_1999, smogunov_ballistic_2004} for a \(2\times2\times1\) supercell.
The underlying self-consistent calculation for this supercell employed a
\(\Gamma\)-centered \(8\times8\times4\) mesh, preserving the reciprocal-space sampling
density used for BN structural relaxation. The complex bands were evaluated on an
\(80\times80\) transverse \(\mathbf{k}_{\parallel}\) mesh; the resulting momentum maps
were interpolated onto a \(160\times160\) mesh using cubic splines for visualization.

Layer-resolved projected densities of states were obtained using \texttt{projwfc.x} for
supercells containing seven Mn\(_3\)Ge layers, three or five BN layers, and six Mn\(_3\)Ge
layers on the opposite side.

\subsection{\label{sec-methods-wannier}Wannier-based tight-binding model and conduction-channel
analysis}

A localized-orbital representation of bulk Mn\(_3\)Ge was constructed using Wannier90
\cite{mostofi_updated_2014}. 
The projection used 226 Bloch states to construct 88 Wannier functions per unit cell
encompassing the 3d, 4s orbitals of Mn and the 4s, 4p orbitals of Ge and Ga as preliminary projections.
Neither disentanglement nor spread minimization was performed, so that the basis retained the
character of the chosen atomic-orbital projections.

From the resulting real-space Hamiltonian, the Bloch Hamiltonian was constructed in the atomic gauge by including the intracell
orbital positions in the Fourier phase factors
\cite{pythtb_2025}, and the band group velocity along the transport direction was
evaluated as
\(v^z_{n\mathbf{k}}=\hbar^{-1}\partial\varepsilon_{n\mathbf{k}}/\partial k_z\).

Following the sublattice-resolved conduction-channel analysis of Kang et al.
\cite{kang_octupole_2026}, we evaluate an operator-weighted conduction-channel measure at
fixed transverse momentum \(\mathbf{k}_{\parallel}=(k_x,k_y)\),
\begin{equation}
\mathcal N^{(\hat O)}(\mathbf{k}_{\parallel})
=\sum_n\int dk_z\,
\delta(\varepsilon_{n\mathbf{k}}-\mu)
|v^z_{n\mathbf{k}}|
\langle n\mathbf{k}|\hat O|n\mathbf{k}\rangle.
\label{eq-operator-channels}
\end{equation}
Here, \(n\) labels the Bloch bands, and \(\mu\) is the chemical potential. The absolute
velocity weights states moving in the \(z\) direction. At finite temperature (\(T=100\)
K), the delta function was replaced by the negative derivative of the Fermi--Dirac
distribution, \(-\partial f(\varepsilon;\mu,T)/\partial\varepsilon\), evaluated at
\(\varepsilon=\varepsilon_{n\mathbf{k}}\).

In the orthonormal localized basis, the sublattice projector is
\(P_A=\sum_{i\in A}|w_i\rangle\langle w_i|\). Choosing \(\hat O=P_A\) gives the
sublattice-resolved channel weight. Local spin
components were evaluated using \(P_A\sigma_\alpha P_A\), where \(\sigma_\alpha\) is a
Pauli matrix. For projection along the reference magnetic direction of Mn sublattice
\(i\), we used
\begin{equation}
\hat O_i=P_{\mathrm{Mn}_i}
(\mathbf n_i^{(+)}\cdot\bm{\sigma})
P_{\mathrm{Mn}_i},
\label{eq-reference-spin-operator}
\end{equation}
where \(\mathbf n_i^{(+)}\) is the unit vector defined by the \(\tau_+\) reference state.

\subsection{\label{sec-methods-dft-negf}DFT-NEGF calculations and scattering-state
analysis}

The electronic structure of the junctions was calculated self-consistently within the
DFT-nonequilibrium Green's function (DFT-NEGF) framework implemented in NanoDCAL
\cite{taylor_abinitio_2001}. The atomic geometries were taken
from the QUANTUM ESPRESSO structural optimizations and interface-separation scans
described above. For these localized-orbital transport calculations, exchange and
correlation were treated within the local density approximation using the Perdew-Zunger
parametrization \cite{perdew_selfinteraction_1981}. To maintain consistency between the
QUANTUM ESPRESSO and NanoDCAL setups, the noncollinear magnetic initialization, neglect of
spin-orbit coupling, and absence of magnetic-direction constraints were kept identical to
those in \secref{sec-methods-electronic-structure}.

The Mn, B, and N atoms were described using the default double-zeta plus polarization
(DZP) numerical atomic-orbital basis sets supplied with Device Studio. For both Ga and Ge,
custom confined basis sets and pseudopotentials were constructed with matching orbital
configurations compatible with the Ge--Ga VCA mixing: the \(3d\) semicore states were
included explicitly in the valence, yielding 13 valence electrons for Ga and 14 for Ge,
and each basis comprised two radial functions for the \(4s\) and \(4p\) channels and one
each for the \(3d\) and \(4d\) channels, corresponding to 18 spatial orbitals per atom.

The real-space integration grid was specified by an energy cutoff of 80 Hartree (160 Ry).
Brillouin-zone sampling used \(9\times9\times100\) meshes for the semi-infinite electrode
calculations and \(9\times9\times1\) meshes for self-consistency in the central region.

After self-consistency, scattering states were computed on a \(120\times120\) transverse
mesh using the NanoDCAL \texttt{scatteringStates} module. At each energy \(E\) and
transverse momentum \(\mathbf{k}_{\parallel}\), the semi-infinite electrode Bloch modes
were obtained by solving the principal-layer quadratic eigenvalue problem (QEP) and
selecting the propagating states satisfying \(|\lambda|=1\), while the remaining states
are evanescent; these propagating modes were sorted by flux direction and normalized to
unit current. Matching the propagating and evanescent electrode modes across the central
scattering region via wave-function matching \cite{khomyakov_conductance_2005} yields the
scattering matrix \(\mathcal{S}\) connecting asymptotic incoming and outgoing propagating
states, whose left-to-right transmission block \(t\) gives
\(T(E,\mathbf{k}_{\parallel})=\operatorname{Tr}(t^\dagger t)\).

Sublattice-resolved spin textures of a selected propagating-mode set \(\mathcal P\) were
evaluated in the original NanoDCAL atomic-orbital (AO) basis as
\begin{equation}
\begin{aligned}
W_A &= \sum_{a\in\mathcal P}\phi_a^\dagger P_A\phi_a,\\
\mathbf V_A &= \sum_{a\in\mathcal P}
  \phi_a^\dagger P_A\bm{\sigma} P_A\phi_a,\\
\mathbf s_A &= \frac{\mathbf V_A}{W_A},
\end{aligned}
\label{eq-lead-mode-spin}
\end{equation}
where \(P_A\) projects onto the AO coefficients of sublattice \(A\) and
\(\bm{\sigma}\) denotes the Pauli matrices. Mode contributions (and, for the
combined Mn texture, all three Mn sublattices) were summed prior to normalization without
transmission weighting; complementary L\"{o}wdin \cite{lowdin_nonorthogonality_1950} and
Mulliken \cite{mulliken_population_1955} population analyses are reported in the
Supplemental Material \cite{SupplementalMaterial}.

\subsection{\label{sec-methods-negf-postprocessing}NEGF post-processing and transmission
eigenchannels}

Using the converged NanoDCAL Hamiltonian and overlap matrices, additional transport
decompositions were evaluated at fixed \((E,\mathbf{k}_{\parallel})\). The surface Green's functions and retarded
self-energies \(\Sigma_\alpha^r\) (\(\alpha=L,R\), with \(z=E+i\eta\)) of the
semi-infinite electrodes were computed using the iterative L\'{o}pez Sancho
algorithm \cite{sancho_surface_1985}. The retarded central-region Green's function is
\(G^r=[zS_C-H_C-\Sigma_L^r-\Sigma_R^r]^{-1}\), with the advanced counterpart
\(G^a=(G^r)^\dagger\) and electrode broadening matrices
\(\Gamma_\alpha=i[\Sigma_\alpha^r-(\Sigma_\alpha^r)^\dagger]\). Total transmission was
evaluated from the Caroli expression \cite{caroli_tunneling_1971},
\begin{equation}
T(E,\mathbf{k}_{\parallel})
=\operatorname{Tr}\!\left[\Gamma_R G^r\Gamma_L G^a\right].
\label{eq-caroli-transmission}
\end{equation}

To construct transmission eigenchannels \cite{paulsson_eigenchannels_2007}, each
Hermitian broadening matrix was diagonalized via eigenvalue decomposition,
\(\Gamma_\alpha = Q_\alpha \bm{\Lambda}_\alpha Q_\alpha^\dagger\), where
\(\bm{\Lambda}_\alpha\) is the diagonal eigenvalue matrix and \(Q_\alpha\)
collects the corresponding eigenvectors; defining the Hermitian square-root factor
\(B_\alpha = Q_\alpha \bm{\Lambda}_\alpha^{1/2} Q_\alpha^\dagger\) yields
\(\Gamma_\alpha = B_\alpha B_\alpha^\dagger\). The contact-space transmission factor was
then decomposed by singular-value decomposition,
\begin{equation}
t_{\mathrm{orb}}=B_R^\dagger G^r B_L=U\sqrt{\bm{\tau}}\,V^\dagger,
\qquad
T=\sum_n\tau_n.
\label{eq-transmission-eigenvalues}
\end{equation}
Left-injected central-region eigenchannel coefficients were reconstructed as
\(c_n=G^r B_L v_n/\sqrt{2\pi}\). These coefficients are energy-normalized in the original
nonorthogonal AO basis. Local weights and spin projections were evaluated from \(c_n\) without
additional \(\tau_n\) weighting. L\"{o}wdin (\(\widetilde c_n=S_C^{1/2}c_n\)) and Mulliken
(\(p_{in}^{\mathrm M}=\operatorname{Re}[c_{in}^*(S_Cc_n)_i]\)) representations were
checked for comparison.

To resolve transmission by sublattice pair, we defined a Mulliken-like allocation from
symmetrically partitioned electrode broadenings,
\begin{equation}
\Gamma_{A,\alpha}^{\mathrm M}
=\frac{1}{2}\left(P_A\Gamma_\alpha+\Gamma_\alpha P_A\right),
\qquad \alpha=L,R,
\label{eq-mulliken-broadening}
\end{equation}
and
\begin{equation}
T_{A\rightarrow B}^{\mathrm M}
=\operatorname{Re}\operatorname{Tr}\!\left[
\Gamma_{B,R}^{\mathrm M}G^r
\Gamma_{A,L}^{\mathrm M}G^a\right],
\label{eq-mulliken-transmission}
\end{equation}
where \(P_A\) selects the contact basis of sublattice \(A\). By construction,
\(\sum_{A,B}T_{A\rightarrow B}^{\mathrm M}=T\). However, because the real-space sublattice
projector \(P_A\) and the electrode broadening matrix \(\Gamma_\alpha\) generally do not
commute, the symmetrized partition \(\Gamma_{A,\alpha}^{\mathrm M}\) is Hermitian but not
guaranteed to be positive semidefinite; consequently, individual
\(T_{A\rightarrow B}^{\mathrm M}\) terms can take negative values, and all signs were retained without
clipping. For boundary analysis, we further separated each entry into a nonnegative
diagonal-block direct term and a signed cross-block remainder,
\begin{equation}
\begin{aligned}
T_{A\rightarrow B}^{\mathrm D}
&=\operatorname{Re}\operatorname{Tr}\!\left[
(P_B\Gamma_RP_B)G^r
(P_A\Gamma_LP_A)G^a\right],\\
T_{A\rightarrow B}^{\mathrm{rem}}
&=T_{A\rightarrow B}^{\mathrm M}-T_{A\rightarrow B}^{\mathrm D}.
\end{aligned}
\label{eq-direct-remaining-transmission}
\end{equation}

\section{\label{sec-results-discussion}Results and discussion}

\subsection{\label{sec-results-bulk}\texorpdfstring{Bulk properties of Mn\(_3\)Ge and
BN}{Bulk properties of Mn\_3Ge and BN}}

\begin{figure}[tbp]
\includegraphics[width=\columnwidth,height=0.76\textheight,keepaspectratio]{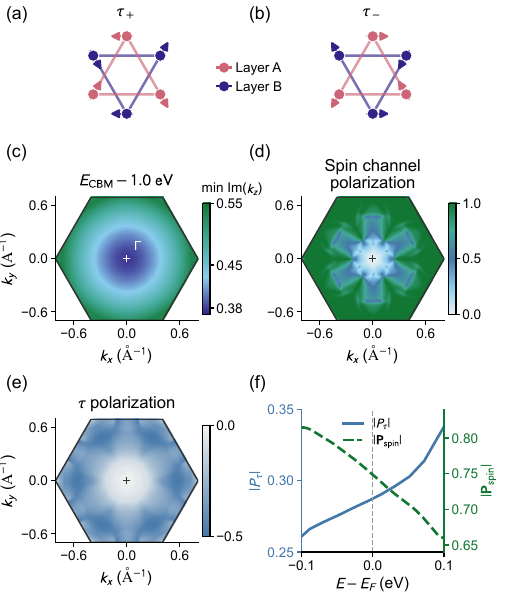}
\caption{\label{fig-1}(a,b) In-plane Mn moments in the \(\tau_+\) and \(\tau_-\) states, respectively. The
colors distinguish the two Mn layers. (c) Minimum BN decay constant,
\(\min\mathrm{Im}(k_z)\), at 1.0 eV below the conduction-band minimum. (d) Total-spin
channel polarization magnitude and (e) signed \(\tau\)-reference channel polarization of
Mn\(_3\)Ge at \(E_F\). Both polarization maps include the \(|v_z|\) velocity weighting.
(f) Channel-weighted \(|P_\tau|\) (solid blue, left axis) and
\(|\mathbf{P}_{\mathrm{spin}}|\) (dashed green, right axis) within 0.1 eV of
\(E_F\).}
\end{figure}

We begin with the bulk properties of the hexagonal electrode material Mn\(_3\)Ge.
Mn\(_3\)Ge adopts the hexagonal \(P6_3/mmc\) structure with stacked (0001) Mn kagome
planes hosting a coplanar \(120^\circ\) \(E_{1g}\) (\(A_x\)) noncollinear antiferromagnetic order
\cite{soh_groundstate_2020}. This chiral spin
texture that breaks time-reversal symmetry is characterized by a cluster magnetic octupole
\cite{suzuki_cluster_2017, wu_octupole_2023}. Reversing all local Mn moments maps between
two opposite octupolar states, \(\tau_+\) and \(\tau_-\) (\figref{fig-1}(a,b)), whose
identical or opposite alignments across the two electrodes define the parallel (P) and
antiparallel (AP) junction configurations. For the tunnel barrier, we use
AA\(^\prime\)-stacked hexagonal BN modeled in a \(2\times2\times1\) in-plane supercell
matching the electrode periodicity.

In conventional collinear antiferromagnets, the spins share a common axis, so spin
polarization can be represented by a scalar expectation value such as
\(\langle S_z\rangle = \langle n_\uparrow\rangle - \langle n_\downarrow\rangle\)
\cite{shao_spinneutral_2021}. In noncollinear Mn\(_3\)Ge, no single global quantization
axis exists, and both the magnitude and orientation of the spin polarization vary with
momentum \cite{gurung_spinpolarization_2024}. Using the velocity-weighted
conduction-channel measure \(\mathcal N^{(\hat O)}(\mathbf{k}_{\parallel})\) and
sublattice projectors \(P_A\) defined in Methods, we introduce the three-component Mn spin
operator \(\mathbf{s}=\sum_{i=1}^{3}P_{\mathrm{Mn}_i}\bm{\sigma} P_{\mathrm{Mn}_i}\)
acting on the magnetic Mn sublattices. Denoting the contribution of band \(n\) at
transverse momentum \(\mathbf{k}_{\parallel}\) as
\(\bm{\mathcal{N}}_n^{(\mathbf{s})}(\mathbf{k}_{\parallel})\), we define the vector
spin channel polarization as
\begin{equation}
\mathbf{P}_{\mathrm{spin}}(\mathbf{k}_{\parallel})
=\frac{\sum_n \bm{\mathcal{N}}_n^{(\mathbf{s})}(\mathbf{k}_{\parallel})}
{\sum_n \left|\bm{\mathcal{N}}_n^{(\mathbf{s})}(\mathbf{k}_{\parallel})\right|},
\label{eq-pspin-def}
\end{equation}
and evaluate its scalar magnitude
\(|\mathbf{P}_{\mathrm{spin}}(\mathbf{k}_{\parallel})|\). At the Fermi energy (\(E_F\)),
\(|\mathbf{P}_{\mathrm{spin}}(\mathbf{k}_{\parallel})|\) spans from \(3.3\times10^{-4}\)
to \(1.00\) across the two-dimensional Brillouin zone (BZ), with an unweighted BZ mean of
\(0.815\) (\figref{fig-1}(d)). Nearly full polarization is concentrated near the outer BZ
boundaries, whereas the central region around \(\Gamma\) shows weak polarization,
resembling the momentum distribution reported for Mn\(_3\)Sn
\cite{gurung_spinpolarization_2024}.

Alternatively, projecting the local Mn spins onto the reference axes
\(\mathbf{n}_i^{(+)}\) of the \(\tau_+\) octupole state via
\begin{equation}
\hat O_+=\sum_{i=1}^{3}\hat O_i
=\sum_{i=1}^{3}P_{\mathrm{Mn}_i}
(\mathbf{n}_i^{(+)}\cdot\bm{\sigma})
P_{\mathrm{Mn}_i},
\label{eq-octupole-proj-op}
\end{equation}
with \(\mathbf{n}_1^{(+)}=(1/2,-\sqrt{3}/2,0)\), \(\mathbf{n}_2^{(+)}=(-1,0,0)\), and
\(\mathbf{n}_3^{(+)}=(1/2,\sqrt{3}/2,0)\), yields the \(\tau\)-reference channel
polarization
\begin{equation}
P_\tau(\mathbf{k}_{\parallel})
=\frac{\mathcal N^{(\hat O_+)}(\mathbf{k}_{\parallel})}
{\mathcal N^{(P_{\mathrm{Mn}})}(\mathbf{k}_{\parallel})},
\label{eq-ptau-def}
\end{equation}
where \(P_{\mathrm{Mn}}=\sum_{i=1}^{3}P_{\mathrm{Mn}_i}\) denotes the total Mn sublattice
projector. Evaluated at \(E_F\) in the \(\tau_+\) magnetic configuration
(\figref{fig-1}(e)), \(P_\tau(\mathbf{k}_{\parallel})\) is negative throughout the BZ,
ranging from \(-0.485\) to \(-0.027\) with a BZ mean of \(-0.315\). Although the crystal
is initialized in the \(\tau_+\) state, the Fermi-level conduction channels carry an
overall projection favoring the opposite \(\tau_-\) orientation, broadly similar to
earlier findings for Mn\(_3\)Sn \cite{chen_octupole_2023}. These results show the
pronounced contrast in both scale and momentum texture between
\(|\mathbf{P}_{\mathrm{spin}}(\mathbf{k}_{\parallel})|\) and
\(P_\tau(\mathbf{k}_{\parallel})\).

This distinction persists as the chemical potential \(\mu\) is varied across the Fermi
level. Using the Fermi--Dirac thermal-broadening kernel
\(-\partial f(\varepsilon;\mu,T)/\partial\varepsilon\) at \(T=100\) K, we evaluate the
channel-weighted BZ average of the polarization magnitude,
\begin{equation}
|P(\mu)|=\frac{\sum_{\mathbf{k}_{\parallel}}\mathcal N(\mathbf{k}_{\parallel};\mu)\,|P(\mathbf{k}_{\parallel};\mu)|}
{\sum_{\mathbf{k}_{\parallel}}\mathcal N(\mathbf{k}_{\parallel};\mu)},
\label{eq-bz-avg-polar}
\end{equation}
where \(\mathcal N(\mathbf{k}_{\parallel};\mu)\) denotes the corresponding total channel
weight for each definition. Near the Fermi level
(\figref{fig-1}(f)), \(|P_\tau(\mu)|\) and \(|\mathbf{P}_{\mathrm{spin}}(\mu)|\) exhibit
opposite energy trends: \(|P_\tau|\) rises monotonically from \(0.266\) to \(0.331\),
whereas \(|\mathbf{P}_{\mathrm{spin}}|\) decreases monotonically from \(0.815\) through
\(0.749\) at \(E_F\) to \(0.660\). 

For our device, the layer-resolved local density of states
across the junction (\figref{fig-2}(b)) places \(E_F\) inside the BN band gap at roughly
\(1.0\) eV below the BN conduction-band minimum (\(E_{\mathrm{CBM}}\)). We therefore
examine the complex band structure of bulk BN at \(E_{\mathrm{CBM}}-1.0\) eV across the
commensurate transverse BZ (\figref{fig-1}(c)). The minimum imaginary wave vector
\(\min\mathrm{Im}(k_z)\) varies smoothly across the BZ, taking its smallest value of
\(0.379\ \text{\AA}^{-1}\) at \(\Gamma\) and reaching \(0.542\ \text{\AA}^{-1}\) near the
zone boundary, with a maximum-to-minimum ratio of \(1.43\). Thus, although the region of
weakest barrier attenuation near \(\Gamma\) does not overlap with the
high-\(|\mathbf{P}_{\mathrm{spin}}|\) regions near the Mn\(_3\)Ge zone edges, the modest
momentum variation of \(\min\mathrm{Im}(k_z)\) substantially mitigates momentum mismatch
across the barrier, as long as the effective barrier thickness is not too large.
The contrasting momentum and energy behaviors of
\(|\mathbf{P}_{\mathrm{spin}}|\) and \(P_\tau\) show that bulk polarization metrics and
barrier decay rates alone do not uniquely dictate junction transport, motivating the full
device calculations discussed next.

\subsection{\label{sec-results-transport}\texorpdfstring{Structure and spin-dependent transport of
Mn\(_3\)Ge/BN/Mn\(_3\)Ge
junctions}{Structure and spin-dependent transport of Mn\_3Ge/BN/Mn\_3Ge junctions}}

\begin{figure*}[tbp]
\includegraphics[width=\linewidth,height=0.76\textheight,keepaspectratio]{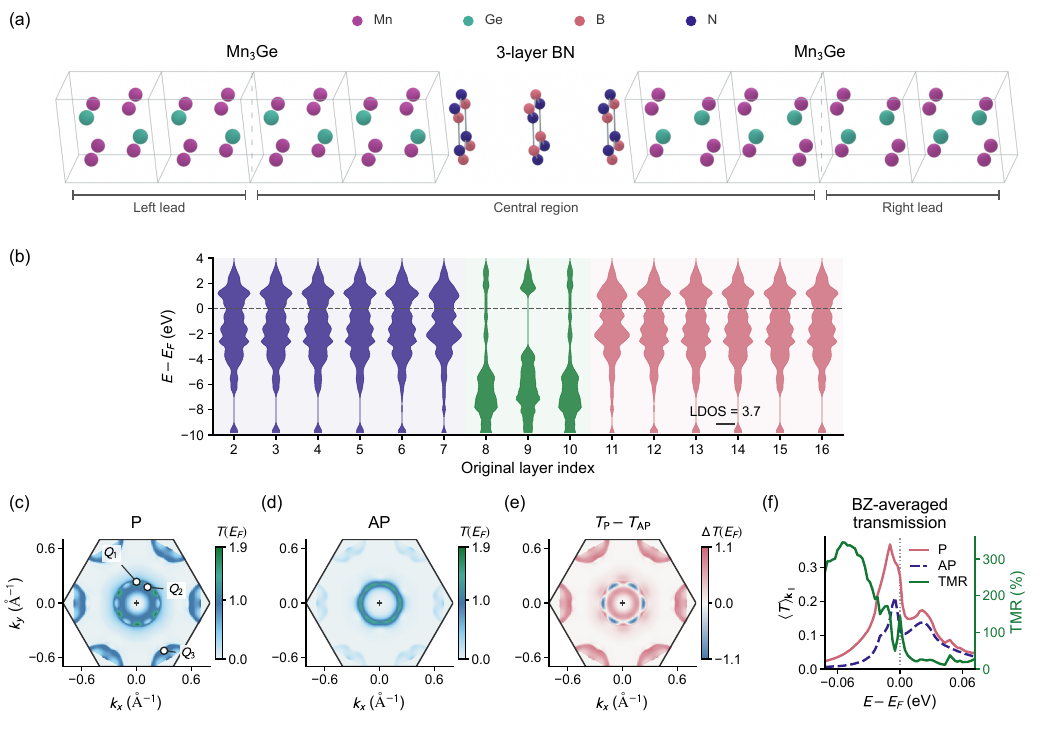}
\caption{\label{fig-2}(a) Schematic of the
Mn\(_3\)Ge/BN/Mn\(_3\)Ge magnetic tunnel junction (MTJ) with a three-layer BN barrier. (b)
Layer-resolved local density of states across the junction; the width of each profile
represents the local density of states at the corresponding layer. (c,d) Momentum-resolved
transmission at the Fermi energy for the parallel (P) and antiparallel (AP) electrode
configurations, respectively. The representative momenta \(Q_1\)--\(Q_3\) are marked in
(c). (e) Transmission difference, \(\Delta T=T_{\mathrm{P}}-T_{\mathrm{AP}}\). (f)
Brillouin-zone-averaged transmission spectra, with rose solid and indigo dashed curves
denoting P and AP (left axis), and the corresponding TMR
\(=100\,(\langle T\rangle_{\mathrm{P}}/\langle T\rangle_{\mathrm{AP}}-1)\) on the right
axis (green). All transport results are evaluated at zero bias.}
\end{figure*}

Using the bulk electrode and barrier structures established above, we construct 
Mn\(_3\)Ge/BN/Mn\(_3\)Ge antiferromagnetic tunnel junctions (\figref{fig-2}(a)). Interface
binding-energy scans show that the N-top termination, in
which nitrogen atoms sit directly above interfacial Mn\(_3\)Ge sites, is energetically
favored, consistent with the interfacial preference previously
reported for BN/Co contacts \cite{lu_comparison_2021}. We adopt the \(2.2\ \text{\AA}\)
chemisorbed contact with a three-layer BN barrier as our baseline
device. Throughout the transport calculations, the left electrode is fixed in the
\(\tau_+\) reference state, while the right electrode is set to \(\tau_+\) or \(\tau_-\)
to realize the P and AP configurations. In the layer-resolved local density of states of
the baseline junction (\figref{fig-2}(b)), the central BN layer (layer 9) retains a
well-defined insulating gap of roughly \(4\ \text{eV}\), whereas the two outer BN layers
adjacent to the electrodes (layers 8 and 10) develop broadened in-gap spectral weight
indicative of interfacial bonding and orbital hybridization. The Fermi level lies inside
the barrier gap at roughly \(1.0\ \text{eV}\) below the BN conduction-band minimum,
corresponding to an \(n\)-type Schottky contact.

The zero-bias transmission evaluated on the \(160\times160\) transverse mesh at \(E_F\)
exhibits strong momentum selectivity and sixfold symmetry in both magnetic states
(\figref{fig-2}(c,d)). Transmission is concentrated primarily in an annular ring
surrounding the zone center and in peripheral pockets near the zone boundaries around K,
whereas transmission at the exact high-symmetry points \(\Gamma\) and K is negligible. For
the baseline junction, the Brillouin-zone-averaged transmissions yield
\(\mathrm{TMR}(E_F) = 100\% \times (\langle T\rangle_{\mathrm{P}} - \langle T\rangle_{\mathrm{AP}})/\langle T\rangle_{\mathrm{AP}} = 146\%\)
(\tblref{tbl-junction-structures}), exceeding values predicted for Mn\(_3\)Sn junctions
with bilayer BN (\(49\%\text{--}97\%\)) \cite{wang_bn_junction_2024} and monolayer
1T-HfO\(_2\) (\(120\%\text{--}124\%\)) \cite{dong_tunneling_2022} barriers. Additionally,
comparing \figref{fig-2}(c) and \figref{fig-2}(d) reveals that the P and AP
transmission patterns do not share the same momentum distribution. The point-by-point
difference (\figref{fig-2}(e)) exposes localized regions of negative contrast along the six
\(\Gamma\text{--}\mathrm{K}\) directions, both on the inner ring and near the outer zone
boundaries. Across the mesh, \(7.4\%\) of all \(\mathbf{k}_{\parallel}\)
points exhibit \(\Delta T < 0\), yet these minority points carry \(31\%\) of the total AP
transmission at \(E_F\).

The energy-resolved contrast varies sharply across the representative wave
vectors \(Q_1\)--\(Q_3\) marked in \figref{fig-2}(c) (see Supplemental Material \cite{SupplementalMaterial} for more
spectra). At \(E_F\), \(Q_1\) is strongly
P-dominated whereas \(Q_2\) reverses sign and becomes AP-dominated. At \(Q_3\), where only
one electrode propagating mode exists on each side and transmission is governed by a
single eigenchannel, the junction is strongly P-dominated at \(E_F\) but switches to
AP-dominated just a few meV below \(E_F\), demonstrating that the sign of \(\Delta T\) can
invert over a narrow energy scale. When integrated across the full BZ (\figref{fig-2}(f)),
the averaged P and AP spectra display distinctly different energy profiles. Consequently,
\(\mathrm{TMR}(E)\) spans more than an order of magnitude within a narrow window around
the Fermi level, varying from \(11.5\%\) at \(+43.2\ \text{meV}\) to \(345\%\) at
\(-55.2\ \text{meV}\).

To clarify the roles of barrier thickness and interfacial coupling, we compare the
baseline three-layer BN device with two control structures on the same \(160\times160\)
mesh at \(E_F\): a thicker five-layer BN junction at \(2.2\ \text{\AA}\) and a weakly
coupled three-layer BN junction at the \(3.4\ \text{\AA}\) physisorption minimum
(\tblref{tbl-junction-structures}). Contrary to conventional ferromagnetic tunnel
junctions where increasing barrier thickness enhances TMR via momentum
filtering, expanding the barrier from three to five BN layers lowers
\(\langle T\rangle_{\mathrm{P}}\) by a factor of \(7.8\) and reduces \(\mathrm{TMR}(E_F)\)
to \(63\%\) (though the off-\(E_F\) spectral TMR still reaches \(854\%\) at
\(-31.2\ \text{meV}\)). This behavior follows directly from the bulk momentum mismatch
identified in \figref{fig-1}(c--e): because BN attenuates most weakly near \(\Gamma\),
adding two BN layers exponentially filters out the outer pockets, concentrating over
\(99.6\%\) of the P transmission around \(\Gamma\), precisely the region where bulk
Mn\(_3\)Ge exhibits its lowest polarization under both \(|\mathbf{P}_{\mathrm{spin}}|\)
and \(|P_\tau|\). More intuitively, nearly aligned P and AP
spectral peaks near \(E_F\) keep the Fermi-level TMR modest. By contrast,
increasing the interface separation to \(3.4\ \text{\AA}\) suppresses interfacial
hybridization states, leaving a clean gap across all three BN layers, and strongly attenuates the inner \(\Gamma\)-ring AP channels, allowing the
outer pockets to dominate and boosting \(\mathrm{TMR}(E_F)\) to \(716\%\) at the cost of
an approximately 95\% drop in P transmission. From a device-engineering standpoint, optimizing tunnel
junctions for high-density memory requires balancing the TMR ratio against the constraint
of a sufficiently low resistance-area product \cite{yakushiji_high_2010}.

\begin{table}[tbp]
\caption{\label{tbl-junction-structures}Zero-bias Fermi-level transport metrics of the Mn\(_3\)Ge/BN/Mn\(_3\)Ge junctions
evaluated on the \(160\times160\) transverse \(\mathbf{k}_{\parallel}\) mesh: three-layer
BN at \(2.2\ \text{\AA}\) (baseline), five-layer BN at \(2.2\ \text{\AA}\), and
three-layer BN at \(3.4\ \text{\AA}\) (physisorbed). Outer P denotes the fraction of
parallel transmission at \(|\mathbf{k}_{\parallel}| \ge 0.32\ \text{\AA}^{-1}\).}
\begin{ruledtabular}
\begin{tabular}{lD{.}{.}{1.4}D{.}{.}{1.5}cD{.}{.}{2.1}}
Junction & \multicolumn{1}{c}{\(\langle T\rangle_{\mathrm{P}}\)} & \multicolumn{1}{c}{\(\langle T\rangle_{\mathrm{AP}}\)} & \multicolumn{1}{c}{\(\mathrm{TMR}\) (\(\%\))} & \multicolumn{1}{c}{Outer P (\(\%\))} \\
\colrule
3L BN, \(2.2\ \text{\AA}\) & 0.276 & 0.112 & 146 & 54.5 \\
5L BN, \(2.2\ \text{\AA}\) & 0.0354 & 0.0217 & 63 & 0.4 \\
3L BN, \(3.4\ \text{\AA}\) & 0.0146 & 0.00179 & 716 & 84.8 \\
\end{tabular}
\end{ruledtabular}
\end{table}

\subsection{\label{sec-results-doping}\texorpdfstring{Composition control of magnetoresistance in
Mn\(_3\)Ge\(_x\)Ga\(_{1-x}\)
junctions}{Composition control of magnetoresistance in Mn\_3Ge\_xGa\_\{1-x\} junctions}}

\begin{figure*}[tbp]
\includegraphics[width=\linewidth,height=0.76\textheight,keepaspectratio]{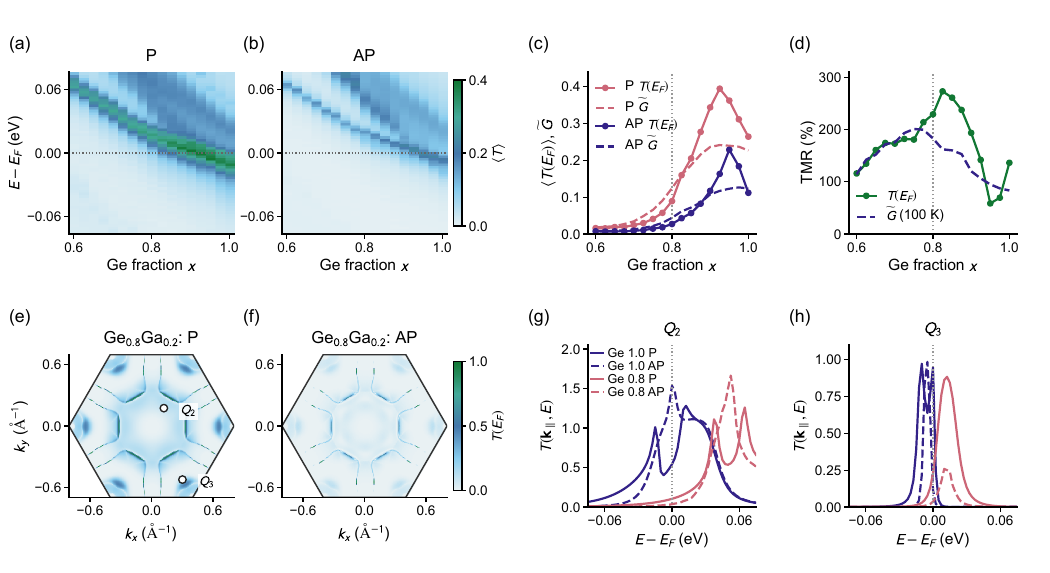}
\caption{\label{fig-3}(a,b)
Brillouin-zone-averaged transmission versus Ge fraction and energy for the P and AP
configurations. (c) Fermi-level transmission and reduced conductance at 100 K.
(d) Corresponding TMR obtained from these two quantities. (e,f) P/AP
transmission maps at \(E_F\) for Ge fraction \(x=0.8\). (g,h) Transmission spectra
at \(Q_2\) and \(Q_3\), comparing \(x=1.0\) and 0.8; colors identify composition and
solid/dashed lines identify P/AP configurations.}
\end{figure*}

To shift the Fermi level relative to the electrode bands, we substitute Ga for Ge within
the VCA (\eqnref{eq-vca-potential}). This reduces the electron filling and moves the spectral
features upward in energy. We examine 17 compositions of Mn\(_3\)Ge\(_x\)Ga\(_{1-x}\) in steps of 0.025 from \(x=0.60\) to \(x=1.00\).
Across the \((x,E)\) maps in \figref{fig-3}(a) and \figref{fig-3}(b), reducing
\(x\) shifts the high-transmission features of both the P and AP configurations smoothly
upward in energy while inducing only very slight changes to the shape of their spectral
profiles.

Because practical MTJs operate at finite temperatures where thermal excitations sample
electronic states around \(E_F\), linear-response transport cannot be assessed simply from the
single-energy transmission at \(E_F\). To account for this thermal broadening across
the energy-resolved spectra, we evaluate the dimensionless reduced conductance
\(\tilde G_\alpha = G_\alpha / (e^2/h)\) at \(T=100\ \text{K}\)
by integrating the Brillouin-zone-averaged transmission against the Fermi--Dirac
thermal-broadening kernel:
\begin{equation}
\begin{gathered}
\tilde G_{\alpha} = \int \langle T_{\alpha}(E)\rangle_{\mathbf{k}_{\parallel}}
\left(-\frac{\partial f(E;E_F,T)}{\partial E}\right) dE,\\
\alpha \in \{\mathrm{P},\mathrm{AP}\}.
\end{gathered}
\label{eq-reduced-conductance}
\end{equation}
We therefore evaluate both the zero-temperature \(E_F\)-defined TMR from
\(\langle T_\alpha(E_F)\rangle\) and the finite-temperature conductance-defined TMR from
\(\tilde G_\alpha\). As shown in \figref{fig-3}(c), lowering \(x\) sweeps the Fermi level
across an intrinsic transmission maximum in both magnetic states, with the P and AP peaks
slightly offset in composition: \(\langle T_{\mathrm{P}}(E_F)\rangle\) peaks at \(0.395\)
near \(x=0.925\), whereas \(\langle T_{\mathrm{AP}}(E_F)\rangle\) reaches its maximum of
\(0.229\) at \(x=0.950\). Away from these peaks toward the Ga-rich side,
transmission falls by more than an order of magnitude, dropping to \(1.6\times10^{-2}\)
(P) and \(7.4\times10^{-3}\) (AP) at \(x=0.60\). Because of the slight offset between the
P and AP peaks and the differing curvature of the two spectra, both TMR curves in
\figref{fig-3}(d) vary nonmonotonically with composition. The \(E_F\)-defined TMR dips to
\(58\%\) at the AP peak (\(x=0.950\)), rises sharply to a narrow maximum of \(273\%\) at
\(x=0.825\), and declines toward the Ga-rich end. Thermal broadening smooths this response
into a broader \(100\ \text{K}\) conductance TMR curve that increases from \(81.6\%\) at
\(x=1.00\) to a peak of \(201\%\) at \(x=0.75\) before declining.

The momentum-resolved transmission at \(E_F\) for \(x=0.80\) (\figref{fig-3}(e,f)) shows
that composition tuning also reorganizes the tunneling pattern in
\(\mathbf{k}_{\parallel}\) space. Although the annular ring around \(\Gamma\) persists,
the surrounding pockets and fine structures change markedly relative to the unsubstituted
junction (\figref{fig-2}(c,d)). We analyze the energy spectra at the representative wave
vectors \(Q_2\) and \(Q_3\) (\figref{fig-3}(g,h)). At \(Q_2\), both the P and AP peaks
shift upward by \(52.5\ \text{meV}\) as \(x\) goes from \(1.00\) to \(0.80\), reversing
the local \(E_F\) contrast from \(-65\%\) at \(x=1.00\) to \(+193\%\) at \(x=0.80\). At
\(Q_3\), by contrast, the peaks shift upward by only \(15\text{--}23\ \text{meV}\), while
the AP peak amplitude drops sharply from \(0.99\) to \(0.26\). These spectra show that distinct
momentum-space features shift by different amounts and undergo amplitude reshaping.

This nonrigid momentum evolution is further corroborated by comparing energy-shifted
\(x=0.80\) momentum maps against the unsubstituted \(x=1.00\) junction at \(E_F\)
(Supplemental Material \cite{SupplementalMaterial}). Even after energy alignment matching the global spectral offset,
the full-zone correlation improves only partially and remains low for the parallel state,
confirming that although the integrated transmission spectra evolve smoothly with Ga
content, microscopic NEGF channel matching does not undergo a uniform shift across the
Brillouin zone.

\subsection{\label{sec-results-bias}Bias dependence and electrostatic response}

\begin{figure}[!tbp]
\includegraphics[width=\columnwidth,height=0.76\textheight,keepaspectratio]{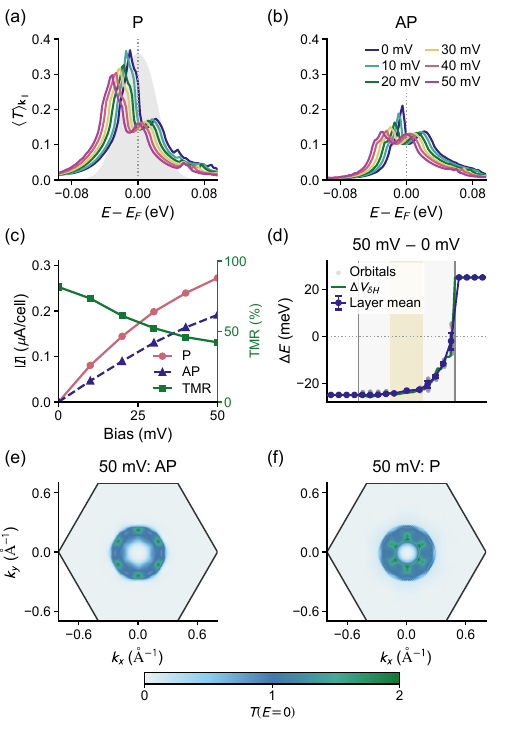}
\caption{\label{fig-4}(a,b)
Brillouin-zone-averaged transmission spectra for the P and AP configurations at biases of
0--50 mV. Gray shading in (a) shows the Fermi occupation difference at 50 mV and
100 K. (c) Current-voltage characteristics and TMR at 100 K. (d) Changes
in orbital onsite energies and the planar-averaged Hartree potential between 50 mV and
zero bias across the junction, with gray and pale-yellow shadings marking the central
device region and the three-layer BN barrier, respectively. Gray points show orbital
values; error bars indicate layer means (\(\pm 1\sigma\)). (e,f) AP and P transmission maps, respectively, at \(E_F\) and
50 mV.}
\end{figure}

Because practical MRAM readout operates under a finite applied voltage, we examine the
bias dependence of the baseline Mn\(_3\)Ge/BN/Mn\(_3\)Ge junction by applying symmetric
bias potentials across the electrodes, shifting the left and right chemical potentials to
\(\mu_L = -eV/2\) and \(\mu_R = +eV/2\), respectively, for total biases
\(V = 0\text{--}50\ \text{mV}\) in \(10\ \text{mV}\) steps. Applying bias alters both the
transport energy window and the self-consistent effective potential. As shown in
\figref{fig-4}(a) and \figref{fig-4}(b), the Brillouin-zone-averaged transmission spectra of
both the P and AP configurations shift systematically toward negative energies as \(V\)
increases: from \(0\) to \(50\ \text{mV}\), the dominant P and AP transmission peaks shift
downward by \(21.6\ \text{meV}\) and \(24.0\ \text{meV}\), respectively.

Following the Landauer--B\"{u}ttiker formalism \cite{datta_quantum_2005}, the current per
in-plane unit cell at finite bias \(V\) is evaluated from the bias-dependent transmission
spectra as
\begin{equation}
\begin{gathered}
I_\alpha(V) = \frac{e}{h} \int \langle T_\alpha(E; V)\rangle_{\mathbf{k}_{\parallel}}
\left[f_L(E) - f_R(E)\right] dE,
\end{gathered}
\label{eq-landauer-current}
\end{equation}
where \(f_{L(R)}(E) = f(E; \mu_{L(R)}, T)\) is the Fermi--Dirac distribution of the left
(right) electrode. The occupation difference at \(50\ \text{mV}\) is shaded in
\figref{fig-4}(a). The finite-bias TMR ratio based on the total current becomes
\begin{equation}
\mathrm{TMR}(V) = 100\% \times \frac{|I_{\mathrm{P}}(V)| - |I_{\mathrm{AP}}(V)|}{|I_{\mathrm{AP}}(V)|},
\label{eq-bias-tmr}
\end{equation}
which smoothly approaches the zero-bias conductance-defined TMR as \(V \to 0\), where
\(|I_\alpha(V)|/V \to G_\alpha = (e^2/h)\tilde G_\alpha\). At \(100\ \text{K}\) (\figref{fig-4}(c)), the current
magnitude increases sublinearly with bias reflecting the decreasing conductance \(I/V\) with \(V\),
reaching \(|I_{\mathrm{P}}| = 0.273\ \mu\text{A/cell}\) and
\(|I_{\mathrm{AP}}| = 0.192\ \mu\text{A/cell}\) at \(50\ \text{mV}\). Over the same bias
range, the TMR drops monotonically from \(81.6\%\) at zero bias to \(42.3\%\) at
\(50\ \text{mV}\). This reduction reflects a much steeper conductance drop in the P
configuration than in the AP configuration: as bias increases, the growing
chemical-potential offset between the two Mn\(_3\)Ge leads and the accompanying spectral
downshift move the transport window onto the steeply decaying flank of the P peak and
disrupt resonant state matching between identically ordered leads, whereas the AP state,
whose electrodes already have oppositely oriented magnetic order, has a flatter
transmission profile near \(E_F\) and is consequently less sensitive.

At \(50\ \text{mV}\), the Fermi-level transmission maps (\figref{fig-4}(e,f)) are dominated
by the annular ring around \(\Gamma\), while the peripheral pockets near the zone
boundaries are substantially weaker than at zero bias. In sharp contrast to the nonrigid
momentum reorganization induced by Ga doping in the preceding section, the
\(50\ \text{mV}\) maps at \(E=0\) closely reproduce the zero-bias maps evaluated at
\(+21.6\ \text{meV}\). Thus, the roughly \(22\ \text{meV}\) spectral downshift
accounts for most of the near-halving of TMR under bias.

The electrostatic response at \(50\ \text{mV}\) (\figref{fig-4}(d)) accounts for the
asymmetry of this shift. Relative to zero bias, the planar-averaged Hartree potential
changes by the imposed \(-25\ \text{meV}\) in the left electrode and \(+25\ \text{meV}\)
in the right electrode, yet remains at approximately \(-23\) to \(-24\ \text{meV}\)
throughout the BN barrier. Layer-averaged orbital onsite energy shifts follow the same asymmetric
profile: they remain between \(-25\) and \(-23\ \text{meV}\) across the left contact and
BN barrier, and rise progressively across the four Mn\(_3\)Ge layers adjacent to the
barrier on the right side from \(-20.5\) to \(-2.1\ \text{meV}\). Hence, the electrostatic
potential drop is spatially nonuniform. Under reversed bias (\(-50\ \text{mV}\)), the BN barrier still exhibits an almost
identical negative Hartree shift, and the corresponding average transmission spectra
nearly coincide (Supplemental Material \cite{SupplementalMaterial}). Taken together, this asymmetric, even-parity
electrostatic response indicates that a symmetric bias voltage perturbs the electronic
structure of the device through a nonequilibrium interfacial screening effect. This causes
a downward shift in the potential energy of the central scattering region, which in turn
affects the transmission spectrum.

\subsection{\label{sec-results-texture}Sublattice spin texture from the bulk to the contact
layers}

\begin{figure*}[tbp]
\includegraphics[width=\linewidth,height=0.76\textheight,keepaspectratio]{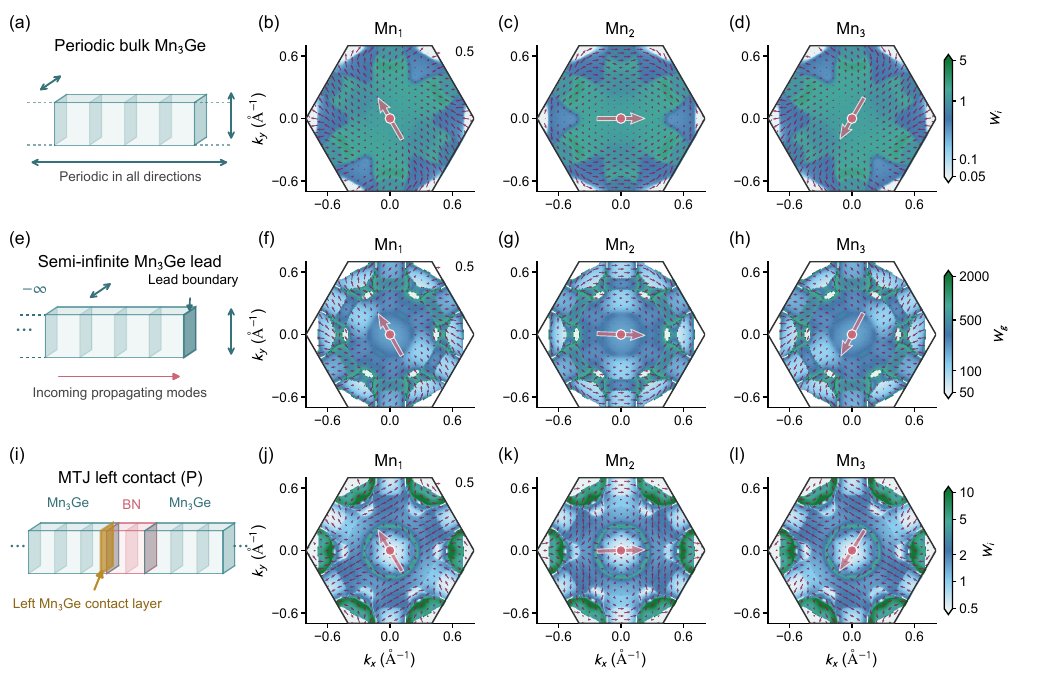}
\caption{\label{fig-5}(a,e,i) Schematics of fully periodic bulk Mn\(_3\)Ge, a semi-infinite Mn\(_3\)Ge left lead
and the MTJ left contact, respectively. The gold plane and arrow in (i) identify the left
Mn\(_3\)Ge contact layer. (b--d) Bulk spin textures, (f--h) spin textures of the incoming
lead modes and (j--l) contact-layer spin textures, with Mn\(_1\), Mn\(_2\), and Mn\(_3\)
arranged from left to right in each row. The lead and contact textures correspond to the P
junction configuration. Background pseudocolor maps represent the sublattice-resolved
weights \(W\) on the full native momentum grids; each row uses its own logarithmic scale.
Small burgundy arrows show the in-plane mean spins. The large rose arrows indicate the
in-plane directions of the full-grid weighted spin sums and share a common display
length.}
\end{figure*}

We examine how the electrode magnetic order persists into the scattering device by
resolving the wave functions across Mn sublattices. \Figref{fig-5} compares the
sublattice-resolved spin textures in three successive environments across the three
magnetic sublattices Mn\(_1\)--Mn\(_3\): the fully periodic bulk crystal
(\figref{fig-5}(a--d)), the incoming propagating modes of the semi-infinite left Mn\(_3\)Ge
lead (\figref{fig-5}(e--h)), and the left Mn\(_3\)Ge contact layer of the P-state tunnel
junction (\figref{fig-5}(i--l)). Following \eqnref{eq-lead-mode-spin}, the background
logarithmic pseudocolor map in each momentum-resolved panel displays the sublattice weight
\(W_i(\mathbf{k}_{\parallel})\), the small burgundy arrows show the sublattice mean
in-plane spin \(\mathbf{s}_i(\mathbf{k}_{\parallel})\), and the central rose arrow
indicates the in-plane direction of the full-zone weighted spin sum
\(\sum_{\mathbf{k}_{\parallel}}\mathbf{V}_i(\mathbf{k}_{\parallel})\).

Across all three environments, the sublattice weight maps exhibit slightly broken sixfold
rotational symmetry: on the six-lobe petal pattern surrounding \(\Gamma\), each Mn
sublattice lacks one opposing pair of lobes along a specific axis, and this missing axis
rotates sequentially by \(120^\circ\) from Mn\(_1\) to Mn\(_2\) to Mn\(_3\), whereas
summing over all three sublattices restores sixfold symmetry. Although the overall weight
magnitudes remain comparable across Mn\(_1\)--Mn\(_3\), this directional anisotropy
separates the three magnetic sublattices in momentum space, consistent with recent
sublattice-resolved analyses of octupole-driven spin-transfer torque
\cite{kang_octupole_2026}. Remarkably, the noncollinear \(120^\circ\) spin texture itself
remains intact from the bulk crystal through the propagating lead modes into the
interfacial contact layer. In all three rows, the central rose arrows point closely along
the \(\tau_-\) reference axes, with small residual angular deviations below \(3^\circ\),
that likely arise from finite reciprocal-space sampling and numerical error. This persistent \(\tau_-\) 
alignment inside the device is directly consistent with the bulk Fermi-level result 
in \figref{fig-1}(e), where the conducting states of a \(\tau_+\)-ordered crystal carry 
a net projection favoring \(\tau_-\).

In the absence of spin-orbit coupling and within the coplanar regime of the bulk crystal
and semi-infinite leads, spin-space-group symmetry \cite{xiao_spinspace_2024} ensures that reversing
the exchange splitting on one side is equivalent to a \(\pi\) spin rotation about the
out-of-plane \(z\) axis. Consequently, switching from P to AP leaves the
bulk and lead weight distributions invariant while strictly reversing their in-plane spin
textures. And thus, paired left- and right-going lead modes at the same
\(\mathbf{k}_{\parallel}\) and energy are mutually orthogonal. Extending this comparison
across the three-layer BN barrier to the right Mn\(_3\)Ge contact layer, evaluated from
the transmitting eigenchannels (detailed maps and angles for both contacts in the
Supplemental Material \cite{SupplementalMaterial}), shows that the P-state texture largely preserves its \(120^\circ\)
\(\tau_-\) orientation while its local spectral weight and net spin magnitude attenuate
noticeably. In the AP state, by contrast, the right-contact spin texture reverses broadly
toward the opposite \(\tau_+\) orientation, but not strictly. Competition between the
left-injected states carrying \(\tau_-\) texture and the reversed exchange field of the
right electrode introduces pronounced angular deflection and strongly suppresses the net
in-plane spin coherence. 

\subsection{\label{sec-results-sublattice}Sublattice-resolved transmission allocation}

\begin{figure*}[tbp]
\includegraphics[width=\linewidth,height=0.76\textheight,keepaspectratio]{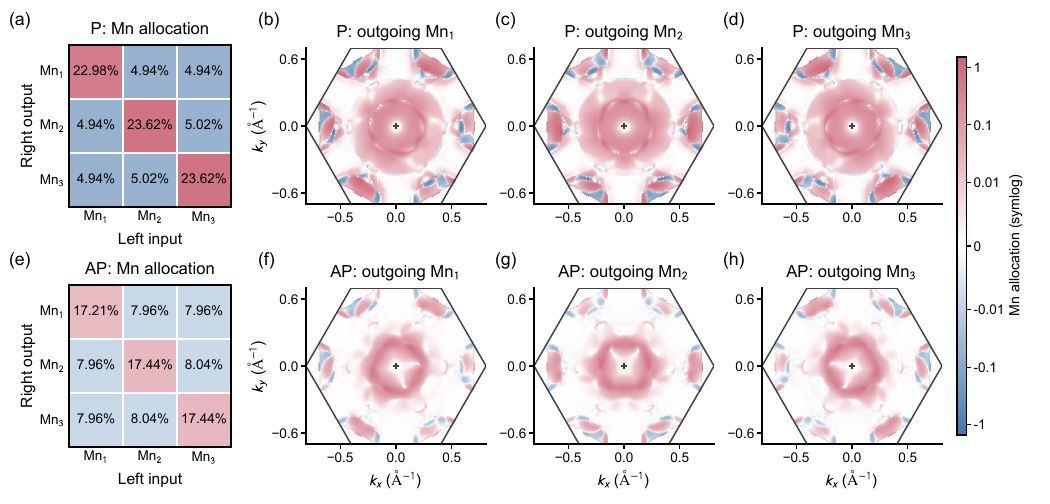}
\caption{\label{fig-6}(a,e) Brillouin-zone-integrated Mn sublattice-pair transmission allocation shares for P and AP, respectively,
normalized by the nine-entry Mn total. Matrix rows denote right-output sublattices and
columns left-input sublattices; white marks the equal-share reference of 1/9.
(b--d) Momentum-resolved contributions to the outgoing Mn\(_1\), Mn\(_2\), and
Mn\(_3\) sublattices in the P configuration, obtained by summing the Mn-to-Mn allocation
matrix over the three incident Mn sublattices. (f--h) Corresponding outgoing
contributions in the AP configuration. All panels are evaluated at the Fermi energy of the
baseline junction.}
\end{figure*}

To quantify how tunneling current is distributed across individual pairs of magnetic
sublattices in the full junction, we evaluate the Mulliken-like transmission allocation
defined in \eqnref{eq-mulliken-broadening} and \eqnref{eq-mulliken-transmission} for the
baseline three-layer BN device. Writing
\(F_{ba}(\mathbf{k}_{\parallel}) \equiv T_{a\rightarrow b}^{\mathrm{M}}(E_F, \mathbf{k}_{\parallel})\)
for the signed allocation from left-electrode input Mn sublattice \(a\) to right-electrode
output Mn sublattice \(b\), we restrict attention to the nine Mn-to-Mn entries, excluding Ge-related
contributions. This is because Ge is non-magnetic, so Ge-related contributions on TMR are overall neutral, 
with only a negligible bias toward the P state or AP state. Figures~\ref{fig-6}(a) and \ref{fig-6}(e) report the
resulting \(3\times3\) matrices integrated over the full Brillouin zone and normalized by
each state's nine-entry Mn total. In the P state (\figref{fig-6}(a)), the three diagonal
intrasublattice entries account for \(70.2\%\) of the Mn total, whereas each of the six
off-diagonal intersublattice entries contributes roughly \(5\%\);
on a per-pair basis, the diagonal mean is \(4.71\) times the off-diagonal mean. In the AP
state (\figref{fig-6}(e)), the diagonal share drops to
\(52.1\%\), while each of the six off-diagonal entries rises nearly uniformly to roughly
\(8\%\), summing to \(47.9\%\) and lowering the per-pair diagonal-to-off-diagonal ratio to
\(2.18\). 

Because the three Mn sublattices are nearly equivalent by symmetry, renormalizing each
receiving row of the \(3\times 3\) share matrix defines the conditional transmission
weights received by a given Mn sublattice: an intrasublattice weight \(w_1\) and a
single-pair intersublattice weight \(w_2 = (1 - w_1)/2\) from each of the other two
sublattices, satisfying \(w_1 + 2w_2 = 1\). From \figref{fig-6}(a) and \figref{fig-6}(e),
\((w_1, w_2)\) equals \((0.702, 0.149)\) in P and \((0.521, 0.240)\) in AP. In the
three-sublattice model of octupole-driven spin-transfer torque (OTT)
\cite{kang_octupole_2026}, \(120^\circ\) cancellation among the sublattice spin
polarizations (\(\mathbf{p}_2 + \mathbf{p}_3 = -\mathbf{p}_1\)) yields a net staggered
torque governed by \(\eta(\beta_1 - \beta_2)\), where \(\eta\) is the octupolar sublattice
polarization and \(\beta_1 - \beta_2\) is the efficiency difference between
intrasublattice and single-pair intersublattice transfer. Under the same \(120^\circ\)
cancellation geometry, our row-normalized weight contrast \(w_1 - w_2\) equals \(0.553\)
in P and \(0.281\) in AP---well below the pure intrasublattice limit \(w_1 - w_2 = 1\)
assumed in idealized modeling, owing to roughly \(30\%\) (P) and \(48\%\) (AP)
intersublattice mixing induced by interface and barrier scattering. Combined with the
smaller bulk octupolar polarization \(|P_\tau(E_F)| = 0.315\) compared
with that of 0.53 for PtMn\(_3\) \cite{kang_octupole_2026}, this substantial
intersublattice mixing indicates a lower effective OTT efficiency
in Mn\(_3\)Ge/BN junctions, and thus a potentially higher switching current.

To inspect the momentum distribution underlying these integrated shares,
\figref{fig-6}(b--d) and \figref{fig-6}(f--h) map the outgoing allocation to each receiving Mn
sublattice,
\(R_b(\mathbf{k}_{\parallel}) = \sum_{a\in\mathrm{Mn}} F_{ba}(\mathbf{k}_{\parallel})\),
in the P and AP configurations, respectively. In P (\figref{fig-6}(b--d)), each map is dominated near \(\Gamma\) by an anisotropic
elliptical positive distribution flanked by alternating positive and negative pockets near
the outer zone boundary; in AP (\figref{fig-6}(f--h)), the central positive weight reshapes
into a more compact, curved horn-like pattern while the outer boundary pockets become
noticeably weaker. As is evident from \figref{fig-6}(b--d) and \figref{fig-6}(f--h), the three
outgoing maps differ strongly at specific \(\mathbf{k}_{\parallel}\), demonstrating that
the three receiving Mn sublattices experience distinct transverse-momentum distributions
of the transmitted wave functions. Moreover, successive counterclockwise \(120^\circ\)
reciprocal-space rotations along
\(\mathrm{Mn}_1 \rightarrow \mathrm{Mn}_2 \rightarrow \mathrm{Mn}_3 \rightarrow \mathrm{Mn}_1\)
map the three outgoing patterns onto one another with high accuracy. Thus, the
\(120^\circ\)-rotated sublattice-momentum selectivity observed from the bulk to the
contact layers (\figref{fig-5}) persists directly into the transmitted current
distribution received by each Mn sublattice.

\subsection{\label{sec-discussion}Discussion}
The classic Julli\`{e}re-type two-channel model successfully explained the mechanism of TMR generation in ferromagnetic magnetic tunnel junctions \cite{julliere_tunneling_1975},
but it is not applicable to the noncollinear antiferromagnetic tunnel junction systems we calculated. 
Although \(|\mathbf{P}_{\mathrm{spin}}|\) qualitatively tracks the energy trend of
\(\mathrm{TMR}(E)\), this formulation structurally forbids negative local contrast
(\(T_{\mathrm{AP}} > T_{\mathrm{P}}\)) and fails across all tested geometries: even when
effective barrier thickness is tuned to match the baseline \(146\%\) TMR, its transmission spectrum in momentum space is 
smoother and differs significantly from the results obtained by NEGF, and it cannot
reproduce either the \(716\%\) TMR at \(3.4\ \text{\AA}\) or the pattern of five-layer BN (see Supplemental Material \cite{SupplementalMaterial}).

Furthermore, the extraordinary tunneling magnetoresistance (ETMR) picture
\cite{gurung_spinpolarization_2024} focuses on the electrode spin polarization
together with barrier-attenuation matching. In this picture, the ETMR ratio
increases with the spin polarization and diverges when the polarization reaches
unity. The numerical trends of our calculated results can be accounted
for by ETMR, but this agreement is not strict. The transmission block \(t\) obtained
from scattering-state calculations resolves the transmission into the propagating
modes of the electrodes. AP transport depends far more strongly on multimode
transmission than P transport, and a larger number of propagating lead modes
favors AP transmission; nevertheless, appreciable AP transmission still persists
even in single-mode (\(N=1\)) regions where the spin polarization is strictly
unity. Moreover, same-mode transmission still accounts for a
substantial share of AP transport (see Supplemental Material \cite{SupplementalMaterial} for full mode-count
statistics, lead-mode orthogonality analysis, and spin-orbit coupling checks).
Real-junction transport is therefore governed jointly by electrode states, interfacial
hybridization, and Bloch-to-evanescent symmetry compatibility across the barrier
\cite{butler_spin_2001, dong_tunneling_2022, gurung_spinpolarization_2024}, indicating
that symmetry-resolved evanescent-state matching merits further investigation in
noncollinear AFMTJs.

Finally, the Mulliken-like decomposition defined in this work successfully partitions the contributions of the total transmission under different projections,
but it is only applicable to the case of relatively weak coherent broadening of electrode 
orbitals. Because sublattice projectors \(P_A\) generally do not commute with
the electrode broadenings \(\Gamma_\alpha\) and Green's function \(G^r\) in the coherent
Caroli trace, exact linear additivity (\(\sum_{A,B} T_{A\rightarrow B}^{\mathrm{M}} = T\))
and strict positivity cannot be enforced simultaneously. Indeed, separating each
allocation into its nonnegative direct block and signed cross-block remainder reveals
severe positive--negative cancellation, ranging from several hundred percent in the
baseline junction to thousands of percent in control structures, where individual Mn
shares can turn negative or exceed \(100\%\) (see Supplemental Material \cite{SupplementalMaterial}). 
As long as the direct block does not dominate, an individual Mulliken-like entry reflects coherent 
cross-block interference in the transport process rather than independent channel transmission.
Thus, the OTT efficiency estimates in \secref{sec-results-sublattice} are only qualitative indicators.

\section{\label{sec-conclusion}Conclusion}

In this work, we present first-principles DFT-NEGF quantum-transport calculations and sublattice-resolved
analyses; we have established the microscopic origin and tunability of magnetoresistance
in noncollinear antiferromagnetic Mn\(_3\)Ge/BN/Mn\(_3\)Ge tunnel junctions. The baseline
three-layer BN junction exhibits strongly momentum-selective tunneling
(\(\mathrm{TMR}(E_F) = 146\%\)), with localized \(\Delta T < 0\) regions carrying \(31\%\)
of the antiparallel current, whereas a five-layer barrier (\(63\%\)) and a
\(3.4\ \text{\AA}\) interface (\(716\%\)) expose the competing effects of
\(\Gamma\)-centered barrier filtering and interfacial hybridization. Ga substitution
reshapes the transmission nonrigidly and tunes the \(100\ \text{K}\) conductance TMR
nonmonotonically to \(201\%\) at Mn\(_3\)Ge\(_{0.75}\)Ga\(_{0.25}\), while a symmetric
\(50\ \text{mV}\) bias reduces the \(100\ \text{K}\) \(I/V\) TMR from \(81.6\%\) to
\(42.3\%\) mainly via an asymmetric \(\sim 22\ \text{meV}\) spectral downshift under a
nonuniform electrostatic response. Across the device, the \(120^\circ\) \(\tau_-\) spin
texture persists within \(3^\circ\) from the bulk to the contact layer, and Mn-to-Mn
transmission allocations favor intrasublattice channels more strongly in P (\(70.2\%\),
\(w_1 - w_2 = 0.553\)) than in AP (\(52.1\%\), \(w_1 - w_2 = 0.281\)) with
\(120^\circ\)-rotated outgoing textures, although sizable intersublattice mixing may limit
octupole-driven torque efficiency.

\begin{acknowledgments}
This work was supported by the Key Research and Development Program of Shandong Province
(Grant No. 2023CXPT055), the National Natural Science Foundation of China (Grant No.
T2394472), the National Key R\&D Program of China (Grant Nos. 2022YFA1402604 and
2025YFA1411003), the Taishan Scholars Program, the International Collaboration Project
(Grant No. B16001), the Fundamental Research Funds for the Central Universities of China,
and the Key Technology Research and Industrialization Program of Qingdao (Grant No.
24-1-2qljh-17-gx).
\end{acknowledgments}

\section*{Data and Code Availability}

The data that support the findings of this article are openly available on Zenodo
\cite{wen_data_2026}. The tight-binding \cite{wen_tbmodel_2026} and NEGF
\cite{wen_negf_2026} analysis codes developed for this study are also openly available on
Zenodo.

\bibliography{ref}
\end{document}


\renewcommand*{\thesection}{S\arabic{section}}
\renewcommand*{\thesubsection}{\thesection.\arabic{subsection}}
\renewcommand*{\thefigure}{S\arabic{figure}}
\renewcommand*{\thetable}{S\arabic{table}}
\renewcommand*{\theequation}{S\arabic{equation}}

\title{Supplemental Material: \PaperTitle}
\PaperAuthors
\date{\today}
\maketitle

\section{\label{sec-s1}Core Extended Results}


\subsection{\label{sec-s1-1}\texorpdfstring{Full transmission spectra at high-symmetry and \(Q\)
points}{Full transmission spectra at high-symmetry and Q points}}

\begin{figure}[!hbp]
\includegraphics[width=0.64\linewidth,height=0.45\textheight,keepaspectratio]{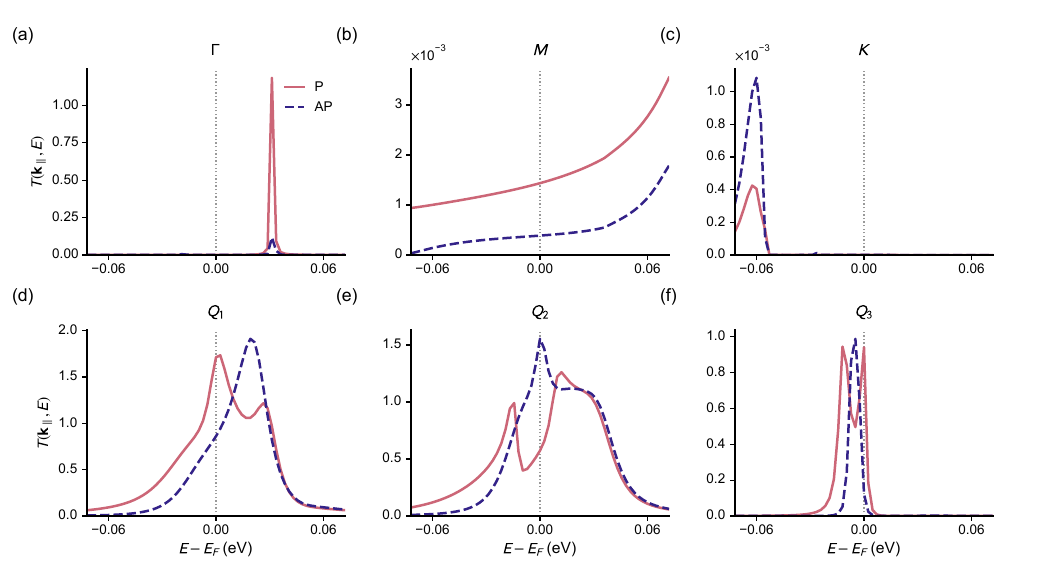}
\caption{\label{fig-s1} (a--c) Parallel (P, solid rose) and
antiparallel (AP, dashed indigo) spectra at \(\Gamma = (0,0)\), \(\mathrm{M} = (1/2,0)\),
and \(\mathrm{K} = (1/3,1/3)\) on the native \(120\times120\) mesh
(\(2.4\ \text{meV}\) step). (d--f) Corresponding spectra at
\(Q_1 = (0,1/6)\), \(Q_2 = (1/10,3/40)\), and \(Q_3 = (1/4,1/2)\). Panels use independent
linear vertical scales.}
\end{figure}

\Figref{fig-s1} shows the zero-bias transmission spectra over
\(E - E_F \in [-0.072, +0.072]\ \text{eV}\) at the high-symmetry points \(\Gamma\),
\(\mathrm{M}\), and \(\mathrm{K}\) together with the three interior points
\(Q_1\)--\(Q_3\) marked in Fig.\nobreakspace{}2(c) of the main text. At the Fermi energy,
transmission is negligible at \(\Gamma\) and \(\mathrm{K}\) and remains on the \(10^{-3}\)
scale across the window at \(\mathrm{M}\), whereas \(Q_1\)--\(Q_3\) all reach order-unity
transmission with contrasting magnetic preferences: \(Q_1\) and \(Q_3\) favor the parallel
state while \(Q_2\) favors the antiparallel state. Across energy, every sampled wave
vector except \(\mathrm{M}\) displays narrow, meV-scale resonances whose peak energies,
widths, and P/AP ordering differ sharply from one momentum to another. For example,
\(\Gamma\) exhibits an isolated narrow spike at \(+31.2\ \text{meV}\), while \(Q_3\) shows
tightly spaced single-mode peaks just below \(E_F\) where the local contrast reverses sign
over a few meV. These narrow, strongly momentum-dependent line shapes directly underlie
the rapid energy variation of \(\mathrm{TMR}(E)\) and show that tunneling cannot be
described as a uniform collective band shift.

\clearpage

\subsection{\label{sec-s1-2}\texorpdfstring{Energy-shifted transmission comparisons for \(x = 0.80\) and
\(V = 50\ \text{mV}\)}{Energy-shifted transmission comparisons for x = 0.80 and V = 50 mV}}

\begin{figure}[!hbp]
\includegraphics[width=0.66\linewidth,height=0.46\textheight,keepaspectratio]{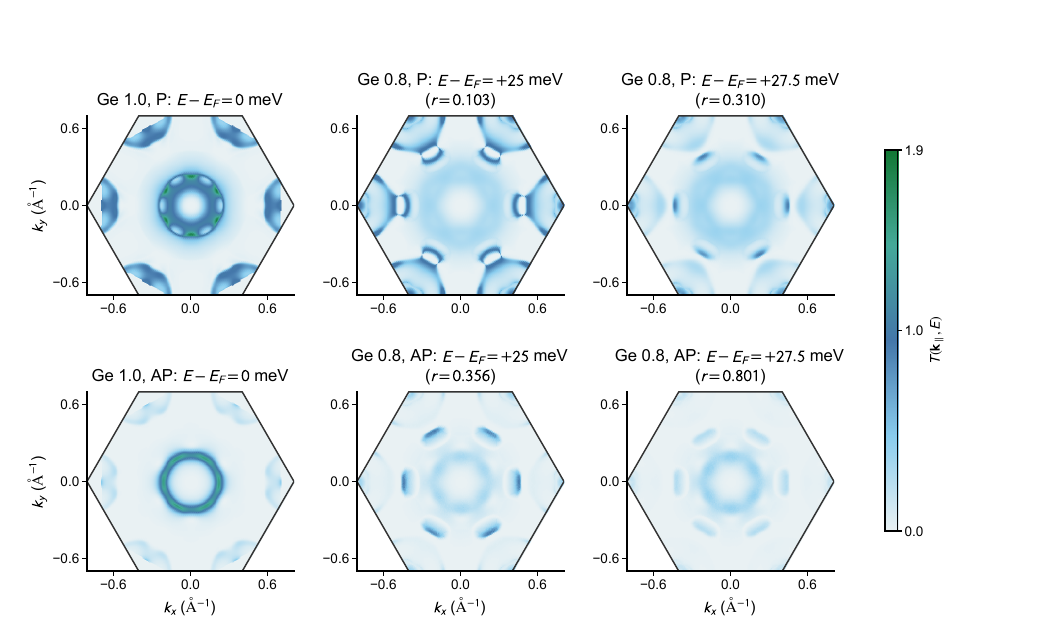}
\caption{\label{fig-s2} Top and bottom rows show P and AP maps on the
\(160\times160\) mesh over a common linear color scale (\(0\text{--}1.9\)), comparing the
unsubstituted \(x = 1.00\) reference at \(E = E_F\) against \(x = 0.80\) slices shifted by
\(+25.0\) and \(+27.5\ \text{meV}\). Parenthetical \(r\) values report full-periodic-grid
Pearson correlations against the first column.}
\end{figure}

\begin{figure}[!hbp]
\includegraphics[width=0.66\linewidth,height=0.46\textheight,keepaspectratio]{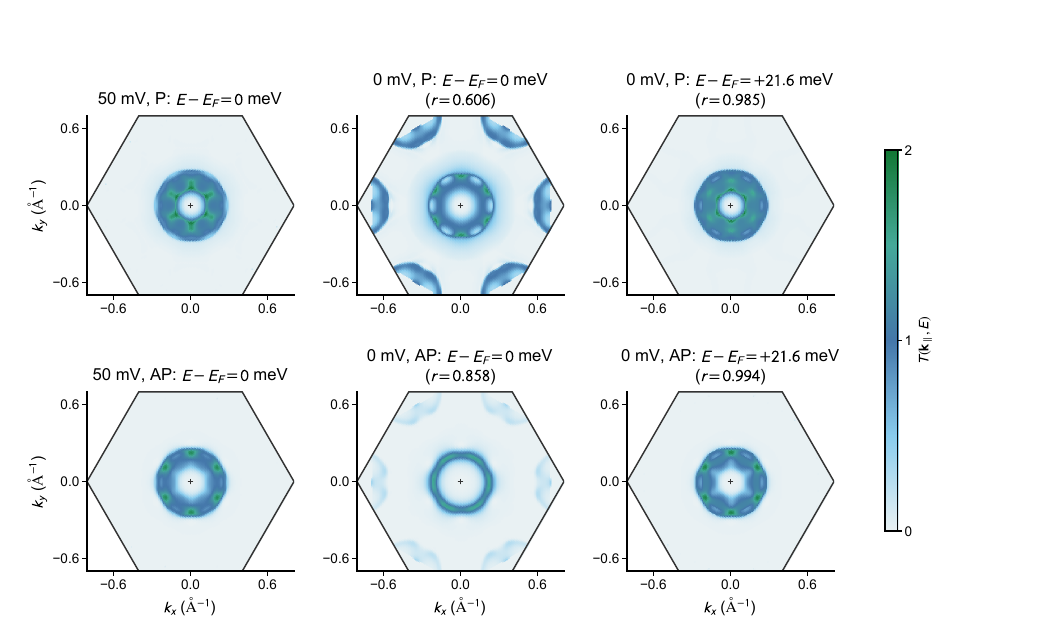}
\caption{\label{fig-s3} Top and bottom rows show P and AP maps on the \(120\times120\) mesh over
a common linear color scale (\(0\text{--}2.0\)), comparing the target \(50\ \text{mV}\)
map at \(E = E_F\) against the zero-bias map at \(E = E_F\) and at
\(E - E_F = +21.6\ \text{meV}\). Parenthetical \(r\) values report full-periodic-grid
Pearson correlations relative to the first column.}
\end{figure}

Figures~\ref{fig-s2} and \ref{fig-s3} contrast how Ga substitution and symmetric finite bias
modify the momentum-resolved transmission maps after compensating for their global
spectral energy offsets. For Ga-substituted Mn\(_3\)Ge\(_{0.80}\)Ga\(_{0.20}\)
(\figref{fig-s2}), shifting the maps upward by \(+25.0\) or \(+27.5\ \text{meV}\) to align
the global spectral maximum fails to reproduce the unsubstituted \(x = 1.00\) Fermi-level
distribution: the parallel pattern remains weakly correlated, with Pearson coefficients of
\(r = 0.103\) and \(0.310\), and although the antiparallel pattern reaches a higher
correlation of \(r = 0.801\) at \(+27.5\ \text{meV}\), its average intensity drops to less
than half of the \(x = 1.00\) reference, confirming genuine nonrigid reorganization across
reciprocal space. By contrast, under a symmetric \(50\ \text{mV}\) bias (\figref{fig-s3}),
evaluating the zero-bias maps at \(+21.6\ \text{meV}\) closely reproduces both the P and
AP \(50\ \text{mV}\) Fermi-level distributions with correlations of \(0.985\) and
\(0.994\) and nearly matched amplitudes. Consistently, applying a rigid
\(-21.6\ \text{meV}\) shift to the zero-bias spectra lowers the \(100\ \text{K}\) Landauer
TMR from the frozen zero-bias benchmark of \(81.3\%\) to \(45.5\%\), accounting for nearly
all of the reduction to the full self-consistent \(50\ \text{mV}\) value of \(42.3\%\).

\subsection{\label{sec-s1-3}Sublattice-resolved spin textures at both MTJ contact layers}

\begin{figure}[!hbp]
\includegraphics[width=0.72\linewidth,height=0.52\textheight,keepaspectratio]{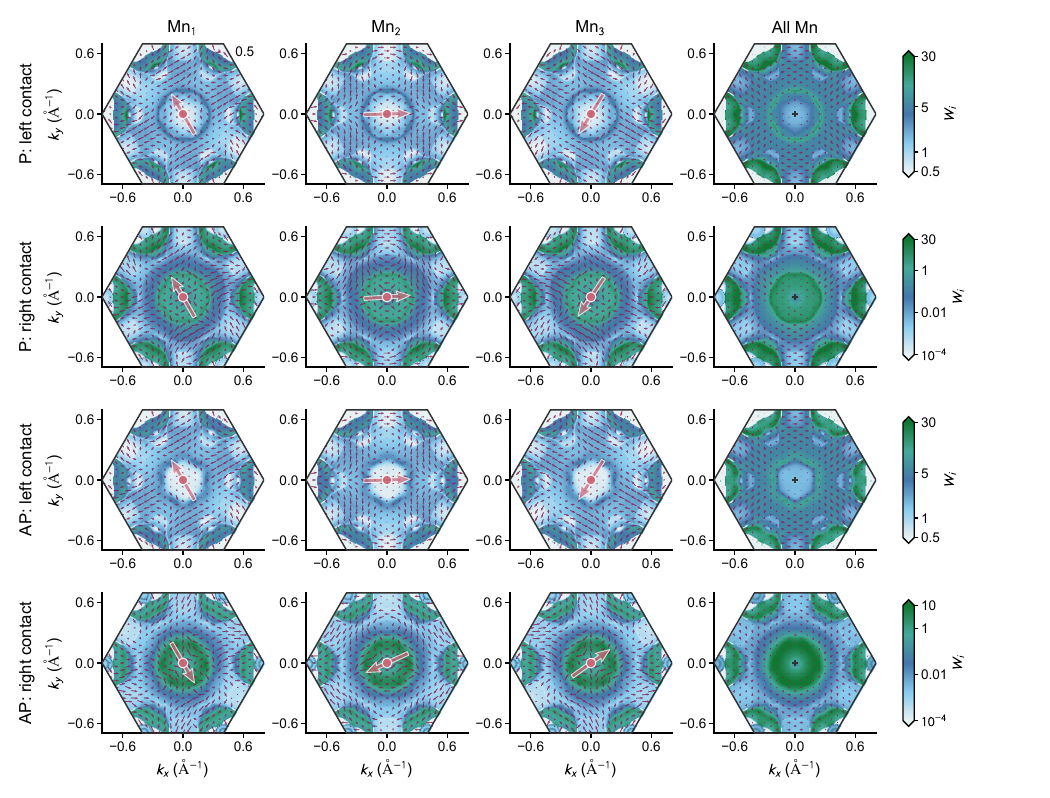}
\caption{\label{fig-s4}
Rows from top to bottom show the P left contact (log weight scale \(0.5\text{--}30\)), P
right contact (\(10^{-4}\text{--}30\)), AP left contact (\(0.5\text{--}30\)), and AP right
contact (\(10^{-4}\text{--}10\)); columns show Mn\(_1\), Mn\(_2\), Mn\(_3\), and their
combined sum All Mn at zero bias and \(E_F\). Pseudocolor maps indicate raw atomic-orbital
sublattice weights, small burgundy arrows denote local in-plane mean spins, and central
rose arrows mark the directions of the full-zone weighted spin sums.}
\end{figure}

\Figref{fig-s4} compares the raw atomic-orbital sublattice spin textures at the two
interfacial Mn\(_3\)Ge contact layers of the baseline junction at zero bias and \(E_F\).
Both the P and AP states are shown for the left and right Mn\(_3\)Ge contact layers. At
the left contact layer, both magnetic configurations preserve essentially the same
\(120^\circ\) \(\tau_-\) orientation found in the bulk and lead modes, with net sublattice
azimuths remaining within \(2^\circ\) of the \(\tau_-\) reference axes. Across the
three-layer BN barrier at the right Mn\(_3\)Ge contact layer, the P-state texture largely
preserves this \(\tau_-\) orientation within \(4^\circ\) while its local spectral weight
attenuates markedly. In the AP state, the right-contact texture reverses broadly toward
the opposite \(\tau_+\) orientation of the right electrode, yet does not invert rigidly:
while Mn\(_1\) stays closely reversed, Mn\(_2\) and Mn\(_3\) deflect by roughly
\(24^\circ\) from the ideal \(\tau_+\) axes and the net in-plane spin coherence drops by
an order of magnitude. This behavior may be closely associated with competition across the
barrier between left-injected \(\tau_-\)-textured states and the reversed exchange
environment of the right electrode, though identifying a single definitive microscopic
mechanism requires further study.

\clearpage

\subsection{\label{sec-s1-4}Propagating lead modes and mode-resolved transmission}

\begin{figure}[!hbp]
\includegraphics[width=0.70\linewidth,height=0.45\textheight,keepaspectratio]{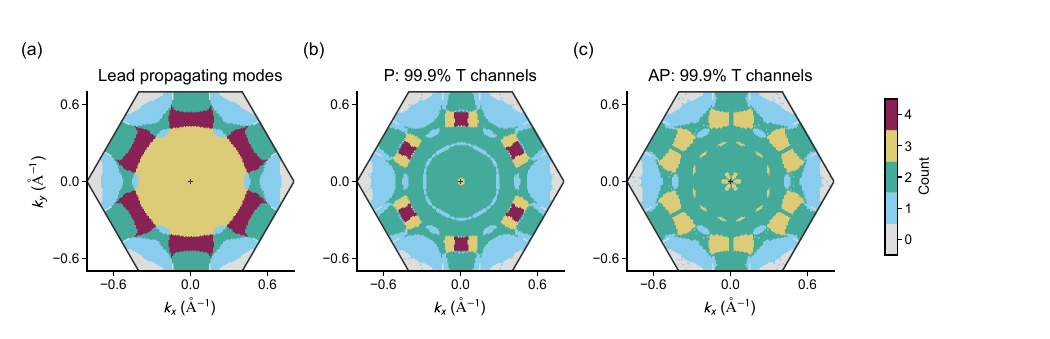}
\caption{\label{fig-s5} (a) Number of propagating modes \(N\) per Mn\(_3\)Ge
electrode, identical for left and right leads in both P and AP. (b,c) Minimum
number of descending-ordered NEGF eigenchannels accounting for \(99.9\%\) of total
transmission (\(N_{99.9\%}\)) in P and AP at zero bias and \(E_F\) on the \(120\times120\)
mesh.}
\end{figure}

\begin{figure}[!hbp]
\includegraphics[width=0.62\linewidth,height=0.44\textheight,keepaspectratio]{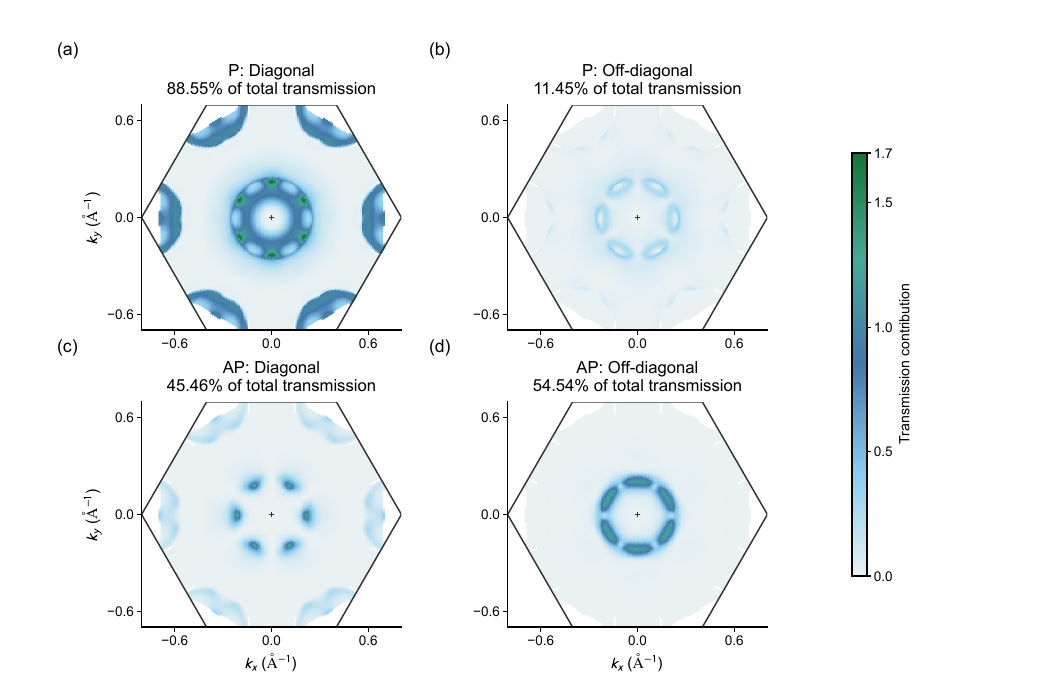}
\caption{\label{fig-s6} (a,b) P-state mode-diagonal (\(88.55\%\)) and mode-off-diagonal
(\(11.45\%\)) contributions at zero bias and \(E_F\) on the \(120\times120\) mesh.
(c,d) Corresponding AP-state mode-diagonal (\(45.46\%\)) and mode-off-diagonal
(\(54.54\%\)) contributions on the same linear color scale (\(0\text{--}1.7\)), with only
zero-transmission gapped points left blank.}
\end{figure}

\Figref{fig-s5} compares the single-electrode propagating-mode count
\(N(\mathbf{k}_{\parallel})\) against the minimum number of NEGF transmission
eigenchannels \(N_{99.9\%}\) required to capture \(99.9\%\) of total transmission at
\(E_F\). Algebraically, the number of active transmission channels is bounded by the
propagating-mode counts of the two leads, \(\mathrm{rank}(t) \le \min(N_L, N_R)\), with
equality holding if and only if the transmission block \(t\) has full rank. Because the
left and right Mn\(_3\)Ge electrodes are identical at zero bias, \(N_L = N_R = N \le 4\)
in both P and AP. In the tunnel junction, barrier attenuation suppresses weakly
transmitting channels so that \(N_{99.9\%}\) is typically smaller than \(N\). In
particular, although \(N = 4\) occurs over a sizable region of the Brillouin zone,
tunneling is almost everywhere dominated by one to three eigenchannels, and zero AP points
require four channels to reach \(99.9\%\) of \(T\).

\clearpage
\begin{figure}[!hbp]
\includegraphics[width=0.66\linewidth,height=0.44\textheight,keepaspectratio]{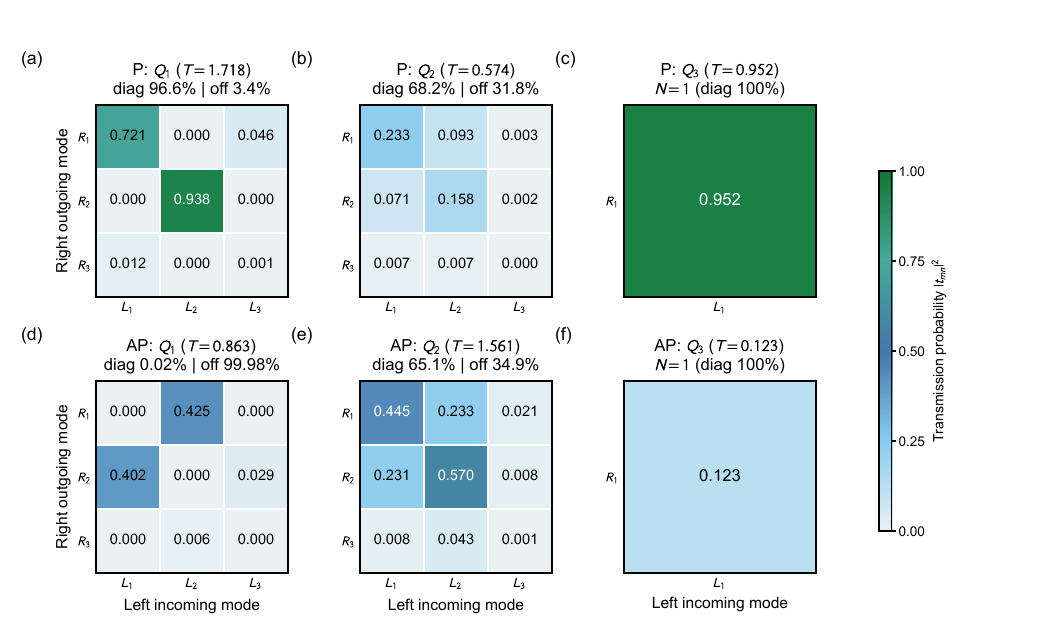}
\caption{\label{fig-s7} (a--c) P-state probability matrices from left
incoming mode \(L_n\) to right outgoing mode \(R_m\) at \(Q_1\), \(Q_2\), and \(Q_3\),
extracted from the same aligned scattering matrices as \figref{fig-s6}. (d--f)
Corresponding AP-state matrices. Titles state total transmission \(T\) and the diagonal
versus off-diagonal shares.}
\end{figure}

Decomposing the Bloch-root-aligned transmission block \(t\) into its mode-diagonal part
\(T_{\mathrm{diag}} = \sum_n |t_{nn}|^2\) and mode-off-diagonal part
\(T_{\mathrm{off}} = \sum_{m\neq n} |t_{mn}|^2\) (\figref{fig-s6}) shows that P transport
is strongly diagonal-dominated (\(88.55\%\) diagonal), whereas AP transport shifts heavily
toward intermode off-diagonal coupling, reaching \(54.54\%\) across the full zone and
\(67.53\%\) within multimode \(N \ge 2\) regions. This shift agrees qualitatively with the
ETMR picture in which antiparallel transport relies strongly on intermode scattering, yet
the persistence of \(45.46\%\) diagonal weight in AP, including finite AP transmission
across single-mode \(N = 1\) regions, shows that symmetry-selected diagonal pathways
survive barrier filtering. The representative probability matrices \(|t_{mn}|^2\) in
\figref{fig-s7} illustrate all three regimes directly: \(Q_1\) switches from nearly pure
diagonal transmission in P (\(96.6\%\)) to almost pure off-diagonal transmission in AP
(\(99.98\%\) off-diagonal), \(Q_2\) retains strong diagonal weight (\(65.1\%\)) even in
its AP-dominated state, and single-mode \(Q_3\) (\(N = 1\)) sustains finite diagonal AP
transmission (\(0.123\) vs.~\(0.952\) in P) without any intermode coupling.

\subsection{\label{sec-s1-5}Direct and remaining terms of the Mulliken-like decomposition}

\begin{figure}[!hbp]
\includegraphics[width=0.68\linewidth,height=0.48\textheight,keepaspectratio]{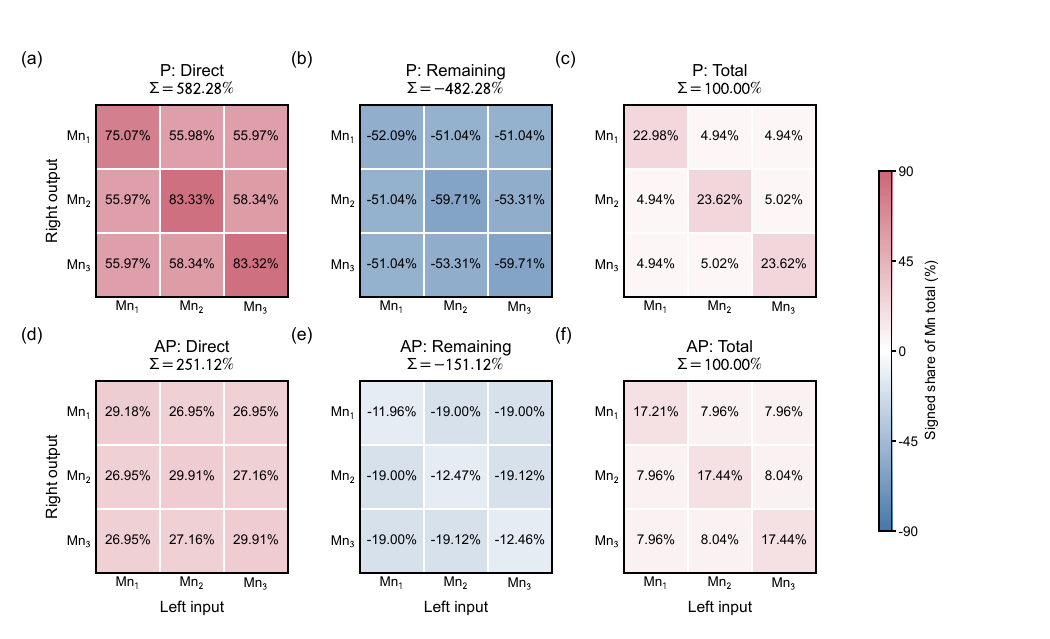}
\caption{\label{fig-s8} (a--c) P configuration. (d--f) AP
configuration. Columns display the nonnegative direct term, the signed cross-block
remaining term, and their sum (total allocation), each integrated over the
\(120\times120\) mesh at \(E_F\) and divided by the common P or AP nine-entry Mn total on
a shared zero-centered linear color scale.}
\end{figure}

\Figref{fig-s8} separates the Brillouin-zone-integrated nine-entry Mn total allocation of
the baseline junction into its nonnegative direct block and signed cross-block remaining
block, defined by \(\mathrm{remaining} = \mathrm{total} - \mathrm{direct}\) under each
state's common Mn total denominator so that exact cellwise additivity holds across all
three panels. Even in the baseline device, large positive direct totals (\(+582\%\) in P
and \(+251\%\) in AP) are offset by strongly negative cross-block remainders (\(-482\%\)
and \(-151\%\)). Comparing the direct and total blocks shows that coherent interference
reshapes the apparent sublattice selectivity dramatically. In the P state, intrasublattice
entries in the direct block still exceed intersublattice entries, yet the per-pair
diagonal-to-off-diagonal ratio drops from \(4.71\) in the total matrix to only \(1.42\) in
the direct block. In the AP state, diagonal preference nearly vanishes in the direct
block, where the per-pair ratio falls to \(1.10\) and the self-normalized diagonal share
is close to the uniform \(1/3\) baseline; thus, the residual diagonal preference seen in
the AP total allocation arises primarily from stronger negative cancellation on
off-diagonal pairs.

\clearpage

\section{\label{sec-s2}Computational Parameters and Numerical Validation}

\subsection{\label{sec-s2-1}Interface stacking and separation optimization}

\begin{figure}[!hbp]
\includegraphics[width=0.68\linewidth,height=0.48\textheight,keepaspectratio]{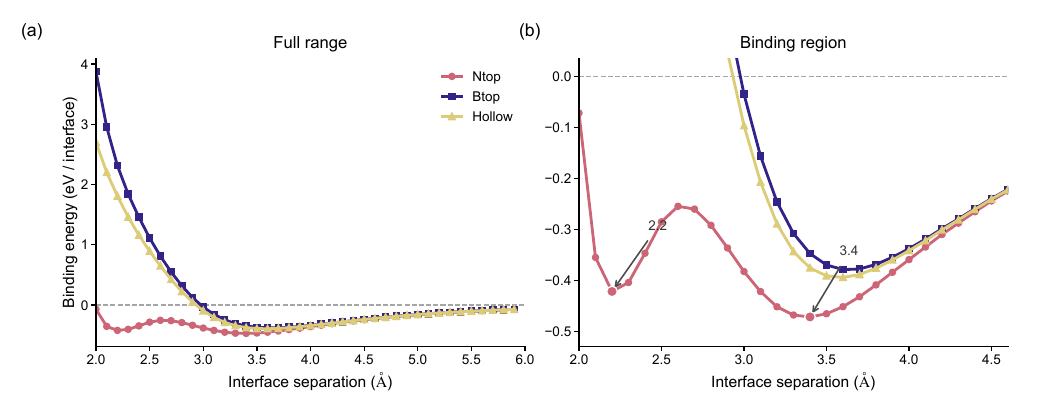}
\caption{\label{fig-s9}
(a) Full distance scan from \(2.0\) to \(5.9\ \text{\AA}\) (\(0.1\ \text{\AA}\)
steps) for N-top (rose circles), B-top (indigo squares), and hollow (sand triangles)
registries. (b) Enlarged view of the negative binding-energy window, marking the
two discrete local minima of the N-top curve at \(2.2\) and
\(3.4\ \text{\AA}\).}
\end{figure}

\Figref{fig-s9} presents the interface binding-energy scan for the N-top, B-top, and
hollow high-symmetry Mn\(_3\)Ge/BN interface registries over interfacial separations from
\(2.0\) to \(5.9\ \text{\AA}\) in steps of \(0.1\ \text{\AA}\). Across the attractive
basin, the N-top stacking lies lowest in energy overall and develops two discrete local
minima along the scanned curve: a stronger physisorption-like minimum of
\(-0.472\ \text{eV/interface}\) at \(3.4\ \text{\AA}\) and a secondary chemisorption-like
minimum of \(-0.422\ \text{eV/interface}\) at \(2.2\ \text{\AA}\), separated by a shallow
barrier. Although \(3.4\ \text{\AA}\) is lower on this single rigid-separation scan,
chemisorbed interfacial bonding near \(\sim 2\ \text{\AA}\) is commonly realized in
chemically grown or annealed BN tunnel junctions; accordingly, we adopt the N-top
\(2.2\ \text{\AA}\) geometry as the baseline junction and retain the \(3.4\ \text{\AA}\)
minimum as a weakly coupled control structure.

\subsection{\label{sec-s2-2}\texorpdfstring{Transverse \(k\)-mesh
convergence}{Transverse k-mesh convergence}}

\begin{figure}[!hbp]
\includegraphics[width=0.68\linewidth,height=0.48\textheight,keepaspectratio]{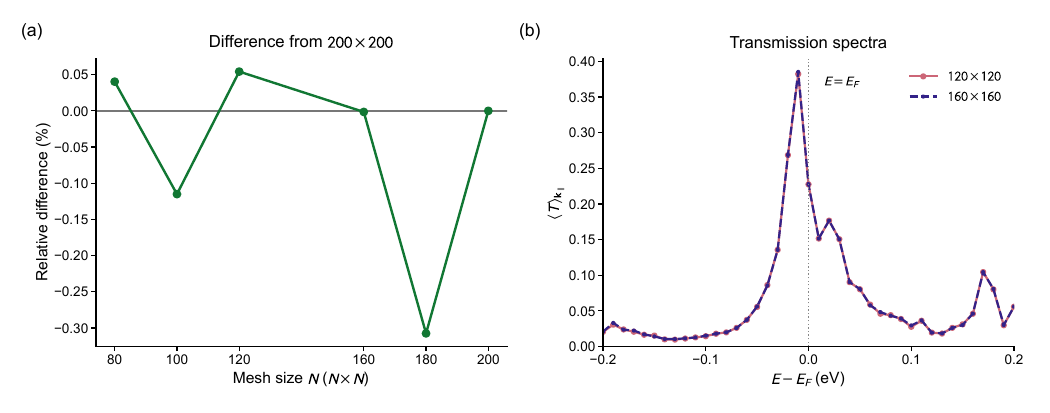}
\caption{\label{fig-s10} (a) Relative percentage deviation of the Brillouin-zone-averaged
Fermi-level transmission \(\langle T_N(E_F)\rangle\) across \(N \times N\) meshes
(\(N = 80\text{--}200\)) referenced to \(N = 200\). (b) Brillouin-zone-averaged
transmission spectra across \([-0.20, +0.20]\ \text{eV}\) (\(0.01\ \text{eV}\) steps)
comparing the \(120\times120\) (solid rose) and \(160\times160\) (dashed indigo)
meshes.}
\end{figure}

To assess reciprocal-space sampling convergence for the baseline junction, panel
(a) of \figref{fig-s10} compares the Brillouin-zone-averaged parallel transmission
at \(E_F\) across six uniform transverse meshes from \(80\times80\) to \(200\times200\).
Relative to the densest \(200\times200\) reference grid, all tested meshes lie within
\(0.31\%\) with minor nonmonotonic oscillation, and the deviation at \(120\times120\) is
already well below half a percent. Over the wider energy window
\(E - E_F \in [-0.20, +0.20]\ \text{eV}\) (panel (b) of \figref{fig-s10}), the
Brillouin-zone-averaged spectra computed on the \(120\times120\) and \(160\times160\)
meshes agree with a relative \(L_2\) difference of \(0.89\%\) and a correlation of
\(0.99994\). Thus, the \(120\times120\) mesh used for expensive bias, scattering-matrix,
and sublattice-allocation scans achieves near-quantitative convergence while preserving
computational tractability.

\subsection{\label{sec-s2-3}\texorpdfstring{Broadening-parameter \(\eta\) linear
extrapolation}{Broadening-parameter eta linear extrapolation}}

\begin{figure}[!hbp]
\includegraphics[width=0.66\linewidth,height=0.48\textheight,keepaspectratio]{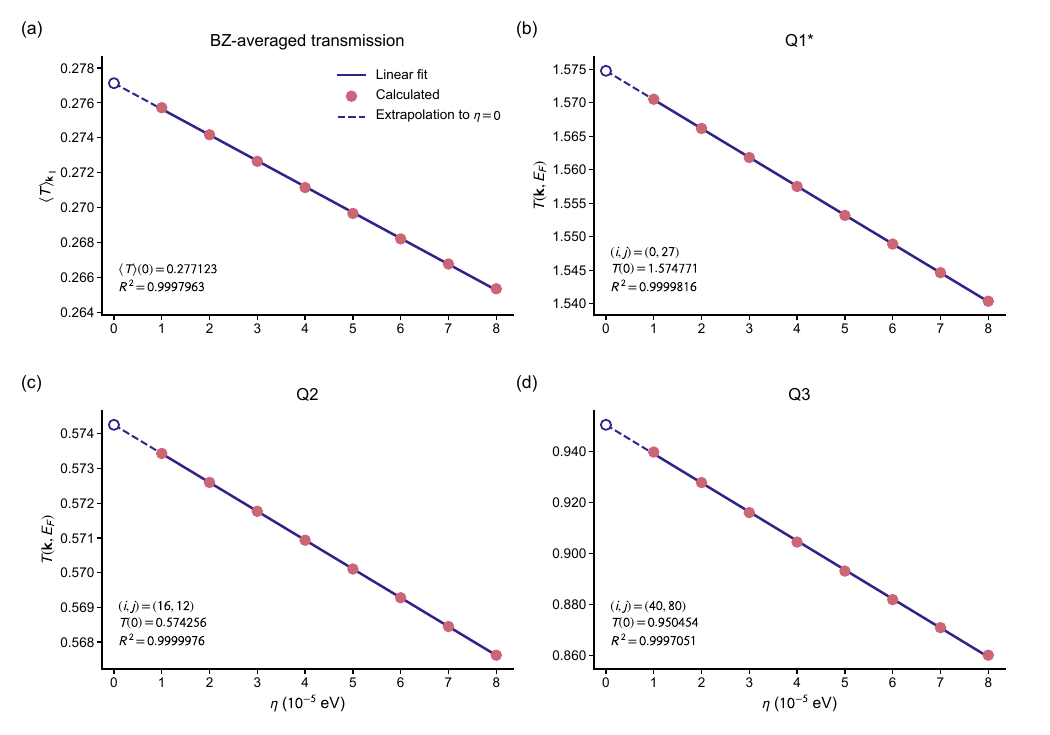}
\caption{\label{fig-s11} (a) Full-zone mean transmission across
\(\eta = 1\text{--}8 \times 10^{-5}\ \text{eV}\) on the \(160\times160\) mesh, together
with unweighted ordinary least-squares fit and extrapolated \(\eta = 0\) intercept.
(b--d) Corresponding fits and extrapolations at \(Q_1^* = (0, 27/160)\),
\(Q_2 = (16/160, 12/160)\), and \(Q_3 = (40/160, 80/160)\).}
\end{figure}

To verify sensitivity to the infinitesimal imaginary self-energy broadening \(\eta\) used
in the Green's function evaluation, \figref{fig-s11} tracks the baseline parallel
transmission on the \(160\times160\) mesh across eight values
\(\eta = 1\text{--}8 \times 10^{-5}\ \text{eV}\). Both the full-BZ average (panel
(a)) and representative momentum-resolved points \(Q_1^*\), \(Q_2\), and \(Q_3\)
(panels (b--d)) decrease linearly with increasing \(\eta\) over this interval,
yielding coefficients of determination \(R^2 > 0.9997\). Linearly extrapolating to the
\(\eta \rightarrow 0^+\) limit increases the full-BZ mean transmission relative to our
working value \(\eta = 10^{-5}\ \text{eV}\) by only \(0.51\%\), and increases the local
\(Q_1^*\), \(Q_2\), and \(Q_3\) values by \(0.27\%\), \(0.14\%\), and \(1.14\%\),
confirming that \(\eta = 10^{-5}\ \text{eV}\) accurately captures the low-broadening
transport regime.

\clearpage

\subsection{\label{sec-s2-4}Temperature dependence and fixed-spectrum approximation}

\begin{figure}[!hbp]
\includegraphics[width=0.68\linewidth,height=0.48\textheight,keepaspectratio]{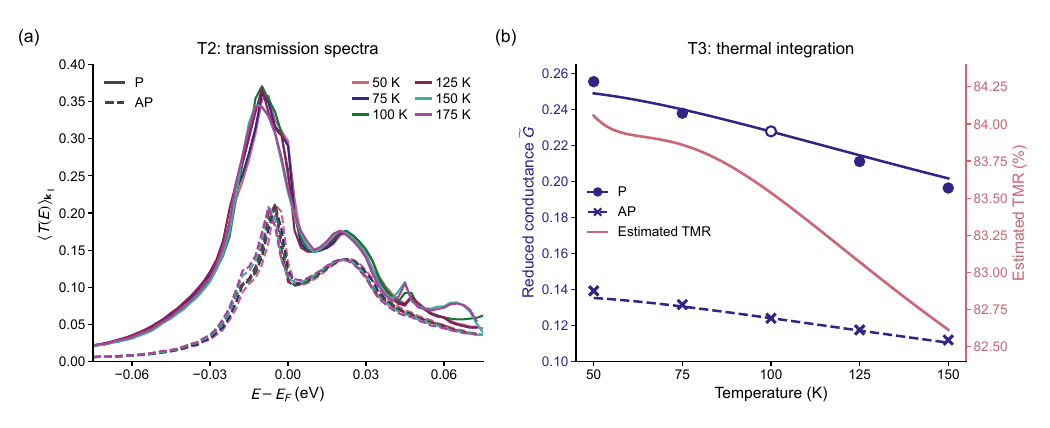}
\caption{\label{fig-s12} (a) Brillouin-zone-averaged P (solid) and AP (dashed) transmission
spectra recomputed at electronic temperatures from \(50\) to \(175\ \text{K}\) on the
\(120\times120\) mesh. (b) Reduced P and AP conductances (left axis) computed from
individual-temperature spectra (markers) and from thermal convolution of the fixed
\(100\ \text{K}\) dense spectrum over \(50\text{--}150\ \text{K}\) (lines), alongside the
estimated fixed-spectrum TMR ratio (right axis, rose).}
\end{figure}

\Figref{fig-s12} examines how electronic temperature enters the zero-bias Landauer
transport. First, the Brillouin-zone-averaged transmission spectra are recalculated
self-consistently at six electronic smearing temperatures from \(50\) to
\(175\ \text{K}\). The resulting reduced conductances are then compared with a
fixed-spectrum estimate obtained by convolving the \(100\ \text{K}\) transmission spectrum
with the thermal broadening kernel \(-\partial f(E; E_F, T)/\partial E\). Across
\(50\text{--}175\ \text{K}\) (panel (a)), the direct temperature dependence of the
self-consistent electronic structure produces only minor local reshaping of the
transmission spectra while leaving the overall spectral profile nearly unchanged.
Consequently, over \(50\text{--}150\ \text{K}\) (panel (b)), thermal convolution of
the fixed \(100\ \text{K}\) spectrum tracks the temperature evolution of the individual
self-consistent conductances closely, demonstrating that variation of the Fermi--Dirac
occupancy factor dominates over thermal smearing of the underlying electronic structure in
this regime. In all main-text DFT-NEGF calculations, both the self-consistent electronic
temperature and the thermal occupation temperature are fixed at \(100\ \text{K}\). Because
thermal occupancy plays the dominant role, varying only the Fermi--Dirac occupation factor
provides a rough estimate of the temperature dependence of TMR, as shown by the solid rose
curve in panel (b) of \figref{fig-s12}.

\clearpage

\subsection{\label{sec-s2-5}Nonorthogonal atomic-orbital basis and population definitions}

\begin{figure}[!hbp]
\includegraphics[width=0.72\linewidth,height=0.42\textheight,keepaspectratio]{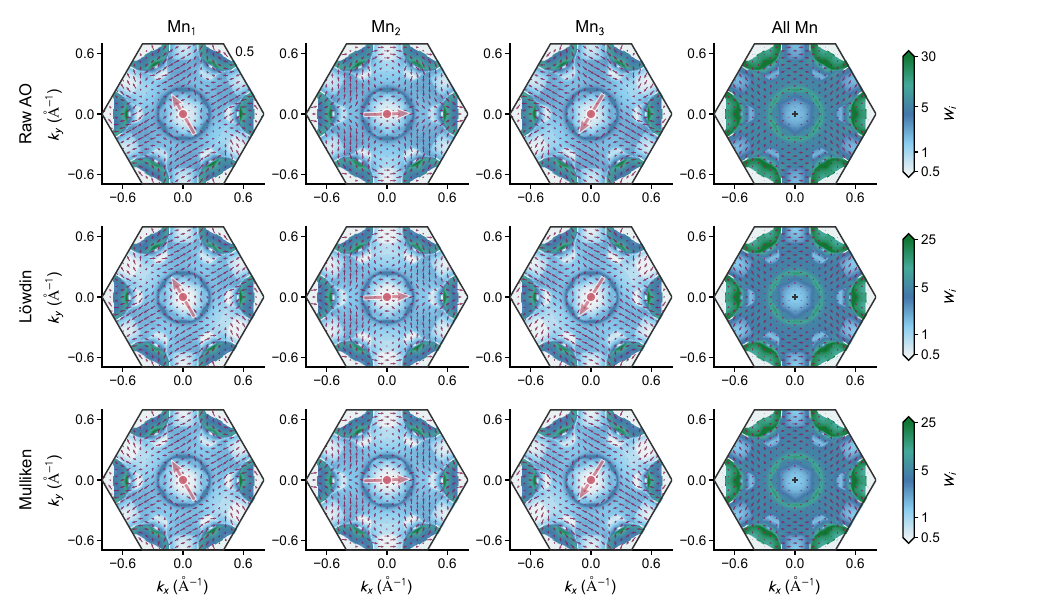}
\caption{\label{fig-s13} Top, middle, and bottom rows show raw-AO (log weight scale
\(0.5\text{--}30\)), L\"{o}wdin (\(0.5\text{--}25\)), and symmetric Mulliken
(\(0.5\text{--}25\)) partitions at the left Mn\(_3\)Ge contact layer of the baseline P
junction at zero bias and \(E_F\). Columns display Mn\(_1\), Mn\(_2\), Mn\(_3\), and their
combined sum All Mn on the full \(120\times120\) weight background with burgundy local
spin arrows and central rose full-BZ net-spin arrows on
Mn\(_1\)--Mn\(_3\).}
\end{figure}

\begin{figure}[!hbp]
\includegraphics[width=0.72\linewidth,height=0.42\textheight,keepaspectratio]{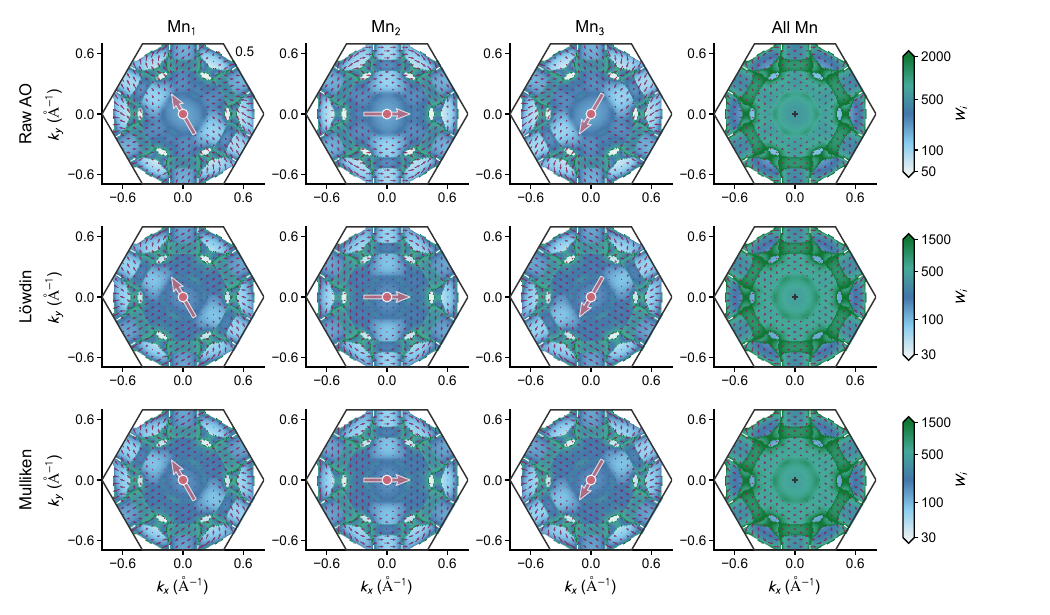}
\caption{\label{fig-s14} Rows show raw-AO (log weight scale \(50\text{--}2000\)),
L\"{o}wdin (\(30\text{--}1500\)), and symmetric Mulliken (\(30\text{--}1500\)) partitions
summed over all incoming propagating modes of the semi-infinite Mn\(_3\)Ge lead at
\(E_F\). Background pseudocolors cover the full \(120\times120\) mesh with gapped points
left white, burgundy arrows show sampled in-plane spins, and central rose arrows on
Mn\(_1\)--Mn\(_3\) mark the net spin orientations on the uniform \(20\times20\)
subgrid.}
\end{figure}

NanoDCAL constructs wave functions in a nonorthogonal atomic-orbital basis,
sublattice spin and weight allocations depend in principle on how basis overlap is
treated. From the real-space overlap blocks \(S(\mathbf{R})\), the reciprocal-space
overlap matrix at Bloch wave vector \(\mathbf{k}\) is constructed by Fourier
transformation as
\begin{equation}
S(\mathbf{k}) = \sum_{\mathbf{R}} e^{i\mathbf{k}\cdot\mathbf{R}}\,S(\mathbf{R}),
\end{equation}
which for each semi-infinite lead propagating mode with in-plane wave vector
\(\mathbf{k}_{\parallel}\) and unit-modulus Bloch phase factor \(z = \lambda/|\lambda|\)
takes the hermitized form
\begin{equation}
S_B(\mathbf{k}_{\parallel}, z) = S_{00}(\mathbf{k}_{\parallel}) + z\,S_{01}(\mathbf{k}_{\parallel}) + z^{-1}\,S_{01}^\dagger(\mathbf{k}_{\parallel}),
\end{equation}
where \(S_{00}\) sums intralayer overlap blocks with \(R_z = 0\) and \(S_{01}\) collects
outward interlayer blocks.

For a given state or mode coefficient vector \(c_n\), the three local partitioning schemes
evaluated here are defined as follows:

\begin{itemize}
\item
  \textbf{Raw AO}, projecting directly onto sublattice \(A\) without \(S\):
  \begin{equation}
  \mathbf{V}_A^{\mathrm{raw}} = \sum_n c_n^\dagger P_A \bm{\sigma} P_A c_n, \qquad
  W_A^{\mathrm{raw}} = \sum_n c_n^\dagger P_A c_n.
  \end{equation}
\item
  \textbf{L\"{o}wdin} \cite{lowdin_nonorthogonality_1950}, transforming each mode or
  state to symmetrically orthogonalized orbitals \(\tilde{c}_n = S^{1/2} c_n\) before
  projection:
  \begin{equation}
  \mathbf{V}_A^{\mathrm{L\ddot{o}wdin}} = \sum_n \tilde{c}_n^\dagger P_A \bm{\sigma} P_A \tilde{c}_n, \qquad
  W_A^{\mathrm{L\ddot{o}wdin}} = \sum_n \tilde{c}_n^\dagger P_A \tilde{c}_n.
  \end{equation}
\item
  \textbf{Symmetric Mulliken} \cite{mulliken_population_1955}, evaluating the symmetrized
  operator \(\mathcal{M}_A(\hat{O}) = \frac{1}{2}(S P_A \hat{O} P_A + P_A \hat{O} P_A S)\)
  to mirror the symmetric broadening partition used in the Mulliken-like transmission
  decomposition of the main text:
  \begin{equation}
  \mathbf{V}_A^{\mathrm{Mulliken}} = \sum_n c_n^\dagger \mathcal{M}_A(\bm{\sigma}) c_n, \qquad
  W_A^{\mathrm{Mulliken}} = \sum_n c_n^\dagger \mathcal{M}_A(I) c_n.
  \end{equation}
\end{itemize}

Figures~\ref{fig-s13} and \ref{fig-s14} compare all three schemes for the P-state left
contact layer and the left-incoming lead modes, respectively. Across the sampled
\(400\)-point grid, quantitative vector magnitudes differ modestly between raw AO and the
overlap-aware partitions. Relative to L\"{o}wdin and Mulliken, the root-mean-square vector
deviations across Mn\(_1\)--Mn\(_3\) are \(12.6\%\) and \(9.8\%\) at the contact layer,
and increase to \(35.9\%\) and \(30.1\%\) in the propagating lead modes. By contrast,
L\"{o}wdin and Mulliken remain much closer to each other, agreeing within \(3.5\%\) at the
contact layer and \(7.4\%\) in the lead modes. Crucially, however, all three definitions
reproduce the same momentum-space symmetry breaking, identical qualitative spin-texture
patterns, and practically indistinguishable net sublattice azimuths within \(< 1^\circ\)
of each other along the \(\tau_-\) axes. Using raw-AO coefficients directly for
spin-texture visualization is therefore a well-controlled qualitative approximation.

Finally, we emphasize that this approximation applies only to the wave-function
spin-texture plots: all DFT-NEGF self-consistency, Green's function, self-energy, and
transmission calculations include the full nonorthogonal overlap matrix \(S\) exactly
without approximation.

\clearpage

\section{\label{sec-s3}Control Junctions and Alloy Bulk Properties}

\subsection{\label{sec-s3-1}\texorpdfstring{Bulk VCA channel polarization of
Mn\(_3\)Ge\(_x\)Ga\(_{1-x}\)}{Bulk VCA channel polarization of Mn\_3Ge\_xGa\_\{1-x\}}}

\begin{figure}[!hbp]
\includegraphics[width=0.68\linewidth,height=0.48\textheight,keepaspectratio]{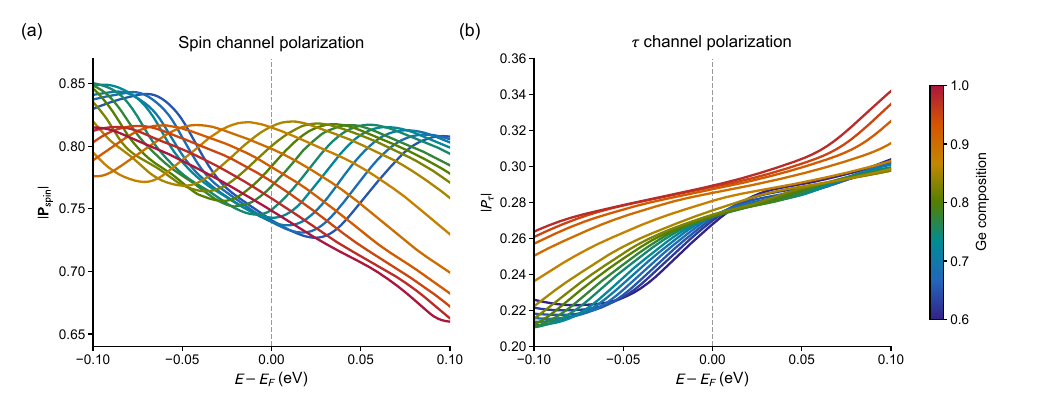}
\caption{\label{fig-s15} (a) Total-spin channel polarization
\(|\mathbf{P}_{\mathrm{spin}}|\) across Ge fractions \(x = 0.650\text{--}1.000\) on
1001-point energy grids. (b) \(\tau\)-reference channel
polarization magnitude \(|P_\tau|\) across \(x = 0.600\text{--}0.975\). Curves are
color-coded by Ge content on a shared color bar.}
\end{figure}

To support the composition-dependent junction study in Sec.\nobreakspace{}III C of the
main text, \figref{fig-s15} traces the bulk conduction-channel polarizations
\(|\mathbf{P}_{\mathrm{spin}}|\) and \(|P_\tau|\) of Mn\(_3\)Ge\(_x\)Ga\(_{1-x}\) as
functions of energy across Ga-substituted compositions evaluated within the virtual
crystal approximation. As the Ge fraction \(x\) decreases, reduced valence electron
filling lowers the Fermi level relative to the rigid-band background, shifting the
characteristic polarization features smoothly to higher energies relative to \(E_F\) while
introducing only gradual, moderate reshaping of the curve shapes. Overall, this behavior
confirms that Ga substitution provides continuous, directional tuning of the bulk
electrode channel polarizations around the Fermi level without destroying the underlying
electronic structure.

\clearpage

\subsection{\label{sec-s3-2}\texorpdfstring{Layer-resolved LDOS of the five-layer BN and
\(3.4\ \text{\AA}\) control
junctions}{Layer-resolved LDOS of the five-layer BN and 3.4 A control junctions}}

\begin{figure}[!hbp]
\includegraphics[width=0.68\linewidth,height=0.38\textheight,keepaspectratio]{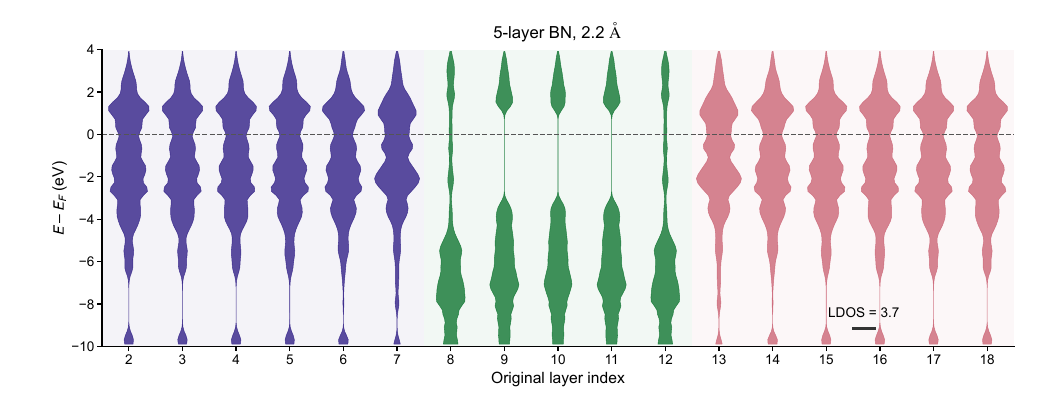}
\caption{\label{fig-s16} Violin widths display layer-resolved densities of states across the
central region from Mn\(_3\)Ge layers 2--7, five BN layers 8--12, and Mn\(_3\)Ge layers
13--18 (\(-10\) to \(+4\ \text{eV}\) window; scale bar \(\mathrm{LDOS} = 3.7\)).}
\end{figure}

\begin{figure}[!hbp]
\includegraphics[width=0.68\linewidth,height=0.38\textheight,keepaspectratio]{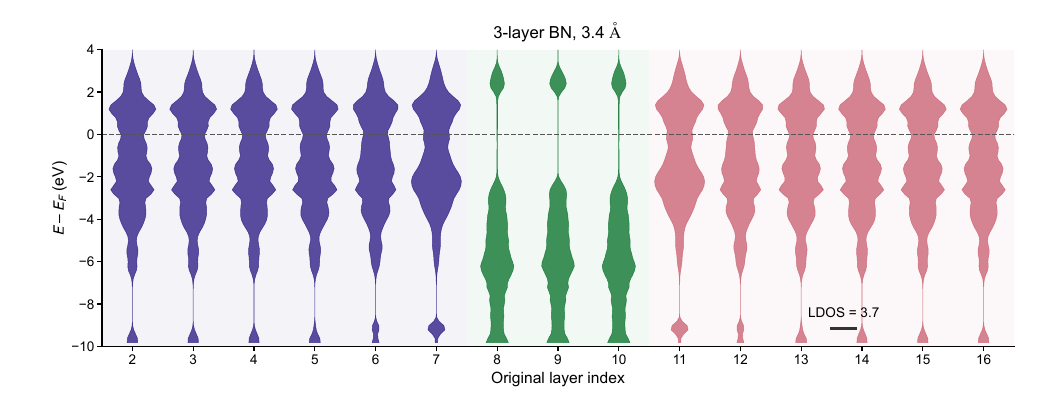}
\caption{\label{fig-s17} Layer-resolved densities of states across Mn\(_3\)Ge layers 2--7, BN
layers 8--10, and Mn\(_3\)Ge layers 11--16 on the same energy window and width scale as
\figref{fig-s16}.}
\end{figure}

Figures~\ref{fig-s16} and \ref{fig-s17} compare the layer-resolved local density of states
across the two structural control junctions discussed in Sec.\nobreakspace{}III B of the
main text, keeping the same energy window and layer-width normalization as
Fig.\nobreakspace{}2(b). In the thicker five-layer BN junction at the \(2.2\ \text{\AA}\)
chemisorbed separation (\figref{fig-s16}), noticeable in-gap hybridization states appear
only on the two outermost BN layers adjacent to the electrodes (layers 8 and 12), whereas
all three interior BN layers (layers 9--11) preserve a clean insulating gap with \(E_F\)
located roughly \(1\ \text{eV}\) below the conduction-band minimum. In the weakly coupled
three-layer BN junction at the \(3.4\ \text{\AA}\) physisorption minimum
(\figref{fig-s17}), interfacial hybridization is strongly suppressed so that all three BN
layers (layers 8--10) retain a clean insulating gap across the barrier, placing \(E_F\)
closer to mid-gap. Overall, layered hexagonal BN confines chemical hybridization to the
immediate interface while keeping interior barrier layers electronically intact and free
of amorphous dangling-bond disorder. This clean separation makes hexagonal BN a
well-controlled barrier platform for isolating intrinsic noncollinear tunneling
mechanisms.

\clearpage

\subsection{\label{sec-s3-3}\texorpdfstring{Momentum- and energy-resolved transmission of the five-layer
BN and \(3.4\ \text{\AA}\)
junctions}{Momentum- and energy-resolved transmission of the five-layer BN and 3.4 A junctions}}

\begin{figure}[!hbp]
\includegraphics[width=0.78\linewidth,height=0.48\textheight,keepaspectratio]{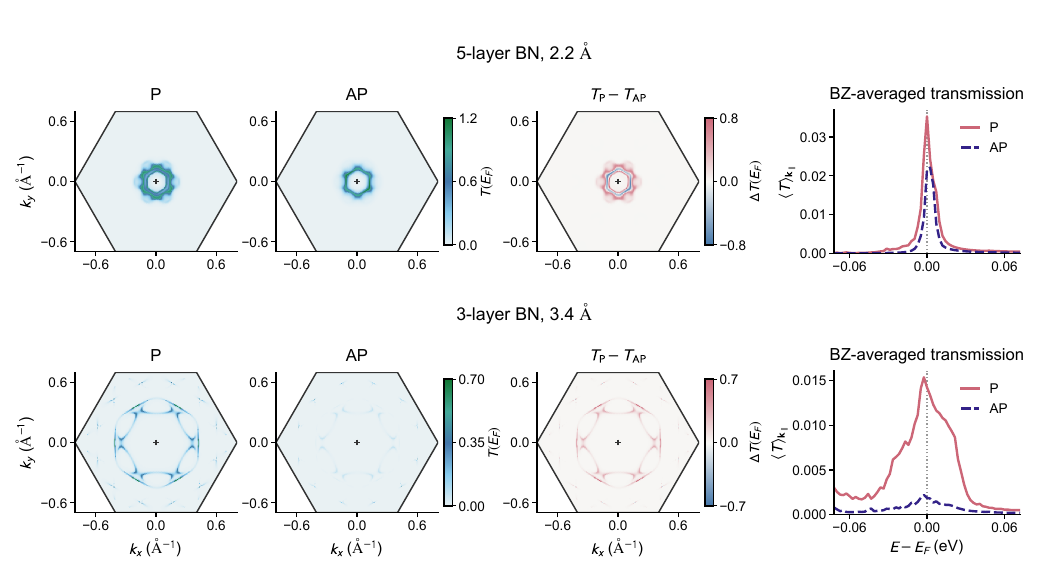}
\caption{\label{fig-s18} Top row shows the five-layer BN junction at
\(2.2\ \text{\AA}\); bottom row shows the three-layer BN junction at \(3.4\ \text{\AA}\).
From left to right, columns display P transmission, AP transmission, the difference
\(\Delta T = T_{\mathrm{P}} - T_{\mathrm{AP}}\) on the \(160\times160\) mesh at \(E_F\),
and the Brillouin-zone-averaged P (solid rose) and AP (dashed indigo) spectra across
\([-0.072, +0.072]\ \text{eV}\) on the \(120\times120\) mesh.}
\end{figure}

To complement Table~I and Sec.\nobreakspace{}III B of the main text, \figref{fig-s18}
presents the full \(E_F\) momentum-resolved transmission maps, \(\mathrm{P}-\mathrm{AP}\) contrast maps, and
Brillouin-zone-averaged spectra for the five-layer BN (\(2.2\ \text{\AA}\)) and
three-layer BN (\(3.4\ \text{\AA}\)) control junctions. Because BN complex-band
attenuation is weakest near \(\Gamma\) (Fig.\nobreakspace{}1(c)), expanding the barrier from
three to five BN layers exponentially filters out the large-momentum pockets at
\(|\mathbf{k}_{\parallel}| \ge 0.32\ \text{\AA}^{-1}\), reducing the outer-pocket share of
P transmission to less than \(1\%\) and confining almost all tunneling to the inner
\(\Gamma\)-centered ring. Near \(\Gamma\), however, Mn\(_3\)Ge exhibits its smallest bulk
spin polarizations, and roughly \(40\%\) of the AP current flows through \(\Delta T < 0\)
regions while the P and AP spectral peaks align closely near \(E_F\). As a result, the
Fermi-level TMR drops to \(63\%\), even though the off-\(E_F\) spectral TMR still exceeds
\(850\%\) near \(-31\ \text{meV}\). Conversely, pulling the electrodes apart to the
\(3.4\ \text{\AA}\) physisorption minimum suppresses interfacial hybridization and
preferentially damps the inner-ring AP channels, shifting roughly \(85\%\) of P
transmission and most AP weight onto the outer Brillouin-zone boundary pockets. This
interfacial decoupling boosts \(\mathrm{TMR}(E_F)\) to \(716\%\), albeit at the cost of a
nearly 19-fold reduction in parallel transmission.

\clearpage

\subsection{\label{sec-s3-4}\texorpdfstring{Propagating lead-mode spin textures under \(50\ \text{mV}\)
bias and Ga
substitution}{Propagating lead-mode spin textures under 50 mV bias and Ga substitution}}

\begin{figure}[!hbp]
\includegraphics[width=0.72\linewidth,height=0.50\textheight,keepaspectratio]{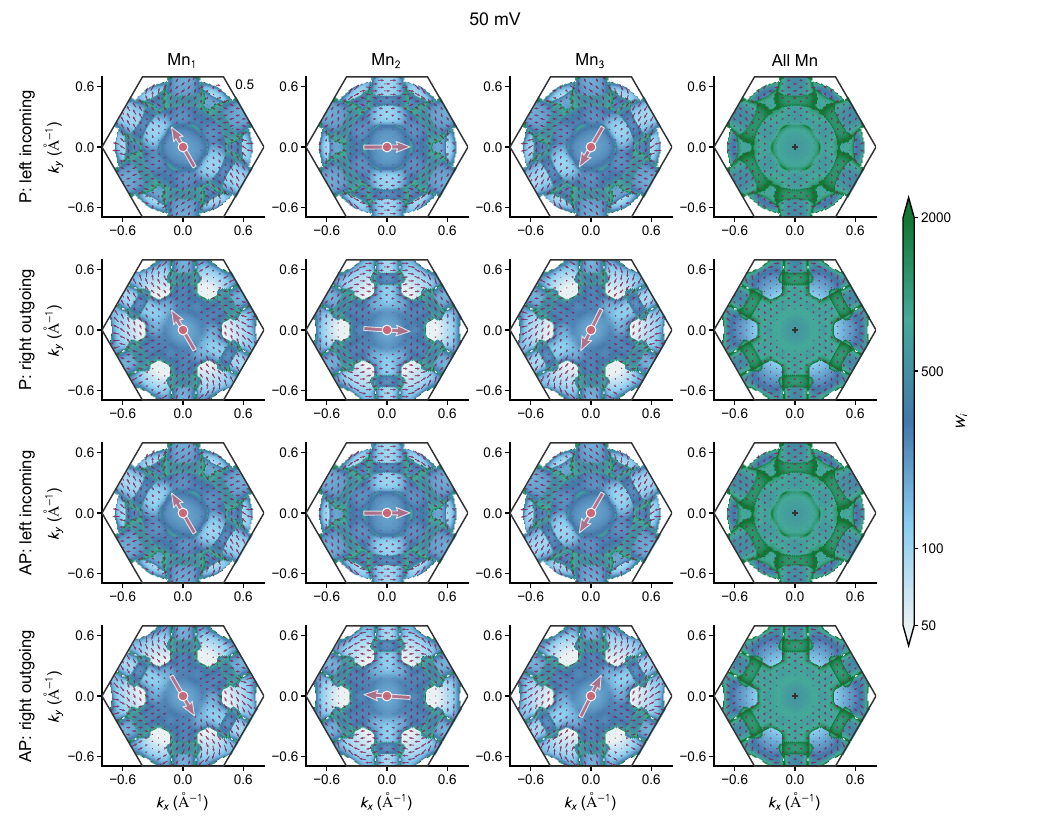}
\caption{\label{fig-s19} Rows from top to bottom show P left incoming, P right outgoing, AP left incoming,
and AP right outgoing lead modes evaluated at the common \(E = 0\) reference
(\(\mu_L = -25\ \text{meV}\), \(\mu_R = +25\ \text{meV}\)) on the \(120\times120\) mesh;
columns show Mn\(_1\), Mn\(_2\), Mn\(_3\), and All Mn on a shared logarithmic weight scale
(\(50\text{--}2000\), with \(N = 0\) gapped points left white). Burgundy arrows show
sampled in-plane spins and central rose arrows mark full-zone net spin orientations on
Mn\(_1\)--Mn\(_3\).}
\end{figure}

\begin{figure}[!hbp]
\includegraphics[width=0.74\linewidth,height=0.40\textheight,keepaspectratio]{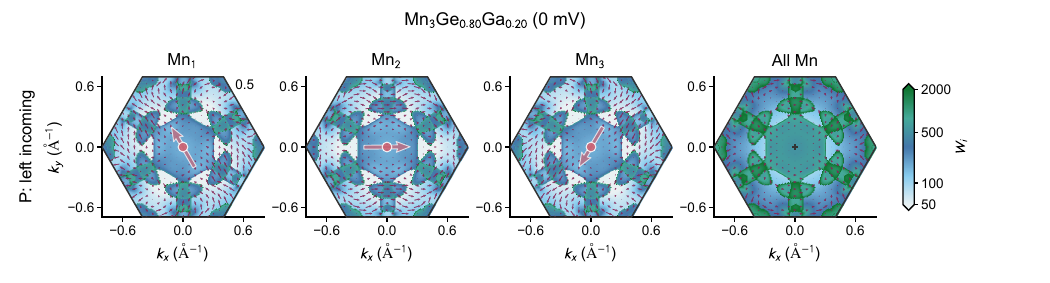}
\caption{\label{fig-s20} Panels show P left incoming modes at
\(E = 0\) across Mn\(_1\), Mn\(_2\), Mn\(_3\), and All Mn on the \(120\times120\) mesh
using the same logarithmic weight scale (\(50\text{--}2000\)), burgundy sampled
spins, and central rose full-zone net-spin arrows on Mn\(_1\)--Mn\(_3\) as
\figref{fig-s19}; under zero bias without spin-orbit coupling, P right outgoing and AP
left incoming modes match P left, and AP right outgoing modes undergo in-plane \(\pi\)
spin inversion.}
\end{figure}

Under a symmetric bias of \(V = 50\ \text{mV}\), the left and right electrode chemical
potentials shift to \(\mu_L = -25\ \text{meV}\) and \(\mu_R = +25\ \text{meV}\), so
evaluating propagating states at the common zero-bias reference \(E = 0\) probes different
local kinetic energies relative to the two leads. \Figref{fig-s19} compares the resulting
raw atomic-orbital sublattice weights and spin textures across all four lead-state sectors
on the \(120\times120\) mesh. At the left lead, the P and AP incoming distributions are
identical by construction, closely following the \(\tau_-\) net orientation with high
in-plane coherence (nearly \(0.7\)). On the right outgoing side, however, the shifted
chemical potential enlarges the \(N = 0\) gapped zone-edge pockets and redistributes
spectral weights across the Brillouin zone, lowering the in-plane coherence to about
\(0.6\). In the P state, right outgoing modes preserve the same overall \(\tau_-\) motif
as the left lead, but show clear changes in weight contour, local vector magnitude, and a
modest shift of roughly \(4^\circ\) in the Mn\(_2\) and Mn\(_3\) net azimuths. In the AP
state, right outgoing modes invert strictly relative to P right and align broadly opposite
to the left incoming \(\tau_-\) axes; because \(\mu_L \neq \mu_R\), however, their
momentum-resolved weights and local textures are no longer exact mirror reversals of the
left-lead modes.

In the Ga-substituted control junction
Mn\(_3\)Ge\(_{0.80}\)Ga\(_{0.20}\)/BN(3L)/Mn\(_3\)Ge\(_{0.80}\)Ga\(_{0.20}\) at zero bias
and without spin-orbit coupling, P left incoming, P right outgoing, and AP left incoming
lead modes are governed by identical electrode states, while AP right outgoing modes
undergo strict in-plane \(\pi\) spin reversal relative to P right. Displaying the left
incoming row (\figref{fig-s20}) therefore captures all four lead sectors up to this sign
reversal. Across the full Brillouin zone, the net sublattice spin orientations preserve
the \(\tau_-\) motif. Compared with the pristine Mn\(_3\)Ge lead modes
(Fig.\nobreakspace{}5(f--h)), both the local spin texture and the momentum-resolved
sublattice weight pattern are strongly reshaped, closing the zone-edge gapped pockets and
redistributing weight outward. Even so, the characteristic petal anisotropy persists: each
Mn sublattice still lacks one opposing pair of lobes that rotates successively by
\(120^\circ\) across Mn\(_1\)--Mn\(_3\), while summing over All Mn restores sixfold
rotational symmetry. These changes confirm that Ga substitution tunes electron filling in
a way that substantially modifies the propagating electrode states, helping drive the
nonrigid doping response in Fig.\nobreakspace{}3 and the outward-shifted contact textures
in \figref{fig-s22}.

\subsection{\label{sec-s3-5}\texorpdfstring{Contact-layer spin textures under \(50\ \text{mV}\) symmetric
bias}{Contact-layer spin textures under 50 mV symmetric bias}}

\begin{figure}[!hbp]
\includegraphics[width=0.70\linewidth,height=0.50\textheight,keepaspectratio]{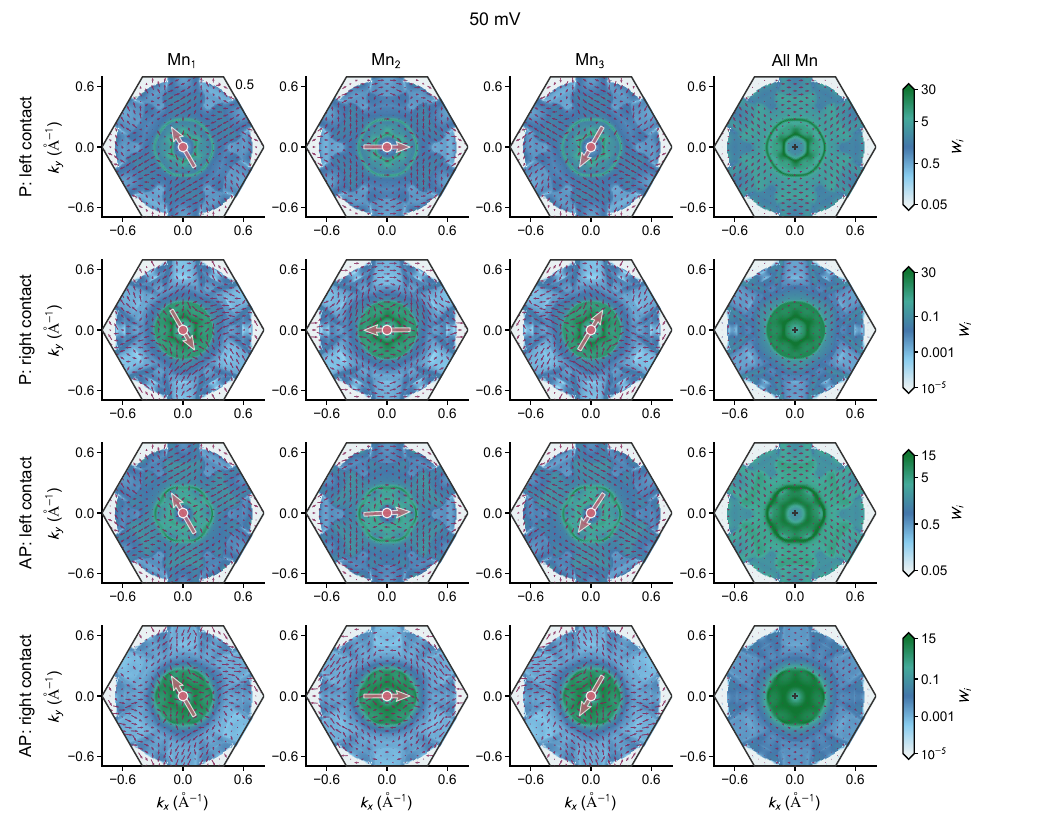}
\caption{\label{fig-s21} Rows
show the P left contact (log weight scale \(0.05\text{--}30\)), P right contact
(\(10^{-5}\text{--}30\)), AP left contact (\(0.05\text{--}15\)), and AP
right contact (\(10^{-5}\text{--}15\)) spectral textures summed over all
computed transmission eigenchannels at \(E = 0\) on the \(120\times120\) mesh. Columns
display Mn\(_1\), Mn\(_2\), Mn\(_3\), and All Mn with burgundy sampled spins and central
rose full-zone net-spin arrows on Mn\(_1\)--Mn\(_3\).}
\end{figure}

\Figref{fig-s21} accompanies the \(50\ \text{mV}\) lead-mode textures in \figref{fig-s19}
by showing the corresponding interfacial spin textures at the left and right Mn\(_3\)Ge
contact layers. The maps are accumulated over all computed left-injected transmission
eigenchannels at the common reference energy \(E = 0\) (\(\mu_L = -25\ \text{meV}\),
\(\mu_R = +25\ \text{meV}\)), and therefore represent energy-resolved spectral textures
rather than bias-window-integrated currents. At the left contact, spectral weight spreads
broadly across the Brillouin zone in both P and AP states; this lowers the full-zone
in-plane coherence to around \(0.1\) compared with the zero-bias baseline in
\figref{fig-s4}, while preserving the left-lead \(\tau_-\) net orientation.

At the right contact, by contrast, spectral weight concentrates almost entirely within the
inner \(\Gamma\)-centered disk, and the full-zone net spin arrows invert relative to zero
bias: P right flips to \(\tau_+\), whereas AP right aligns parallel to the left-lead
\(\tau_-\) orientation without the zero-bias coherence collapse. This apparent reversal
does not reflect a reversal of the right-electrode magnetic order, which remains parallel
in P and antiparallel in AP (\figref{fig-s19}). Rather, as already visible at zero bias
(\figref{fig-s4}), the interfacial contact layers carry opposite local spin orientations
inside and outside the inner \(\Gamma\)-centered region. Whereas outer-zone states
dominate the full-zone sum at zero bias (and nearly cancel the inner disk in zero-bias AP
right), shifting to \(E = 0\) under \(50\ \text{mV}\) bias concentrates nearly all
right-contact spectral weight into the inner disk, allowing this localized interface-state
component to dictate the net sum. Checking deeper into the right electrode confirms that
the net spin immediately recovers the bulk electrode orientation in the adjacent
subsurface layer, indicating that the inversion is a localized interfacial spectral
redistribution effect at \(E = 0\) whose detailed microscopic origin lies beyond the scope
of this work.

\subsection{\label{sec-s3-6}\texorpdfstring{Contact-layer spin textures in Ga-substituted
Mn\(_3\)Ge\(_{0.80}\)Ga\(_{0.20}\)}{Contact-layer spin textures in Ga-substituted Mn\_3Ge\_\{0.80\}Ga\_\{0.20\}}}

\begin{figure}[!hbp]
\includegraphics[width=0.72\linewidth,height=0.52\textheight,keepaspectratio]{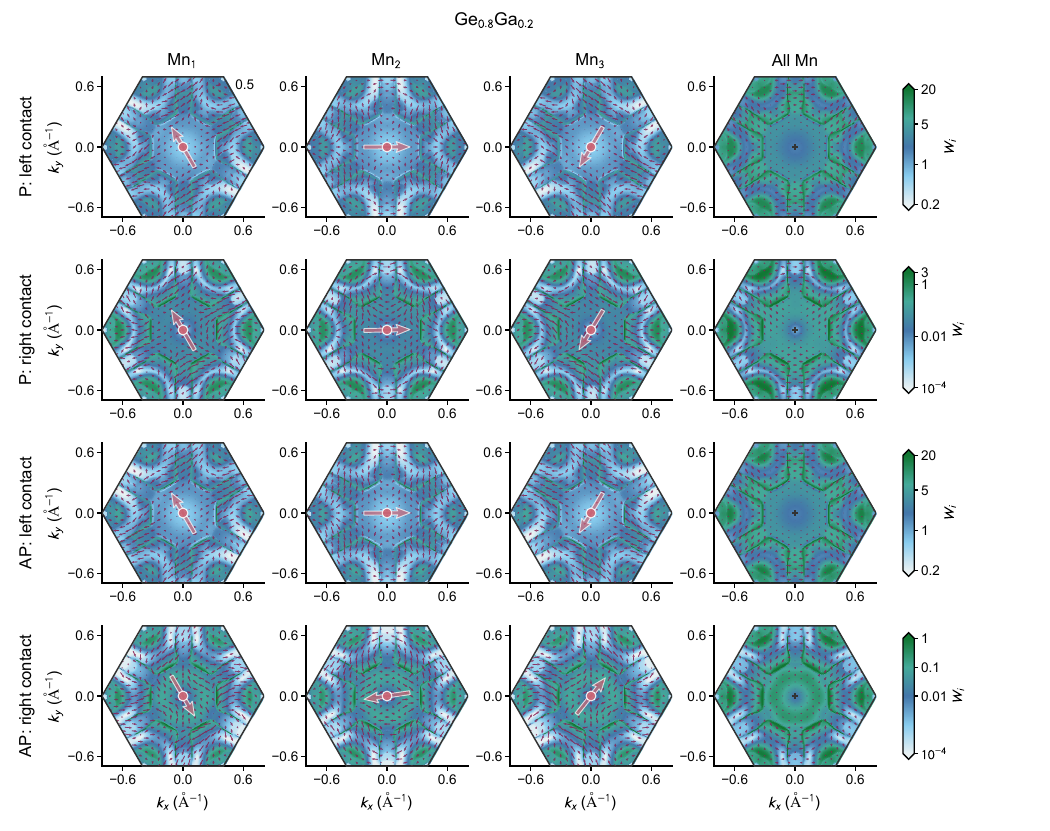}
\caption{\label{fig-s22} Rows show the P left contact (log weight
scale \(0.2\text{--}20\)), P right contact (\(10^{-4}\text{--}3\)), AP left
contact (\(0.2\text{--}20\)), and AP right contact (\(10^{-4}\text{--}1\))
spectral textures summed over all computed transmission eigenchannels at zero bias and
\(E_F\) on the \(120\times120\) mesh. Columns display Mn\(_1\), Mn\(_2\), Mn\(_3\), and
All Mn with burgundy sampled spins and central rose full-zone net-spin arrows on
Mn\(_1\)--Mn\(_3\).}
\end{figure}

\Figref{fig-s22} accompanies the Ga-substituted lead-mode texture in \figref{fig-s20} by
showing the corresponding interfacial spin textures of the
Mn\(_3\)Ge\(_{0.80}\)Ga\(_{0.20}\)/BN(3L)/Mn\(_3\)Ge\(_{0.80}\)Ga\(_{0.20}\)
(\(2.2\ \text{\AA}\)) junction at zero bias and \(E_F\). These maps are accumulated over
all computed transmission eigenchannels at the two contact layers. Compared with the
pristine baseline in \figref{fig-s4}, alloying with Ga shifts substantial interfacial
weight outward along sixfold ridges toward the zone-boundary pockets on both sides of the
barrier. Despite this momentum-space redistribution and the lower right-contact weight
scale, the in-plane spin coherence remains relatively high across all four rows,
indicating more uniform local spin alignment across the Brillouin zone. In particular,
unlike the pristine AP right contact whose net coherence nearly vanishes, the
Ga-substituted AP right contact retains clear net alignment broadly reversed toward
\(\tau_+\) relative to the \(\tau_-\) orientations of the P and AP-left rows.

\clearpage

\subsection{\label{sec-s3-7}Sublattice-resolved Mulliken-like allocations across control
junctions}

To evaluate how the Mn-sublattice Mulliken-like transmission allocation responds to
barrier thickness, interface separation, alloying, and finite bias, \tblref{tbl-s1}
summarizes the Brillouin-zone-integrated Direct, Remaining, and
Total decompositions across the four control junctions alongside the baseline
breakdown in \figref{fig-s8}. Whereas the positive-semidefinite Direct term
maintains a steady self-normalized diagonal fraction of roughly \(34\%\text{--}42\%\)
across all systems and magnetic states, the opposite-sign coherent Remaining
cross-terms vary from just over \(-100\%\) to nearly \(-28000\%\) of the total Mn-to-Mn
transmission and dominate the final balance. Consequently, the baseline P \textgreater{}
AP diagonal ordering proves highly sensitive to junction structure: it reverses in the
five-layer BN junction, nearly vanishes at \(50\ \text{mV}\) bias, yields a super-unity
diagonal share balanced by a negative off-diagonal share in the \(3.4\ \text{\AA}\) P
state, and even produces a slightly negative diagonal sum in the
Mn\(_3\)Ge\(_{0.80}\)Ga\(_{0.20}\) AP state. These wide variations directly substantiate
the Discussion caveat that signed Mulliken-like allocations measure coherent
basis-partition interference rather than nonnegative channel probabilities.

\begin{table}[!hbp]
\caption{Brillouin-zone-integrated Mn\(_i \to\) Mn\(_j\) Mulliken-like transmission
allocations across the four control junctions (\% of total Mn-to-Mn
transmission). \label{tbl-s1}}
\begin{ruledtabular}
\begin{tabular}{lccccc}
Junction & State & Total diag. (\%) & Total off-diag. (\%) & Direct sum (\%) & Remaining sum (\%) \\
\hline
5-layer BN (\(2.2\ \text{\AA}\)) & P & \(42.1\) & \(57.9\) & \(+485.3\) & \(-385.3\) \\
5-layer BN (\(2.2\ \text{\AA}\)) & AP & \(70.6\) & \(29.4\) & \(+211.9\) & \(-111.9\) \\
3-layer BN (\(3.4\ \text{\AA}\)) & P & \(224.1\) & \(-124.1\) & \(+7965.7\) &
\(-7865.7\) \\
3-layer BN (\(3.4\ \text{\AA}\)) & AP & \(81.8\) & \(18.2\) & \(+2236.4\) & \(-2136.4\) \\
Mn\(_3\)Ge\(_{0.80}\)Ga\(_{0.20}\) & P & \(5.9\) & \(94.1\) & \(+25540.3\) &
\(-25440.3\) \\
Mn\(_3\)Ge\(_{0.80}\)Ga\(_{0.20}\) & AP & \(-2.2\) & \(102.2\) & \(+27849.7\) &
\(-27749.7\) \\
\(50\ \text{mV}\) bias & P & \(42.3\) & \(57.7\) & \(+654.3\) & \(-554.3\) \\
\(50\ \text{mV}\) bias & AP & \(43.0\) & \(57.0\) & \(+437.7\) & \(-337.7\) \\
\end{tabular}
\end{ruledtabular}
\end{table}

\clearpage

\section{\label{sec-s4}Auxiliary Physical Quantities and Diagnostic Analyses}

\subsection{\label{sec-s4-1}Complex band structure and mid-gap attenuation of bulk BN}

\begin{figure}[!hbp]
\includegraphics[width=0.66\linewidth,height=0.46\textheight,keepaspectratio]{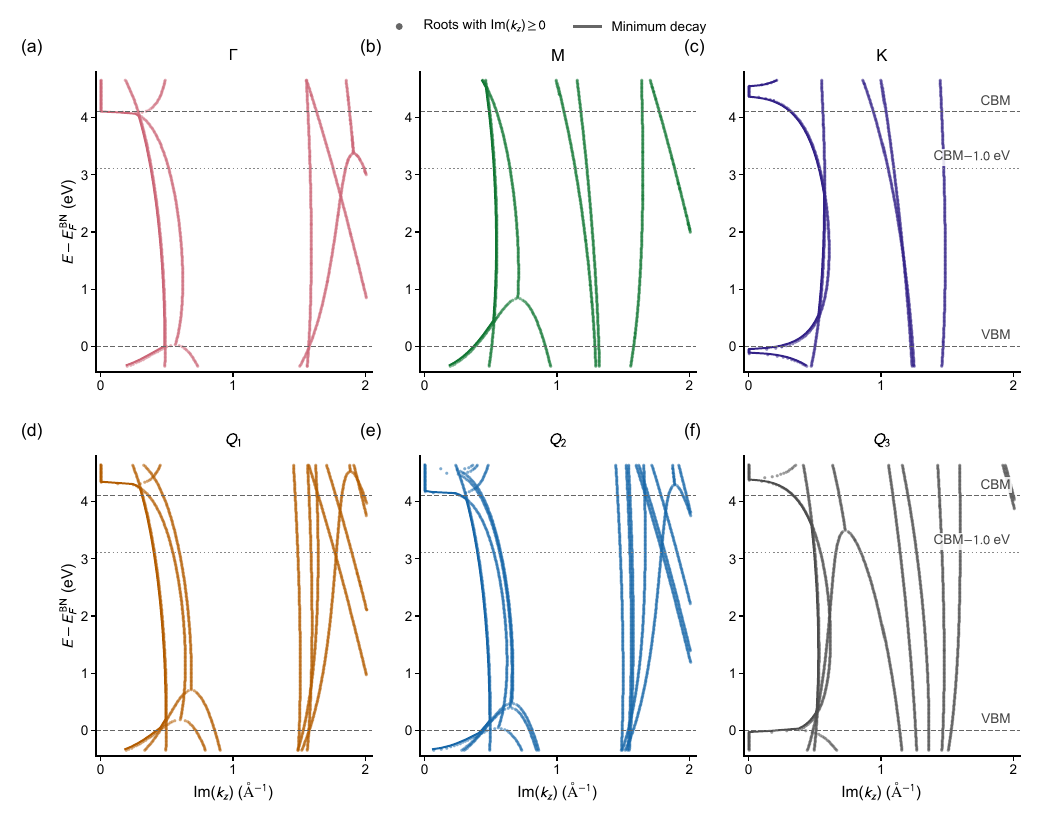}
\caption{\label{fig-s23} (a--c) \(\mathrm{Im}(k_z) \ge 0\) root projections (points) and
minimum-decay envelopes (solid lines) at \(\Gamma\), \(\mathrm{M}\), and \(\mathrm{K}\).
(d--f) Corresponding spectra at \(Q_1\), \(Q_2\), and \(Q_3\) in the
\(2\times2\times1\) supercell. Dashed lines mark the valence-band maximum
(\(\mathrm{VBM}\)) and conduction-band minimum (\(\mathrm{CBM} = 4.1104\ \text{eV}\)), and
the dotted line marks \(E_{\mathrm{CBM}} - 1.0\ \text{eV}\) relative to
\(E_F^{\mathrm{BN}}\).}
\end{figure}

\begin{figure}[!hbp]
\includegraphics[width=0.40\linewidth,height=0.38\textheight,keepaspectratio]{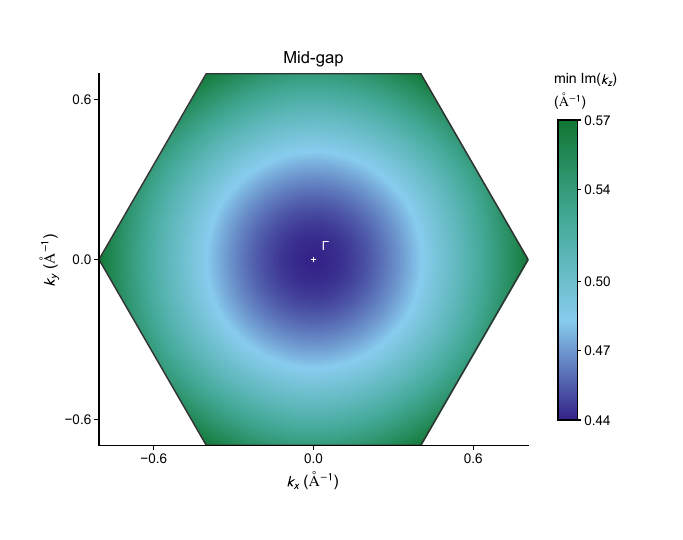}
\caption{\label{fig-s24} Minimum
imaginary wave vector \(\min\mathrm{Im}(k_z)\) evaluated across the commensurate
transverse Brillouin zone at the BN mid-gap energy
\(E - E_F^{\mathrm{BN}} = 2.0552\ \text{eV}\) (\(80\times80\) grid periodically bilinearly
interpolated to \(160\times160\)).}
\end{figure}

To support the barrier-filtering analysis in Secs.\nobreakspace{}III~A and III~B of the main text,
\figref{fig-s23} and \figref{fig-s24} examine the complex band structure (CBS) of
independent bulk AA\(^\prime\)-stacked hexagonal BN evaluated in the commensurate
\(2\times2\times1\) in-plane supercell (\(E_{\mathrm{VBM}} = 0\),
\(E_{\mathrm{CBM}} = 4.1104\ \text{eV}\), referenced to the Fermi level
\(E_F^{\mathrm{BN}}\) of the isolated BN calculation). Across both high-symmetry points
(\(\Gamma\), \(\mathrm{M}\), \(\mathrm{K}\); panels (a--c) of \figref{fig-s23}) and
representative momenta (\(Q_1\), \(Q_2\), \(Q_3\); panels (d--f) of
\figref{fig-s23}), fourfold in-plane supercell folding produces a noticeably denser
manifold of evanescent \(\mathrm{Im}(k_z) \ge 0\) branches than primitive-cell BN
benchmarks, yet the minimum-decay envelope remains smooth throughout the
\(4.11\ \text{eV}\) gap. When the sampling energy is shifted deeper to the BN mid-gap
(\(E - E_F^{\mathrm{BN}} = 2.0552\ \text{eV}\); \figref{fig-s24}), the minimum decay rate
rises slightly across the Brillouin zone while retaining the same smooth, nearly isotropic
center-low/edge-high profile. Thus, the moderate momentum selectivity of BN remains robust
against interfacial band-alignment shifts, including the \(3.4\ \text{\AA}\) physisorbed
junction where \(E_F\) moves closer to mid-gap (\secref{sec-s3-2}).

\subsection{\label{sec-s4-2}Octupole-state-projected Mulliken-like transmission
allocations}

\begin{figure}[!hbp]
\includegraphics[width=0.70\linewidth,height=0.50\textheight,keepaspectratio]{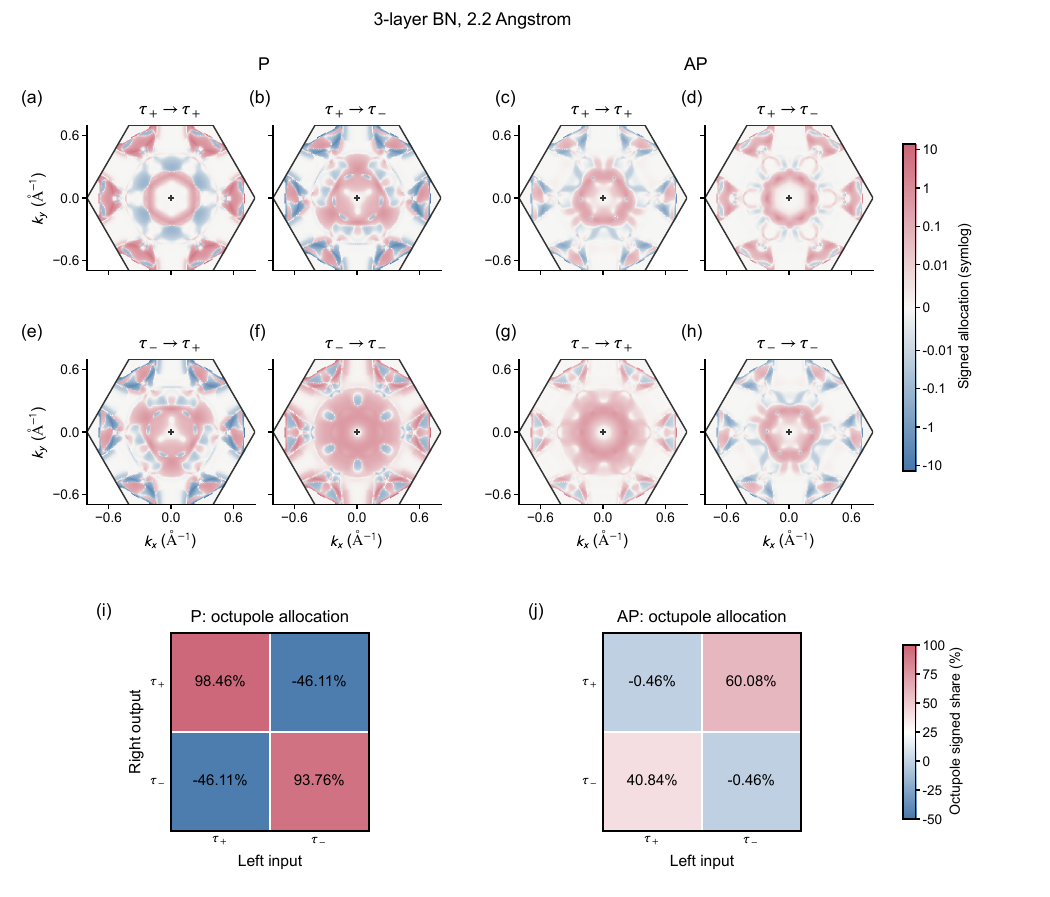}
\caption{\label{fig-s25} (a,b,e,f) Four momentum-resolved \(\tau_\pm \to \tau_\pm\)
components in the P configuration on a shared symmetric logarithmic scale
(\(-14\) to \(+14\), linear threshold \(0.01\)).
(c,d,g,h) Corresponding AP components under the same fixed local P-reference axes
on both contacts. (i,j) Brillouin-zone-integrated \(2\times2\) share matrices
(\% of the four-term Mn total, rows for right output and columns for left
input, white centered at \(1/4\)).}
\end{figure}

To resolve the Mn-to-Mn Mulliken-like transmission into local \(\tau_+\) and \(\tau_-\)
octupole channels under fixed P-state reference axes on both contacts, we sum the
sublattice spin-projection operators
\(\hat{O}_i = P_{\mathrm{Mn}_i}(\mathbf{n}_i^{(+)}\cdot\bm{\sigma})P_{\mathrm{Mn}_i}\)
defined in Eq.~(3) of the main text over the three Mn sublattices and construct the
corresponding octupole projectors within the Mn subspace as
\begin{equation}
\hat{O} = \sum_{i=1}^{3} \hat{O}_i, \qquad
P_{\tau_\pm} = \frac{1}{2}\bigl(I \pm \hat{O}\bigr),
\end{equation}
where \(I\) denotes the identity operator on the Mn subspace
(\(P_{\mathrm{Mn}} = \sum_{i=1}^{3} P_{\mathrm{Mn}_i}\)), so that
\(P_{\tau_+} + P_{\tau_-} = I\) and the four signed Mn-to-Mn components sum exactly to
\(100\%\) of the total Mn transmission allocation.

In the baseline three-layer BN device at zero bias and \(E_F\) (\figref{fig-s25}), this
projection clearly captures the magnetic configuration reversal across the junction. In
the P state (panels (a,b,e,f,i) of \figref{fig-s25}), positive weight concentrates
in the diagonal channels \(\tau_+\!\to\!\tau_+\) and \(\tau_-\!\to\!\tau_-\), yielding a
super-unity diagonal sum compensated by negative cross-octupole terms. In the AP state
(panels (c,d,g,h,j) of \figref{fig-s25}), because the right-electrode magnetic
order reverses relative to the fixed projection axes, positive allocation transfers to the
cross-octupole channels \(\tau_-\!\to\!\tau_+\) and \(\tau_+\!\to\!\tau_-\), leaving a
nearly vanishing diagonal sum. Across the four control junctions (\tblref{tbl-s2}), this
qualitative channel hierarchy persists: P always peaks in \(\tau_-\!\to\!\tau_-\) and AP
always peaks in \(\tau_-\!\to\!\tau_+\), keeping the P diagonal sum consistently above AP.
At the same time, individual signed shares swing widely from strong positive--negative
cancellation in the \(3.4\ \text{\AA}\) and Mn\(_3\)Ge\(_{0.80}\)Ga\(_{0.20}\) junctions
to all-positive allocations in the five-layer BN and \(50\ \text{mV}\) bias cases,
reinforcing that signed allocations track coherent symmetry switching rather than
nonnegative channel probabilities.

\begin{table}[!hbp]
\caption{Octupole-projected Mn-to-Mn Mulliken-like transmission shares across the four
control junctions under fixed P-reference axes (\% of the four-term Mn
total). \label{tbl-s2}}
\begin{ruledtabular}
\begin{tabular}{lcccccc}
Junction & State & \(\tau_+\!\to\!\tau_+\) (\%) & \(\tau_+\!\to\!\tau_-\) (\%) & \(\tau_-\!\to\!\tau_+\) (\%) & \(\tau_-\!\to\!\tau_-\) (\%) & Diag. sum (\%) \\
\hline
5-layer BN (\(2.2\ \text{\AA}\)) & P & \(+5.3\) & \(+19.4\) & \(+19.4\) & \(+55.9\) &
\(+61.3\) \\
5-layer BN (\(2.2\ \text{\AA}\)) & AP & \(+17.6\) & \(+7.1\) & \(+57.7\) & \(+17.6\) &
\(+35.2\) \\
3-layer BN (\(3.4\ \text{\AA}\)) & P & \(+93.3\) & \(-124.5\) & \(-124.5\) & \(+255.7\) &
\(+348.9\) \\
3-layer BN (\(3.4\ \text{\AA}\)) & AP & \(-42.1\) & \(+38.2\) & \(+145.9\) & \(-42.1\) &
\(-84.1\) \\
Mn\(_3\)Ge\(_{0.80}\)Ga\(_{0.20}\) & P & \(+42.1\) & \(-56.1\) & \(-56.1\) & \(+170.1\) &
\(+212.2\) \\
Mn\(_3\)Ge\(_{0.80}\)Ga\(_{0.20}\) & AP & \(-69.0\) & \(+54.8\) & \(+183.2\) & \(-69.0\) &
\(-138.0\) \\
\(50\ \text{mV}\) bias (\(E=0\)) & P & \(+9.5\) & \(+9.4\) & \(+32.3\) & \(+48.8\) &
\(+58.3\) \\
\(50\ \text{mV}\) bias (\(E=0\)) & AP & \(+5.8\) & \(+12.3\) & \(+58.3\) & \(+23.5\) &
\(+29.3\) \\
\end{tabular}
\end{ruledtabular}
\end{table}

\subsection{\label{sec-s4-3}Even-parity electrostatic response and bias-configuration transmission
tests}

\begin{figure}[!hbp]
\includegraphics[width=0.66\linewidth,height=0.48\textheight,keepaspectratio]{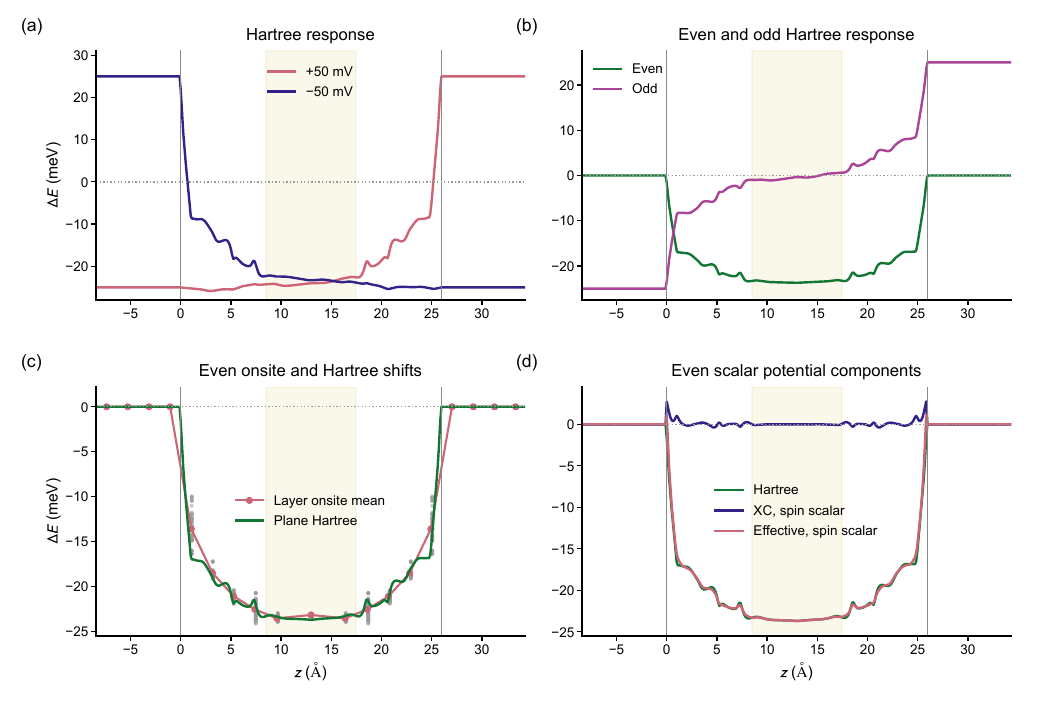}
\caption{\label{fig-s26} (a) Planar-averaged Hartree potential changes
relative to zero bias for \(+50\ \text{mV}\) (\(+25/-25\ \text{mV}\)) and
\(-50\ \text{mV}\) (\(-25/+25\ \text{mV}\)) in the P state. (b) Corresponding even
(\(X_{\mathrm{even}}\)) and odd (\(X_{\mathrm{odd}}\)) Hartree components. (c)
Even layer-averaged orbital onsite energy shifts (rose symbols; gray dots show individual
orbitals) compared with the even planar Hartree profile. (d) Decomposition of the
even spin-scalar effective potential into Hartree and exchange--correlation parts. Yellow
shaded regions mark the BN barrier (\(z = 8.485\text{--}17.485\ \text{\AA}\)) and gray
vertical lines mark the central cell boundaries.}
\end{figure}

To substantiate the bias-induced spectral downshift reported in Sec.\nobreakspace{}III D
of the main text, \figref{fig-s26} decomposes the self-consistent electrostatic response
of the baseline P-state junction between forward (\(V_L/V_R = +25/-25\ \text{mV}\)) and
reversed (\(-25/+25\ \text{mV}\)) symmetric biases relative to zero bias at the common
mean chemical potential (\(\bar{\mu} = 0\)). Regardless of bias polarity, the
planar-averaged Hartree potential inside the BN barrier (the yellow shaded region in
\figref{fig-s26}) shifts downward almost identically under \(+50\ \text{mV}\) and
\(-50\ \text{mV}\) (panel (a) of \figref{fig-s26}). Forming the even and odd
combinations, \(X_{\mathrm{even}} = [X(+V) + X(-V)]/2 - X(0)\) and
\(X_{\mathrm{odd}} = [X(+V) - X(-V)]/2\), shows that the barrier potential response is
overwhelmingly even, with \(V_{\mathrm{H,even}} \approx -23.5\ \text{meV}\) compared with
\(|V_{\mathrm{H,odd}}| < 0.4\ \text{meV}\) (panel (b) of \figref{fig-s26}), closely
matched by the layer-averaged orbital onsite even shift of about \(-23.4\ \text{meV}\)
(panel (c) of \figref{fig-s26}). Because the spin-scalar exchange--correlation even
shift across BN is negligible (around \(-0.01\ \text{meV}\); panel (d) of
\figref{fig-s26}), the roughly \(-23.5\ \text{meV}\) effective-potential offset originates
primarily from self-consistent Hartree screening. While this single \(\pm 50\ \text{mV}\)
pair confirms the even-parity offset without fixing its functional bias dependence,
extending high-precision self-consistent calculations to additional bias voltages in
future work would enable quantitative fitting of the underlying \(V^2\) scaling.

\begin{figure}[!hbp]
\includegraphics[width=0.64\linewidth,height=0.44\textheight,keepaspectratio]{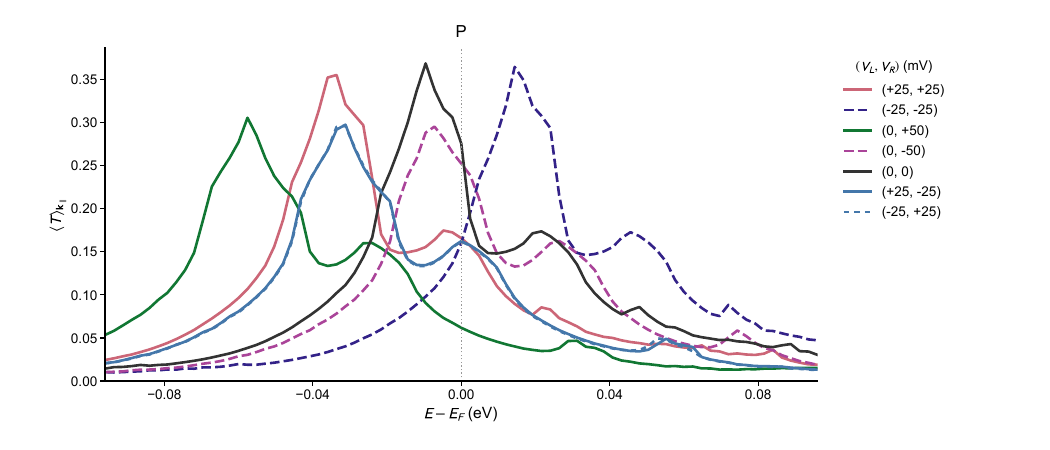}
\caption{\label{fig-s27} Spectra are averaged equally over the \(120\times120\) transverse mesh
(\(2.4\ \text{meV}\) energy step) for uniform shifts \((+25,+25)\) and
\((-25,-25)\ \text{mV}\), one-sided drops \((0,+50)\) and \((0,-50)\ \text{mV}\), zero
bias \((0,0)\), and opposite symmetric biases \((+25,-25)\) and
\((-25,+25)\ \text{mV}\).}
\end{figure}

\Figref{fig-s27} further verifies this polarity-insensitive response across seven
\((V_L, V_R)\) voltage configurations on the \(120\times120\) mesh. Rigid uniform shifts
\((+25,+25)\ \text{mV}\) and \((-25,-25)\ \text{mV}\) displace the zero-bias P peak
symmetrically by \(-24.0\ \text{meV}\) and \(+24.0\ \text{meV}\), respectively, whereas
asymmetric drops \((0,+50)\ \text{mV}\) and \((0,-50)\ \text{mV}\) place the peak at
\(-57.6\ \text{meV}\) and \(-7.2\ \text{meV}\). Crucially, the two opposite symmetric
biases \((+25,-25)\ \text{mV}\) and \((-25,+25)\ \text{mV}\) produce nearly overlapping
spectra across all 81 energies with identical peak positions at \(-31.2\ \text{meV}\)
(\(-21.6\ \text{meV}\) below zero bias), confirming a directional negative spectral shift
independent of symmetric bias sign.

\subsection{\label{sec-s4-4}First-channel transmission concentration}

\begin{figure}[!hbp]
\includegraphics[width=0.66\linewidth,height=0.44\textheight,keepaspectratio]{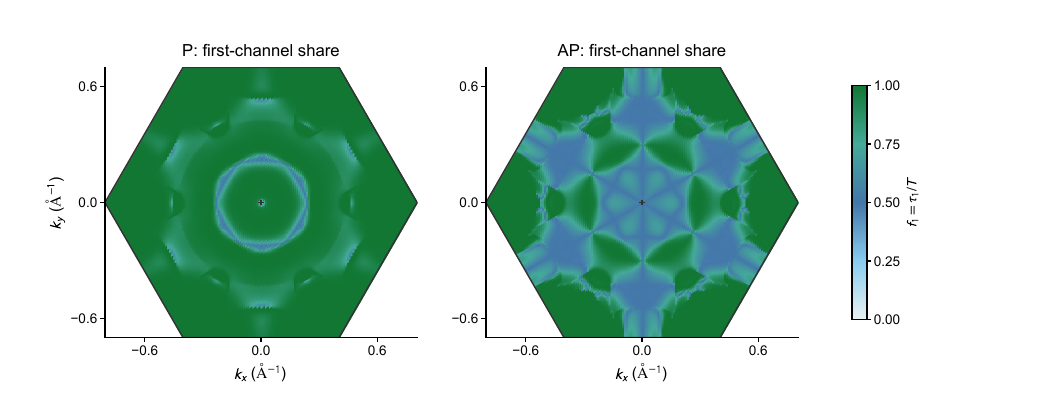}
\caption{\label{fig-s28} Maps display
\(f_1(\mathbf{k}_{\parallel}) = \tau_1(\mathbf{k}_{\parallel}) / T(\mathbf{k}_{\parallel})\)
across the \(120\times120\) Brillouin zone at zero bias and \(E_F\) for the P (left) and
AP (right) states on a shared linear scale from \(0\) to \(1\).}
\end{figure}

To quantify how strongly tunneling at each transverse momentum concentrates into a single
eigenchannel, we define the first-channel concentration fraction
\(f_1(\mathbf{k}_{\parallel}) = \tau_1(\mathbf{k}_{\parallel}) / T(\mathbf{k}_{\parallel})\),
where \(\tau_1 = s_1^2\) is the dominant transmission eigenvalue and
\(T = \sum_n \tau_n\). For global comparisons, we use the transmission-weighted
Brillouin-zone average
\(\bar{f}_1^{(T)} = \sum_{\mathbf{k}_{\parallel}} \tau_1(\mathbf{k}_{\parallel}) / \sum_{\mathbf{k}_{\parallel}} T(\mathbf{k}_{\parallel})\)
as our primary metric, while also listing the simple unweighted mesh average
\(\langle f_1 \rangle\) in \tblref{tbl-s3}.

In the baseline junction at zero bias and \(E_F\) (\figref{fig-s28}), P transmission is
overwhelmingly dominated by a single eigenchannel, with multi-channel reductions confined
to a narrow ring around \(\Gamma\). By contrast, the AP state exhibits pronounced
multi-channel competition across the inner ring and sixfold spokes, substantially reducing
its first-channel share. Across all zero-bias control structures (\tblref{tbl-s3}), P
consistently maintains stronger single-channel concentration than AP, with the largest
contrast appearing in the five-layer BN junction and the highest overall single-channel
dominance emerging in the \(3.4\ \text{\AA}\) and Ga-substituted junctions. Under
\(50\ \text{mV}\) symmetric bias (\(E = 0\)), however, the weighted single-channel
dominance of the P state drops to essentially match that of the AP state, consistent with
bias-induced disruption of resonant P mode matching.

\begin{table}[!hbp]
\caption{Transmission-weighted and unweighted Brillouin-zone averages of the first-channel
concentration fraction
\(f_1(\mathbf{k}_{\parallel}) = \tau_1(\mathbf{k}_{\parallel})/T(\mathbf{k}_{\parallel})\)
at \(E=0\) across the baseline and control junctions. \label{tbl-s3}}
\begin{ruledtabular}
\begin{tabular}{lcccc}
Junction & Weighted \(\bar{f}_1^{(T)}\) P (\%) & Weighted \(\bar{f}_1^{(T)}\) AP (\%) & Unweighted \(\langle f_1 \rangle\) P (\%) & Unweighted \(\langle f_1 \rangle\) AP (\%) \\
\hline
3-layer BN (\(2.2\ \text{\AA}\), baseline) & \(94.1\) & \(74.2\) & \(96.0\) & \(80.2\) \\
5-layer BN (\(2.2\ \text{\AA}\)) & \(96.3\) & \(64.5\) & \(96.7\) & \(84.2\) \\
3-layer BN (\(3.4\ \text{\AA}\)) & \(99.3\) & \(89.2\) & \(95.0\) & \(81.9\) \\
Mn\(_3\)Ge\(_{0.80}\)Ga\(_{0.20}\) & \(98.8\) & \(89.9\) & \(97.9\) & \(86.7\) \\
\(50\ \text{mV}\) bias (\(E=0\)) & \(80.1\) & \(80.0\) & \(93.8\) & \(84.8\) \\
\end{tabular}
\end{ruledtabular}
\end{table}

\clearpage

\section{\label{sec-s5}Extended Mechanistic Discussions}

\subsection{\label{sec-s5-1}Momentum-resolved two-channel model analysis}

\begin{figure}[!hbp]
\includegraphics[width=0.68\linewidth,height=0.48\textheight,keepaspectratio]{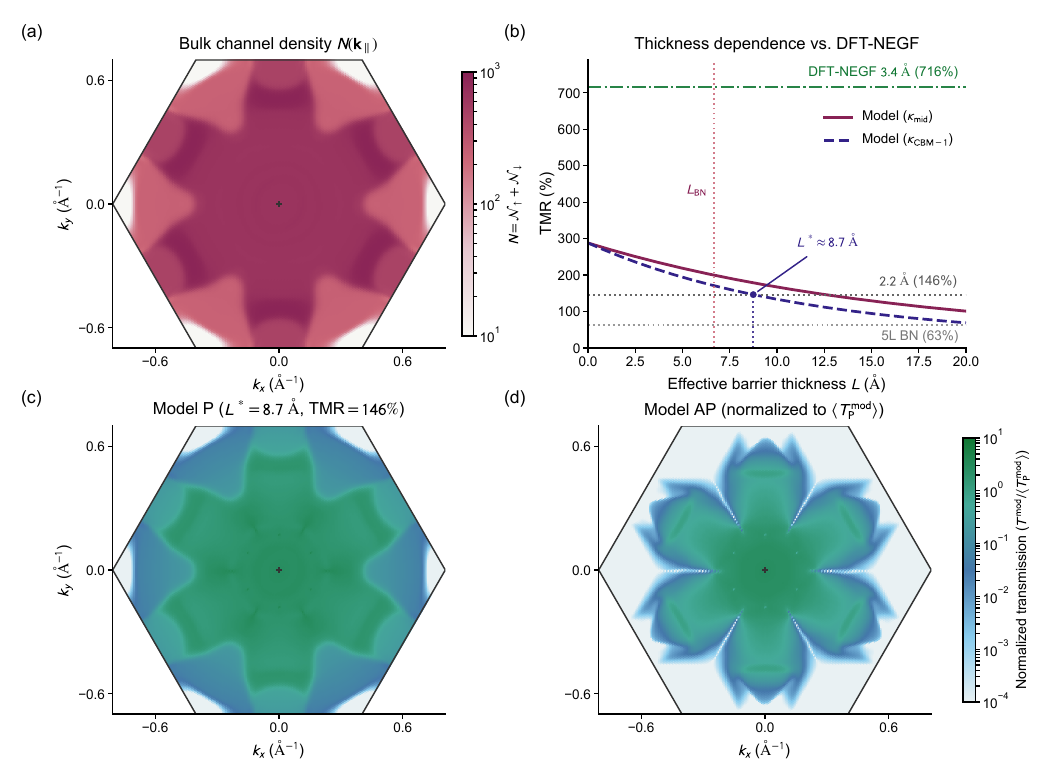}
\caption{\label{fig-s29} (a) Total bulk Mn\(_3\)Ge channel density
\(N(\mathbf{k}_{\parallel}) = \mathcal{N}_\uparrow + \mathcal{N}_\downarrow\) on the
\(160\times160\) mesh (log scale). (b) Model TMR as a function of
effective barrier thickness \(L\) using \(\kappa_{\mathrm{mid}}(\mathbf{k}_{\parallel})\)
(solid burgundy) and \(\kappa_{\mathrm{CBM}-1}(\mathbf{k}_{\parallel})\) (dashed indigo),
compared against the DFT-NEGF benchmarks for \(3.4\ \text{\AA}\) (\(716\%\)),
baseline \(2.2\ \text{\AA}\) (\(146\%\)), and five-layer BN
(\(63\%\)); the vertical dotted line marks the three-layer BN thickness
\(L_{\mathrm{BN}} = 6.66\ \text{\AA}\), and the marker highlights the intersection
\(L^* \approx 8.7\ \text{\AA}\) where the \(\kappa_{\mathrm{CBM}-1}\) curve matches the
baseline TMR. (c,d) Normalized parallel and antiparallel model transmission maps
(\(T^{\mathrm{mod}} / \langle T_{\mathrm{P}}^{\mathrm{mod}} \rangle\)) evaluated with
\(\kappa_{\mathrm{CBM}-1}(\mathbf{k}_{\parallel})\) at the matched thickness
\(L^* \approx 8.7\ \text{\AA}\) on a shared logarithmic color scale
(\(10^{-4}\) to \(10^{1}\), with smaller values shown
at the lower color bound).}
\end{figure}

To evaluate a Julli\`{e}re-type two-channel estimate \cite{julliere_tunneling_1975}, we
construct a momentum-resolved model directly from the bulk Mn\(_3\)Ge spin-resolved
channel densities \(\mathcal{N}_\uparrow(\mathbf{k}_{\parallel})\) and
\(\mathcal{N}_\downarrow(\mathbf{k}_{\parallel})\) (\(160\times160\) mesh;
Fig.\nobreakspace{}1(d)) and the momentum-resolved BN complex-band decay rate
\(\kappa(\mathbf{k}_{\parallel}) = \min\mathrm{Im}(k_z)\):
\begin{equation}
\begin{aligned}
T_{\mathrm{P}}^{\mathrm{mod}}(\mathbf{k}_{\parallel}; L)
&= e^{-2\kappa(\mathbf{k}_{\parallel})L}\bigl(\mathcal{N}_\uparrow^2 + \mathcal{N}_\downarrow^2\bigr)
= \frac{1}{2} e^{-2\kappa(\mathbf{k}_{\parallel})L} N^2(\mathbf{k}_{\parallel})\bigl[1 + P^2(\mathbf{k}_{\parallel})\bigr], \\
T_{\mathrm{AP}}^{\mathrm{mod}}(\mathbf{k}_{\parallel}; L)
&= e^{-2\kappa(\mathbf{k}_{\parallel})L}\bigl(2\mathcal{N}_\uparrow \mathcal{N}_\downarrow\bigr)
= \frac{1}{2} e^{-2\kappa(\mathbf{k}_{\parallel})L} N^2(\mathbf{k}_{\parallel})\bigl[1 - P^2(\mathbf{k}_{\parallel})\bigr],
\end{aligned}
\label{eq-s-two-channel}
\end{equation}
where \(N(\mathbf{k}_{\parallel}) = \mathcal{N}_\uparrow + \mathcal{N}_\downarrow\) is the
total bulk conducting-channel density (panel (a) of \figref{fig-s29}) and
\(P(\mathbf{k}_{\parallel}) = (\mathcal{N}_\uparrow - \mathcal{N}_\downarrow)/N = |\mathbf{P}_{\mathrm{spin}}(\mathbf{k}_{\parallel})|\)
is the spin channel polarization. Because \(\kappa(\mathbf{k}_{\parallel})\) varies across
the Brillouin zone, the effective barrier thickness \(L\) enters the
Brillouin-zone-averaged TMR explicitly. Since BN attenuates most weakly near \(\Gamma\)
where \(|\mathbf{P}_{\mathrm{spin}}|\) is smallest (Fig.\nobreakspace{}1(c,d)), increasing
\(L\) progressively filters out the high-polarization outer pockets and causes the model
TMR to decrease monotonically (panel (b) of \figref{fig-s29}). Starting from nearly
\(290\%\) at \(L = 0\), the model TMR drops smoothly with \(L\) for both the mid-gap decay
rate \(\kappa_{\mathrm{mid}}(\mathbf{k}_{\parallel})\) (\figref{fig-s24}) and the
\(E_{\mathrm{CBM}} - 1.0\ \text{eV}\) decay rate
\(\kappa_{\mathrm{CBM}-1}(\mathbf{k}_{\parallel})\) (Fig.\nobreakspace{}1(c)).

Comparing this simplified model against the full DFT-NEGF junctions shows that it fails to
capture the tunneling magnetoresistance of the noncollinear antiferromagnetic junction.
For the baseline \(2.2\ \text{\AA}\) junction, where \(E_F\) lies near
\(E_{\mathrm{CBM}} - 1.0\ \text{eV}\), the \(\kappa_{\mathrm{CBM}-1}\) curve intersects
the DFT-NEGF benchmark of \(146\%\) at a reasonable effective thickness
\(L^* \approx 8.7\ \text{\AA}\) (panel (b) of \figref{fig-s29}). Even when \(L\) is
tuned to match this exact TMR value, however, the resulting model transmission maps
(panels (c,d) of \figref{fig-s29}) differ starkly from the DFT-NEGF distributions
in Fig.\nobreakspace{}2(c,d): the model produces broad, smooth sixfold clouds with
substantial weight near \(\Gamma\), whereas the full junction suppresses transmission near
\(\Gamma\) and concentrates conductance into sharp resonant rings and discrete hotspots.
Extending the comparison to the two structural control junctions in \figref{fig-s18}
reveals further discrepancies. For the weakly coupled \(3.4\ \text{\AA}\) junction, the
DFT-NEGF TMR of \(716\%\) lies far above the model's upper bound of roughly \(290\%\) at
\(L = 0\), and the pronounced concentration of tunneling onto the outer zone-boundary
pockets cannot be reproduced by scalar \(\kappa(\mathbf{k}_{\parallel})\) filtering. For
the five-layer BN junction (\(63\%\)), although increasing \(L\) lowers the model TMR
qualitatively, matching \(63\%\) requires an unrealistically large effective thickness
exceeding \(20\ \text{\AA}\) while still leaving a sizable outer-pocket share, in contrast
to the near-complete \(\Gamma\)-ring confinement seen in \figref{fig-s18}. Finally,
\eqnref{eq-s-two-channel} enforces
\(T_{\mathrm{P}}^{\mathrm{mod}} \ge T_{\mathrm{AP}}^{\mathrm{mod}}\) at every wave vector
and thus cannot generate the localized \(\Delta T < 0\) regions that persist across all
three DFT-NEGF junctions (Fig.\nobreakspace{}2(e) and \figref{fig-s18}). Taken together,
these mismatches demonstrate that the simplified two-channel estimate cannot account for
the momentum-selective tunneling and magnetoresistance of our noncollinear
antiferromagnetic tunnel junction.

\subsection{\label{sec-s5-2}Lead-mode orthogonality identity and non-inheritance in the full
junction}

Without spin-orbit coupling (SOC) and with coplanar in-plane \(120^\circ\) Mn magnetic
moments \(\mathbf{B}_i\) \cite{xiao_spinspace_2024, shi_allafm_2024}, kinetic and
interatomic hopping terms are spin-independent while the exchange field reverses pointwise
under a \(\pi\) spin rotation about \(z\), \(U_z(\pi) = -i\sigma_z\):
\begin{equation}
\sigma_z (\mathbf{B}_i \cdot \bm{\sigma}) \sigma_z = -(\mathbf{B}_i \cdot \bm{\sigma}), \qquad
H_{\mathrm{AP}} = U_z(\pi) H_{\mathrm{P}} U_z(\pi)^{-1}.
\label{eq-s-orthogonality}
\end{equation}
At identical transverse momentum \(\mathbf{k}_{\parallel}\) and energy \(E\),
co-propagating left-incoming and right-outgoing lead modes therefore coincide in P
(\(R_i^{\mathrm{P}} = L_i\)) and are related in AP by a \(180^\circ\) spin rotation about
\(z\), \(R_i^{\mathrm{AP}} = \sigma_z L_i\). Because the coplanar in-plane moments yield
vanishing out-of-plane spin, the paired AP lead overlap reduces to
\(\langle L_i | R_i^{\mathrm{AP}} \rangle = \langle L_i | \sigma_z | L_i \rangle = 0\),
making matched left and right lead modes orthogonal. Direct checks across 28 mode pairs at
representative momenta verify both the P coincidence and the AP \(\sigma_z\)-related
orthogonality down to numerical residuals at or below the \(10^{-7}\) level. Two caveats
apply to this lead-level identity: including SOC or out-of-plane moment canting breaks
this simple \(\sigma_z\) rotation symmetry (examined in \secref{sec-s5-3}), and at
multimode momenta the off-diagonal overlaps between different AP modes remain finite, so
orthogonality holds strictly pairwise rather than between the full lead subspaces.

Two device-level diagnostics explain why the full tunnel junction does not inherit this
lead-mode orthogonality as \(T_{\mathrm{AP}} \to 0\). First, projecting left-injected
transmission eigenchannels onto the left and right Mn\(_3\)Ge contact layers yields
\(\tau\)-weighted overlaps \(r = |\langle x_L | x_R \rangle|\) that systematically favor P
over AP across all tested geometries, momentum sets, and basis definitions (both
L\"{o}wdin and raw AO). Even so, these overlaps remain moderate and never approach either
complete coincidence (\(1\)) or strict orthogonality (\(0\)).

Second, sorting the baseline current and mode-diagonal transmission shares by the
electrode propagating-mode count \(N(\mathbf{k}_{\parallel})\) (\tblref{tbl-s4}) shows
that AP current arises predominantly from three-mode regions where intermode off-diagonal
scattering dominates, whereas P transport remains strongly diagonal across both
single-mode and multimode sectors. Decisively, even in single-mode (\(N = 1\)) regions,
where intermode mixing is impossible and \eqnref{eq-s-orthogonality} remains exact, the
junction still sustains substantial finite AP transmission and carries a significant
fraction of the total AP current. Finite \(T_{\mathrm{AP}}\) therefore reflects the
breakdown of the bare mode-overlap assumption
\(\langle R | S | L \rangle \approx \langle R | L \rangle\) due to interfacial
hybridization and barrier evanescent states rather than any violation of lead-mode
orthogonality itself.

\begin{table}[!hbp]
\caption{Mode-count-resolved current shares and mode-diagonal transmission fractions
across the baseline \(120\times120\) Brillouin zone at \(E_F\) (the remaining
\(8.1\%\) of the Brillouin zone lies in the \(N = 0\) gapped sector with zero
current). \label{tbl-s4}}
\begin{ruledtabular}
\begin{tabular}{cccccc}
Lead modes \(N\) & BZ area (\%) & P current (\%) & P diag. share (\%) & AP current (\%) & AP diag. share (\%) \\
\hline
\(1\) & \(20.1\) & \(46.8\) & \(100.0\) & \(19.2\) & \(100.0\) \\
\(2\) & \(22.3\) & \(1.4\) & \(39.7\) & \(0.3\) & \(38.2\) \\
\(3\) & \(34.0\) & \(50.9\) & \(80.4\) & \(79.8\) & \(32.6\) \\
\(4\) & \(15.6\) & \(1.0\) & \(30.5\) & \(0.7\) & \(11.6\) \\
\end{tabular}
\end{ruledtabular}
\end{table}

\clearpage

\subsection{\label{sec-s5-3}Spin-orbit coupling effects}

\begin{figure}[!hbp]
\includegraphics[width=0.64\linewidth,height=0.44\textheight,keepaspectratio]{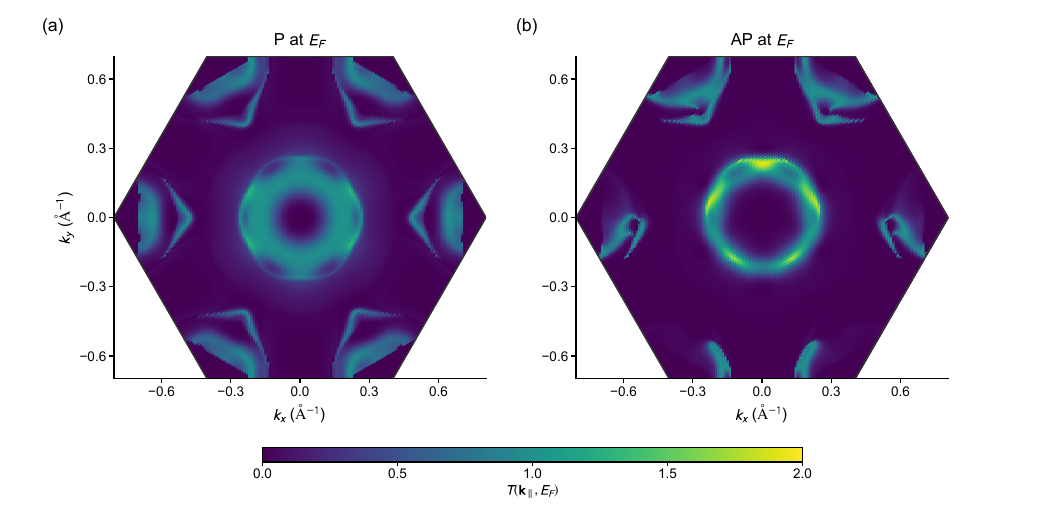}
\caption{\label{fig-s30} (a) Parallel (P) transmission
\(T_{\mathrm{P}}(\mathbf{k}_{\parallel}, E_F)\) and (b) antiparallel (AP)
transmission \(T_{\mathrm{AP}}(\mathbf{k}_{\parallel}, E_F)\) calculated with SOC included
in both electrodes and the central region on the \(120\times120\) mesh at zero bias
(\(\eta = 10^{-5}\ \text{eV}\)), plotted on a shared linear color scale
(\(0\text{--}2\)).}
\end{figure}

To assess the role of relativistic effects neglected in the main-text calculations, we
performed self-consistent DFT-NEGF calculations with spin-orbit coupling (SOC) included
across both semi-infinite electrodes and the central scattering region for the baseline
three-layer BN (\(2.2\ \text{\AA}\)) junction at zero bias. \Figref{fig-s30} compares the
resulting Fermi-level momentum-resolved transmission maps on the \(120\times120\)
Brillouin-zone mesh. Relative to the nonrelativistic baseline (Fig.\nobreakspace{}2(c,d)),
SOC lowers the reciprocal-space symmetry to varying degrees in both magnetic states. In
the P configuration (panel (a)), the pattern still nearly preserves
\(\mathbf{k}_{\parallel} \to -\mathbf{k}_{\parallel}\) inversion symmetry while breaking
part of the nonrelativistic mirror and exchange symmetries. In the AP configuration (panel
(b)), by contrast, pronounced inversion symmetry breaking develops across the
Brillouin zone, so that
\(T_{\mathrm{AP}}(\mathbf{k}_{\parallel}) \neq T_{\mathrm{AP}}(-\mathbf{k}_{\parallel})\).
Accompanying this redistribution, the Brillouin-zone-averaged P transmission decreases to
\(0.227\) while the AP transmission increases to \(0.163\), reducing the zero-temperature
Fermi-level TMR to \(39.35\%\).

We further examined the propagating lead modes under SOC at \(E = E_F\) across
representative wave vectors. In the P state, co-propagating left-incoming and
right-outgoing modes remain closely coincident, with coefficient residuals at the
\(10^{-9}\) level. In the AP state, matched same-\(\mathbf{k}_{\parallel}\) left-incoming
and right-outgoing modes continue to exhibit strong pairwise orthogonality in raw
atomic-orbital coefficient diagnostics (normalized overlaps on the
\(10^{-8}\text{--}10^{-7}\) scale), while remaining finite for unmatched cross-mode pairs
at multimode points. Evaluated under the full Bloch overlap metric, their
three-dimensional spin expectation vectors also remain robustly antiparallel
(\(\langle\mathbf{S}\rangle_R \approx -\langle\mathbf{S}\rangle_L\) to within \(10^{-5}\)
degrees), including opposite signs of the out-of-plane component \(S_z\).

Crucially, however, SOC induces finite out-of-plane spin components \(S_z\) in the
propagating lead modes of both P and AP configurations at generic wave vectors. For
example, at \(Q_2\) the out-of-plane tilt exceeds \(13^\circ\), with \(|S_z|\) accounting
for more than \(20\%\) of the mode spin magnitude. Because a \(\pi\) spin rotation about
\(z\) (\(\sigma_z\)) reverses \((S_x, S_y)\) while leaving \(S_z\) unchanged, it is
incompatible with full three-dimensional spin reversal, and the nonrelativistic
coefficient relation \(R_i^{\mathrm{AP}} = \sigma_z L_i\) (\secref{sec-s5-2}) is no longer
satisfied. Instead, the opposite-magnetization electrodes of the AP configuration satisfy
a strict time-reversal correspondence connecting opposite transverse momenta and opposite
propagation directions:
\begin{equation}
\Theta L_{\mathrm{in}}(\mathbf{k}_{\parallel}) \simeq \widetilde{R}_{\mathrm{in}}(-\mathbf{k}_{\parallel}), \qquad
\Theta(c_\uparrow, c_\downarrow) = (-c_\downarrow^*, c_\uparrow^*),
\label{eq-s-soc-tr}
\end{equation}
where \(\Theta = -i\sigma_y K\) is the spinful time-reversal operator and
\(\widetilde{R}_{\mathrm{in}}(-\mathbf{k}_{\parallel})\) denotes the corresponding
right-lead incoming mode at \(-\mathbf{k}_{\parallel}\). Direct mode-by-mode checks across
\(\Gamma\), \(\pm\mathrm{M}\), and \(\pm Q_1\text{--}\pm Q_3\) confirm
\eqnref{eq-s-soc-tr} (and its outgoing counterpart
\(\Theta L_{\mathrm{out}}(\mathbf{k}_{\parallel}) \simeq \widetilde{R}_{\mathrm{out}}(-\mathbf{k}_{\parallel})\))
down to relative coefficient residuals at the \(10^{-9}\) level. We note that this
electrode-level correspondence does not by itself enforce
\(T_{\mathrm{AP}}(\mathbf{k}_{\parallel}) = T_{\mathrm{AP}}(-\mathbf{k}_{\parallel})\)
across the full junction, consistent with the clear inversion asymmetry observed in panel
(b) of \figref{fig-s30}.

\clearpage

\subsection{\label{sec-s5-4}Atom-resolved spectral bond fluxes at representative momenta}

To resolve real-space current pathways across individual atomic bonds in the nonorthogonal
atomic-orbital basis \cite{papior_graphene_2016}, we evaluate the energy-normalized
spectral bond flux summed over all left-injected scattering states
\(G^r B_L / \sqrt{2\pi}\) at zero bias (\(\eta = 10\ \mu\text{eV}\)):
\begin{equation}
\mathcal{J}_{\mu\leftarrow\nu}(E,\mathbf{k}_{\parallel})
= \frac{2}{\hbar}\operatorname{Im}\!\left[(H_{\mu\nu} - E S_{\mu\nu})\sum_{n\in\mathcal{C}} c_{\mu n}^{*} c_{\nu n}\right], \qquad
F_{ij} = 2\pi\hbar \sum_{\mu\in i}\sum_{\nu\in j} \mathcal{J}_{\mu\leftarrow\nu},
\label{eq-s-bond-flux}
\end{equation}
where \(F_{ij} = -F_{ji}\) denotes spectral particle flux from atom \(j\) to atom \(i\)
(without occupation factors or charge prefactor) across the 88-atom central
region (BN barrier atoms 32--55), whose net sum across any longitudinal plane
equals \(T(E,\mathbf{k}_{\parallel})\).

\begin{figure}[!hbp]
\includegraphics[width=0.66\linewidth,height=0.46\textheight,keepaspectratio]{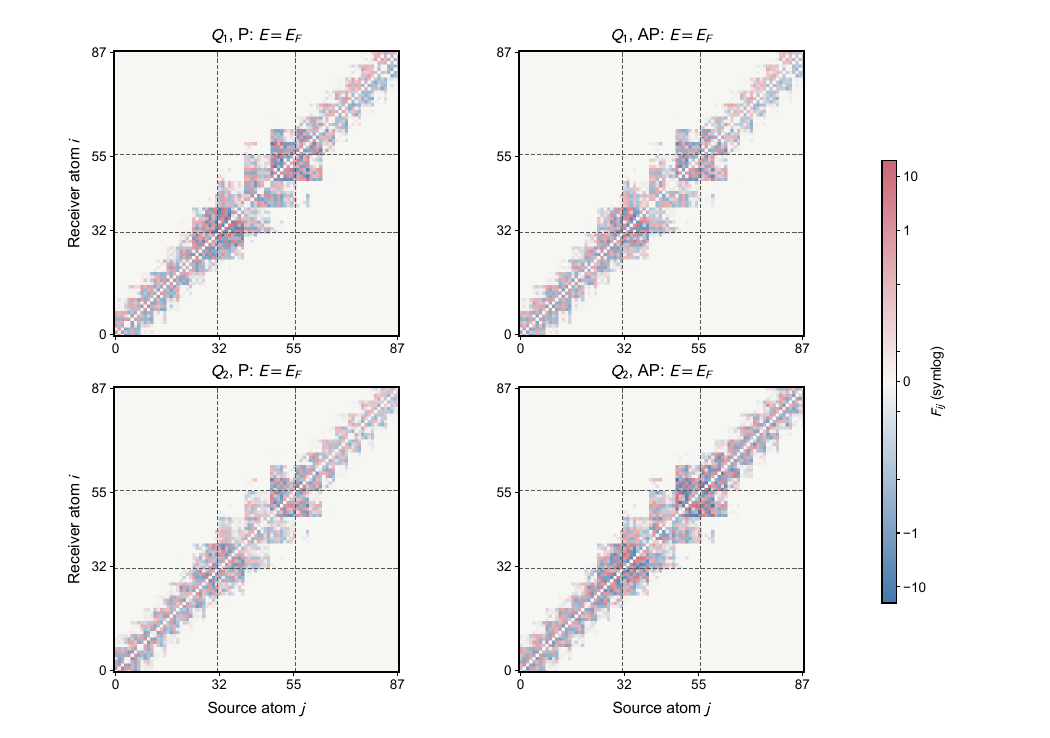}
\caption{\label{fig-s31} Matrices display \(F_{ij}\) (atom \(j \to i\)) across the
88-atom central region (dashed lines delimit BN barrier atoms
32--55) for \(Q_1 = (0, 1/6)\) (top) and \(Q_2 = (1/10, 3/40)\) (bottom)
in the P (left) and AP (right) states of the baseline junction on a shared symmetric
logarithmic scale (\(-20\) to \(+20\), linear threshold
\(0.02\)).}
\end{figure}

In the \(E_F\) maps at \(Q_1\) and \(Q_2\) (\figref{fig-s31}), intense localized forward
and backward circulating fluxes appear at both Mn\(_3\)Ge/BN interfaces and inside the BN
barrier, reaching amplitudes far larger than the net transmitted current while canceling
across every transverse cut to match \(T\) to \(10^{-3}\) accuracy. At the P-dominated
wave vector \(Q_1\) (\(T_{\mathrm{P}} = 1.713\), \(T_{\mathrm{AP}} = 0.861\)), peak
single-bond fluxes are stronger in P (\(16.43\)) than in AP (\(6.90\)), whereas
at the negative-TMR point \(Q_2\) (\(T_{\mathrm{P}} = 0.573\),
\(T_{\mathrm{AP}} = 1.555\)), AP interfacial and intra-BN fluxes amplify to \(18.71\)
(\(14.34\) within BN) compared with \(4.40\) in P, visually illustrating how
strong interfacial and barrier circulating currents support the sign-reversed tunneling
contrast at selected momenta. Because bond-resolved flux analysis provides a finer,
quantitatively exact, and physically transparent spatial decomposition of the transmitted
current, systematic bond-current studies across momentum space and bias represent a
promising direction for future work.

\clearpage

\bibliography{ref}